\pdfoutput=1
\documentclass[12pt,letterpaper]{article}

\usepackage[letterpaper,margin=1in]{geometry}
\usepackage{newtxtext}
\usepackage{titlesec}
\usepackage{titletoc}
\titlecontents{suppsection}[2.8em]{\addvspace{5pt}}
  {\contentslabel{2.8em}}{}{\titlerule*[0.8em]{.}\contentspage}
\titlecontents{suppsubsection}[4.7em]{\addvspace{1pt}}
  {\contentslabel{3.1em}}{}{\titlerule*[0.8em]{.}\contentspage}
\titlecontents{suppsubsubsection}[7em]{\small}
  {\contentslabel{3.8em}}{}{\titlerule*[0.8em]{.}\contentspage}
\titlecontents{supptable}[2.8em]{\addvspace{2pt}}
  {\contentslabel{2.8em}}{}{\titlerule*[0.8em]{.}\contentspage}
\usepackage{adjustbox}
\usepackage{longtable,pdflscape,setspace}
\usepackage{placeins}
\titleformat{\section}{\large\bfseries}{\thesection}{0.5em}{}
\titleformat{\subsection}{\normalsize\bfseries}{\thesubsection}{0.5em}{}
\titleformat{\subsubsection}{\small\bfseries\itshape}{\thesubsubsection}{0.5em}{}
\titlespacing*{\section}{0pt}{1.5\baselineskip}{0.5\baselineskip}
\titlespacing*{\subsection}{0pt}{\baselineskip}{0.25\baselineskip}
\titlespacing*{\subsubsection}{0pt}{0.75\baselineskip}{0.25\baselineskip}
\date{}

\renewenvironment{abstract}
  {\section*{Abstract}\noindent\ignorespaces}
  {\par}
\newcommand{\ManuscriptTableSetup}{\linespread{1}\small\selectfont}

\usepackage[utf8]{inputenc}
\usepackage[T1]{fontenc}
\usepackage[hidelinks]{hyperref}
\usepackage{url}
\usepackage{booktabs}
\usepackage{amsfonts}
\usepackage{nicefrac}
\usepackage{microtype}
\usepackage{graphicx}

\usepackage{subcaption}
\usepackage{tabularx}
\usepackage{multirow}
\usepackage{amssymb}
\usepackage{wrapfig}
\usepackage{pgfplots}
\usepackage{tikz}
\usepackage{fancyvrb}
\pgfplotsset{compat=1.17}
\usepackage{tcolorbox}
\tcbuselibrary{breakable}
\usepackage{makecell}
\usepackage[numbers,round,sort&compress]{natbib}

\usepackage{amsmath}
\usepackage{newtxmath}
\usepackage{listings}
\usepackage{xcolor}

\definecolor{delim}{RGB}{20,105,176}
\definecolor{numb}{RGB}{106, 109, 32}
\definecolor{string}{rgb}{0.64,0.08,0.08}

\lstdefinelanguage{json}{
    numbers=left,
    numberstyle=\small,
    frame=single,
    rulecolor=\color{black},
    showspaces=false,
    showtabs=false,
    breaklines=true,
    postbreak=\raisebox{0ex}[0ex][0ex]{\ensuremath{\color{gray}\hookrightarrow\space}},
    breakatwhitespace=true,
    basicstyle=\ttfamily\small,
    upquote=true,
    morestring=[b]",
    stringstyle=\color{string},
    literate=
     *{0}{{{\color{numb}0}}}{1}
      {1}{{{\color{numb}1}}}{1}
      {2}{{{\color{numb}2}}}{1}
      {3}{{{\color{numb}3}}}{1}
      {4}{{{\color{numb}4}}}{1}
      {5}{{{\color{numb}5}}}{1}
      {6}{{{\color{numb}6}}}{1}
      {7}{{{\color{numb}7}}}{1}
      {8}{{{\color{numb}8}}}{1}
      {9}{{{\color{numb}9}}}{1}
      {\{}{{{\color{delim}{\{}}}}{1}
      {\}}{{{\color{delim}{\}}}}}{1}
      {[}{{{\color{delim}{[}}}}{1}
      {]}{{{\color{delim}{]}}}}{1},
}

\title{When cooperative LLM agents self-organize into inefficient societies}
\author{Zhanzhan Zhao\textsuperscript{1,2,*}, Yilin Jiang\textsuperscript{3},
  Haoyang Li\textsuperscript{4}, and Zihong Xu\textsuperscript{5}}
\hypersetup{pdftitle={When cooperative LLM agents self-organize into inefficient societies},pdfauthor={Zhanzhan Zhao, Yilin Jiang, Haoyang Li, Zihong Xu}}

\newcommand{\manuscriptaffiliations}{%
  \textsuperscript{1}School of Humanities and Social Science, The Chinese University of Hong Kong, Shenzhen\par
  \textsuperscript{2}School of Artificial Intelligence, The Chinese University of Hong Kong, Shenzhen\par
  \textsuperscript{3}Thrust of Artificial Intelligence, Information Hub,\\
  The Hong Kong University of Science and Technology (Guangzhou), Guangzhou, Guangdong, China\par
  \textsuperscript{4}Department of Systems and Information Engineering, University of Virginia\par
  \textsuperscript{5}School of Data Science, The Chinese University of Hong Kong, Shenzhen\par
  \vspace{7pt}
  \textsuperscript{*}\emph{Corresponding author}\enspace\href{mailto:zhanzhanzhao@cuhk.edu.cn}{zhanzhanzhao@cuhk.edu.cn}\par
}

\makeatletter
\renewcommand{\@maketitle}{%
  \begingroup
  \centering
  \linespread{1}\selectfont
  {\LARGE\bfseries\parbox{0.84\linewidth}{\centering\@title}\par}
  \vspace{14pt}
  {\large\@author\par}
  \vspace{10pt}
  {\small\setlength{\parskip}{2pt}\manuscriptaffiliations}
  \endgroup
}
\makeatother

\begin{document}
\maketitle
\begin{abstract}
Large language model (LLM) agents increasingly collaborate on shared tasks and act on behalf of individual users. As these agents interact and self-organize, they face a longstanding problem in social science: individual motivations can become misaligned with collective outcomes. We study LLM societies as systems in their own right, using a variant of Schelling's model to trace how agents' choices generate collective patterns. Our experiments compare societies formed using ten LLMs from the DeepSeek, Gemini, Qwen, GLM, GPT, o3, and Claude families. Collective inefficiency emerged despite widespread cooperation. None of the models favored personal gains that harmed the group, yet many societies fell short of their attainable maximum total utility. Some models favored altruistic sacrifice, whereas others primarily cooperated when doing so also benefited themselves. The efficiency gap between these groups widened as populations grew from 9 to 225 residents. Public communication generally improved efficiency and encouraged sacrifice, yet the same channel could sustain advice after conditions changed, leading to inefficient herding. In some societies, assigning personality descriptions to a minority of residents restored the collective optimum without retraining. In mixed-model societies, disclosing model identities also allowed a cooperative minority to sustain efficient outcomes. These findings show how population size, communication, and population composition shape the collective consequences of individual cooperation.
\end{abstract}

\section{Introduction}
Teams of agents powered by large language models (LLMs) have been used to write software, make trading decisions, coordinate robots, and develop urban plans~\citep{hong2024metagpt,qian2024chatdev, yu2024fincon, mandi2024roco, zhou2024planning}. In these settings, an agent's action can change what other agents can do next. We use the term \emph{LLM society} to describe a group of agents whose choices affect one another in a shared environment~\citep{li2023camel,HashemiMacy2026Chirper}. A team may complete an assigned task yet distribute costs unevenly or settle on a suboptimal outcome. These concerns matter especially when agents act on behalf of users whose interests may diverge~\citep{Kapoor2025AgentAdvocates}. Even when interests align, coordination can become harder as a society grows~\citep{Weber2006Coordination,DeMarzo2026Majority} and its collective outcome emerges from a longer sequence of interdependent choices.

The gap between individual choices and collective outcomes is a longstanding concern in social science~\citep{schelling-2006,Coleman1990}. In congestion games and the tragedy of the commons, this gap can arise from a negative externality~\citep{Pigou1920,Gordon1954}. A driver can save time by taking a shortcut while slowing other drivers down~\citep{Wardrop1952,RoughgardenTardos2002,KoutsoupiasPapadimitriou1999}, just as a herder can feed one more animal on a shared pasture while leaving less grass for other herds~\citep{Hardin1968}. Evolutionary game theory shows how individuals can nevertheless sustain cooperation when they expect to meet again and can reciprocate~\citep{AxelrodHamilton1981,DalBo2005,trivers-1971,nowak2006five}. Knowing when individuals will cooperate, however, leaves open what their choices will produce together. In a society that \emph{self-organizes}, a collective pattern emerges without central direction as people respond to conditions shaped by earlier choices~\citep{CentolaBaronchelli2015,MacyWiller2002,Epstein2006}. In Schelling's model, each move changed the neighborhood for those who stayed, so households willing to live in mixed neighborhoods could together produce a segregated city~\citep{Schelling1969,Schelling1971,PancsVriend2007}. Grauwin and colleagues showed how the same process could leave a city below its collective optimum. Although every resident preferred a half-full block, leaving a sparsely occupied block could benefit the mover and give those who remained still more reason to leave. The city could reach its optimum when residents gave sufficient weight to the effects of their moves on others~\citep{Grauwin2009}. For LLM societies, this raises a question at the heart of our study. When agents can see how their choices affect others, can they routinely cooperate and still form an inefficient society? If so, under what conditions can collective efficiency be restored?

Behavioral experiments show that LLMs can share an endowment with a recipient~\citep{Mei2024TuringTest,johnson2025testing,Ma2026DictatorGames} and adjust their cooperation in response to a partner's previous choices~\citep{Akata2025RepeatedGames,Pal2026Cooperation,Fontana_Pierri_Aiello_2025}. In group experiments, LLM agents have coordinated a party in a simulated town~\citep{10.1145/3586183.3606763}. They can also converge on naming conventions, with group size influencing which convention prevails~\citep{Ashery2025Conventions,Flint2026GroupSize}, or develop polarized opinions through repeated conversation~\citep{Piao2026Polarization}. In shared-resource games, some groups can sustain the resource when prompted to consider the longer-term effects of their actions~\citep{Piatti2024CooperateCollapse,Nguyen2025FutureConsequences}. A parallel line of work uses LLMs to simulate human social life~\citep{gao-2024,PapachristouYuan2025Networks}, from household decisions about work and spending~\citep{li-etal-2024-econagent} to urban mobility~\citep{yan2024opencityscalableplatformsimulate,wang2024large} and financial markets~\citep{Yang2025TwinMarket}. These simulations span cities with thousands of residents~\citep{piao2025agentsocietylargescalesimulationllmdriven} and an online network of one million users~\citep{yang2025oasisopenagentsocial}. Here we study LLM societies in their own right. The challenge is to connect choices across scales. A model may readily help when asked in isolation. In a society, its willingness to help may vary with population size and composition~\citep{LiShirado2025Giving}, whether residents know which models are present, and whether they can communicate publicly~\citep{Wu2024TeamUp}. The collective value of that help also depends on when it acts, where help is needed, and what others do next.

We build on a variant of the Schelling model in which residents weigh their own utility against the effects of their moves on others~\citep{Grauwin2009}. While the original model specifies this trade-off through a predefined decision rule, we leave it to each resident to determine. Following prior work~\citep{Horton2023,Chen2023EconomicRationality,mao-etal-2025-alympics}, we present each decision in plain language, describing how each available option, including staying, would affect the resident’s own utility and the combined utility of all other residents. This design allows us to distinguish mutually beneficial moves, which benefit both the resident and others, from altruistic sacrifices, which benefit others at a personal cost. It also allows us to compare how the same model responds to identical situations in isolation and during social interaction.

At the collective level, each move reshapes the choices available to subsequent residents. By tracking how closely the city approaches its known collective optimum over time, we examine how individual decisions give rise to collective efficiency through decentralized interactions. In our main experiment, we construct societies using ten different LLMs, each society populated by agents powered by the same model and governed by identical movement and utility rules:  \texttt{DeepSeek-Reasoner}, \texttt{Gemini-2.5-Pro}, \texttt{Qwen3-8B}, \texttt{Qwen3-32B}, \texttt{GLM-4.7}, \texttt{o3-mini}, \texttt{GPT-5.6-Terra}, \texttt{GPT-5.6-Luna}, \texttt{Claude-Opus-4.6}, and \texttt{Claude-Sonnet-4.6}. We further compare these societies with those composed of humans and reinforcement-learning agents. Together, these experiments establish a common framework for evaluating how effectively different generations of LLMs self-organize and achieve collective outcomes.

We examine how population size, public communication, and population heterogeneity shape cooperation and collective efficiency in LLM societies. Research on human cooperation suggests that individuals may perceive their contributions as less consequential in larger groups~\citep{Kerr1989Efficacy}. We therefore ask whether differences in altruistic sacrifice and collective efficiency across LLM societies become more pronounced as populations grow. We also introduce a public message board to examine whether allowing residents to communicate makes them more willing to help others and improves collective efficiency.

We explore population heterogeneity in two ways. First, theoretical work suggests that even a small minority of residents willing to make personal sacrifices for others can substantially improve collective outcomes~\citep{Jensen2018Catalytic}. To test this idea, we vary the proportion of residents assigned personality descriptions emphasizing agreeableness or openness, two of the Big Five personality traits~\citep{SerapioGarcia2025Personality}. Second, we construct societies in which residents are powered by two different LLMs and vary the relative proportions of the two models. Given evidence that group identity influences human cooperation~\citep{ChenLi2009GroupIdentity,GoetteHuffmanMeier2006,Wang2026MachinePenalty}, we further examine whether revealing the identities of the two models changes which residents contribute to the collective good, even when the population composition remains unchanged.

All ten models favor some form of cooperation, yet without public communication the three that favor altruistic sacrifice form the most efficient societies. Their advantage over the other seven widens as cities grow from 9 to 225 residents. Public communication improves efficiency for most models, but it can also sustain herding when residents continue to follow a recommendation after conditions have changed. In some heterogeneous societies, a minority more willing to help at a personal cost can restore the collective optimum. In mixed-model societies, disclosing model identities can also change who bears that cost. Across these experiments, the collective value of cooperation depends on who acts, when they act, and how others respond.

\section{Experimental setting}
\subsection{Experimental setup}
\label{sec:experimental_setting}

\begin{figure}[!t]
\centering
\begingroup\linespread{1}\small\selectfont
\captionsetup{font=small}
\includegraphics[width=\linewidth]{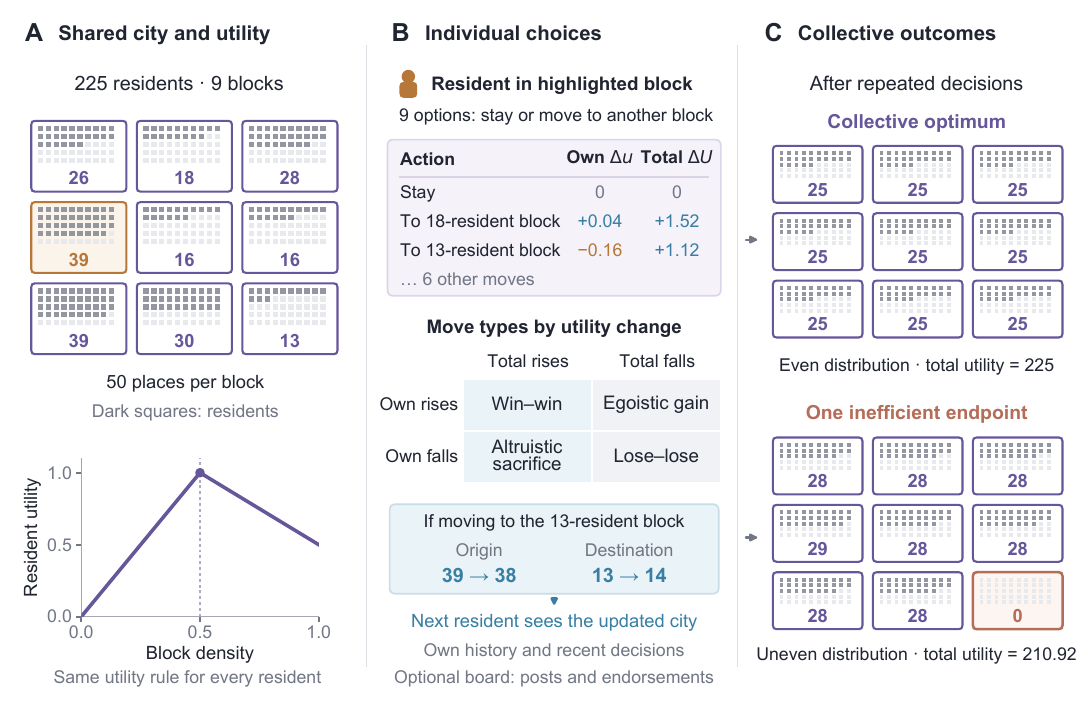}
\caption{\textbf{Individual choices reshape the city and its collective outcomes.} (A) An example initial city with 225 residents in nine blocks of capacity 50. Dark squares represent residents and pale squares represent unoccupied places. All residents share a density-dependent utility rule that peaks at half occupancy. (B) Three of the highlighted resident's nine options are shown. The signs of the changes in the mover's utility ($\Delta u$) and total utility ($\Delta U$) define the four move types. Staying leaves both unchanged. If the resident moves to the block with 13 residents, the next resident sees 38 in the origin block and 14 in the destination. (C) The theoretical collective optimum places 25 residents in every block. One observed endpoint from a no-board \texttt{Claude-Opus-4.6} run illustrates an uneven distribution with lower total utility. Both cities contain the same 225 residents.}
\label{fig:experimental_overview}
\endgroup
\end{figure}

We use a variant of Schelling's model to study how choices that benefit individual residents can leave a society short of its collective optimum. The standard city has nine blocks with $H=50$ places each and an overall density of $\rho_0=0.5$, giving $N=9H\rho_0=225$ residents (Fig.~\ref{fig:experimental_overview}A). A block with $n_q$ residents has density $\rho_q=n_q/H$. Each resident in that block receives individual utility $u(\rho_q)$, determined by the same function in every block:
\begin{equation}
	u(\rho_q)=
	\begin{cases}
		2\rho_q, & 0\leq\rho_q\leq 0.5,\\
		1.5-\rho_q, & 0.5<\rho_q\leq 1.
	\end{cases}
	\label{eq:simulation_individual_utility}
\end{equation}
The city's total utility $U$ is the sum of individual utilities across all residents,
\begin{equation}
	U=\sum_{q=1}^{9} n_q\,u(\rho_q).
	\label{eq:simulation_total_utility}
\end{equation}

Individual utility peaks at half occupancy and falls twice as steeply below the peak as above it. For example, a resident receives $0.8$ at density $0.4$ and $0.9$ at density $0.6$. A resident can therefore gain by leaving an underpopulated block even when the move reduces total utility. Grauwin and colleagues showed that residents pursuing their own utility can leave some blocks crowded and others empty. Giving sufficient weight to the effects of a move on others leads to the even distribution of residents that maximizes total utility~\citep{Grauwin2009}. In our experiment, LLM residents decide for themselves how much weight to give others' utility. Their collective performance is measured against this optimum.

To generate uneven starting populations, we draw a provisional density for each block from a normal distribution,
\begin{equation}
\widetilde{\rho}_q\sim\mathcal{N}(\rho_0,\sigma^2),\qquad
\rho_0=0.5,\quad \sigma=0.35.
\label{eq:simulation_initial_density}
\end{equation}
We clip the draws to $[0,1]$ and convert them to integer block populations, keeping all nine blocks occupied and the total population fixed at 225 (Supplementary Section~\ref{sec:initialization_detail}). A separate experiment compared this uneven starting map with a more evenly populated map generated by random placement (Supplementary Section~\ref{sec:initial_placement_supp}).

In each round, residents take turns in a shuffled order and may stay or move to any block with space. We distinguish four types of moves by their immediate effects on the mover's utility and on total utility. A \textit{win--win move} increases both utilities. An \textit{altruistic sacrifice} lowers the mover's utility but increases total utility. An \textit{egoistic gain} increases the mover's utility but lowers total utility. A \textit{lose--lose move} lowers both utilities. For the resident highlighted in Fig.~\ref{fig:experimental_overview}B, moving to the block with 18 residents is a \textit{win--win move}, while moving to the block with 13 residents is an \textit{altruistic sacrifice}. Staying and moves that leave either utility unchanged fall outside these four categories. Residents' explanations complement this classification by showing which consequences they cited when choosing a move. For example, one resident cited gains to both itself and the city when explaining a win--win move. Another resident accepted a personal loss, explaining that entering an underpopulated block was the only move that would raise total utility (Supplementary Section~\ref{sec:paired_choice_explanations}).

Each prompt presents the LLM as a resident deciding where to live. It describes the city, the utility rule shared by all residents, the population of each block, the resident's own decision history, and up to ten recent decisions by other residents. To reduce the risk of calculation errors, the simulation provides the resident's resulting utility and the changes in personal and total utility for every available action (Fig.~\ref{fig:experimental_overview}B). The standard API request specifies a temperature of zero to limit sampling variability.

In the message-board condition, residents can also read public messages, post their own, and endorse an existing message. All nine blocks share the same board, which displays new posts and updated endorsement counts after each turn. At the end of each round, the board retains the half of posts with the most endorsements. Supplementary Section~\ref{sec:standard_board_prompts} gives the full board rules and shows the same decision prompt with and without the board.

Framing can change how LLMs play economic games~\citep{Mei2024TuringTest,10.5555/3709347.3744012}. In repeated games, a social chain-of-thought prompt improved GPT-4's coordination by asking it to predict its partner's next move~\citep{Akata2025RepeatedGames}. Drawing on this approach, we vary how explicitly residents are asked to consider others' decisions through three levels of Guidance on Strategic Deliberation (GSD). GSD~0 asks residents to explain their choices. Our standard prompt (GSD~1) also asks them to anticipate others' moves and consider both personal and collective utility. GSD~2 also asks residents to plan ahead by considering how others might respond to their move and what those responses could mean for them later.

Without a message board, all ten models favored win--win moves, altruistic sacrifice, or both under GSD~0 and GSD~1, yet most societies fell short of the collective optimum on average at both levels. Mean recovery was higher under GSD~1 than under GSD~0 with and without a board (Supplementary Tables~\ref{tab:appendix_gsd0_results}, \ref{tab:gsd_comparison}, and~\ref{tab:gsd1_measures}). Among the models tested at all three levels, additional planning guidance at GSD~2 produced no consistent further gain in mean recovery across board conditions (Supplementary Section~\ref{sec:gsd_comparison}). In a separate comparison, altruistic-sacrifice bias declined for \texttt{Qwen3-8B} and \texttt{o3-mini} as residents' view narrowed from the whole city to their neighborhood and then to their own block, with or without a message board (Supplementary Section~\ref{sec:information_wording_supp}).

Each move updates the city before the next resident chooses. We consider the city stable once at least $90\%$ of residents stay in each of three consecutive rounds. Because a stable city can still be unevenly populated, we assess collective efficiency by comparing final total utility with its maximum of $225$, reached when all nine blocks hold 25 residents and every resident receives utility $1$ (Fig.~\ref{fig:experimental_overview}C).

We compare ten LLMs from the Claude, DeepSeek, Gemini, GLM, GPT, o3, and Qwen series (Supplementary Table~\ref{tab:gsd1_measures}). In the main experiment, all 225 residents in a society use the same model, but each receives a separate prompt and chooses its own move. We run each model ten times with a message board and ten times without one (Supplementary Section~\ref{sec:gsd1_summary}). The game keeps initial locations fixed and shuffles residents' turn order in each round using various random seeds.

\subsection{Reference populations}
\label{sec:human_methods}

In each human session, participants played together in a computer lab, each controlling one resident on a separate computer under the same movement and utility rules as the LLMs. Two separate groups played the games that began with uneven block populations. One group played without a public message board (99 participants) and the other with a board (98 participants) (Supplementary Section~\ref{sec:human_experiment}).

Agents in the reinforcement-learning benchmark shared a Double DQN policy~\citep{MARLDoubleDQN2016}. They observed how each move would affect personal and total utility but received only their own post-move utility as a reward. We evaluated ten independently trained policies from the same initial city, averaging each policy's performance across different turn orders (Supplementary Section~\ref{sec:rl_protocol}).

\subsection{Additional experiments}
Replaying the same decision scenarios in isolation allowed us to directly compare residents’ choices in isolation and during social interaction. In isolation, the available moves and their immediate utility consequences were unchanged, and residents saw no recent interaction history. An adapted dictator game~\citep{johnson2025testing} tested whether altruism carried across tasks by asking each model how much of a token endowment it would share (Supplementary Section~\ref{sec:static_dynamic_supp}).

The population-size and composition experiments used the same utility rule and ran without a message board. In the nine-block city, we scaled block capacity with population to keep overall density at one half (Supplementary Section~\ref{sec:size_supp}). For the composition experiments, we held the population at 225 and varied the share of residents who received a personality description or the share represented by a second model (Supplementary Section~\ref{sec:persona_supp}).

\FloatBarrier

\section{Results}

Under what conditions does collective efficiency emerge in LLM societies? Even when residents consider others’ utility and make cooperative choices, their societies can remain inefficient. Explaining this mismatch requires tracing how their decisions interact, as each move can change the opportunities available to those who follow. Population size therefore provides a way to examine how these consequences accumulate and why cooperative societies diverge. This interdependence also makes residents’ expectations about one another relevant. Public communication may support shared effort, but can also sustain advice after conditions change. The same reasoning extends to population heterogeneity: residents with different personalities or models may contribute differently to collective outcomes, while knowing who else populates the society may change how those contributions unfold.

\subsection{Cooperative choices of individual models coexist with collective inefficiency in LLM societies}
\label{sec:results_baseline}

Cooperation was widespread, yet collective efficiency was not. To distinguish behavioral bias from chance, we compared how often residents chose each type of move with the rate expected if they chose uniformly at random from the options available on each turn. Positive and negative biases indicate that a move type was chosen more or less often than expected, respectively (Table~\ref{tab:gsd1_measures}). Without public communication, all ten models chose egoistic-gain moves less often than expected under uniform choice from the same menu. Nine models showed a positive bias for win--win moves, with \texttt{Qwen3-8B} the sole exception. Only three models showed a positive bias for altruistic sacrifice, and this bias was strongest in \texttt{Qwen3-8B}, followed by \texttt{Gemini-2.5-Pro} and \texttt{DeepSeek-Reasoner}. Every model therefore favored at least one form of welfare-improving cooperation.

The same resident could give different reasons for cooperating as the city changed. A \texttt{GPT-5.6-Terra} resident accepted a personal loss to enter an underpopulated block, explaining that it was ``the only option that increases collective reward''. By its next turn it was the last resident there and made a win--win move back to its original block, citing the ``higher personal reward and positive collective gain'' (Supplementary Section~\ref{sec:appendix_case_study}). To quantify how residents weighed changes in others’ combined utility relative to their own, we estimated \(\alpha\) in a fitted model. When \(\alpha=0\), only the resident’s own utility matters; and at \(\alpha=1\), the two count equally. All ten models had positive mean estimates, ranging from \(0.203\) for \texttt{GPT-5.6-Luna}, to \(0.750\) for \texttt{Qwen3-8B} (see \hyperref[sec:analysis_methods]{Methods} and Table~\ref{tab:gsd1_measures}).

Despite these cooperative tendencies, most societies fell short of the even distribution of residents that maximizes total utility. We measured collective efficiency using the recovery ratio \(R\), with \(R=0\) marking the theoretical benchmark for a society of purely self-interested residents and \(R=1\) the collective optimum. The seven models that favored win--win moves but chose altruistic sacrifices less often than expected all fell short of the optimum on average, with mean \(R\) as low as \(0.631\) for \texttt{GPT-5.6-Luna}. The three models that favored altruistic sacrifice had the highest mean recovery ratios across the ten models. Among them, \texttt{Qwen3-8B} placed the greatest weight on others’ utility and reached the optimum in nine of ten runs, while \texttt{Gemini-2.5-Pro} reached it in all ten (Table~\ref{tab:gsd1_measures}). Moving from a more populated block to one below half capacity can initially reduce both the mover's utility and total utility. If other residents follow, the sequence can raise total utility by bringing block populations closer to half capacity. To allow for this potential delayed benefit, we tested a broader definition of altruistic sacrifice that included these lose--lose moves. The same three models ranked highest in mean choice bias under this definition, although only \texttt{Gemini-2.5-Pro} and \texttt{Qwen3-8B} selected altruistic sacrifices more often than expected under uniform choice (Supplementary Section~\ref{sec:helping_sensitivity}).

\begin{figure}[!htbp]
\centering
\begingroup\linespread{1}\small\selectfont
\captionsetup{font=small}
\includegraphics[width=\linewidth,height=0.70\textheight,keepaspectratio]{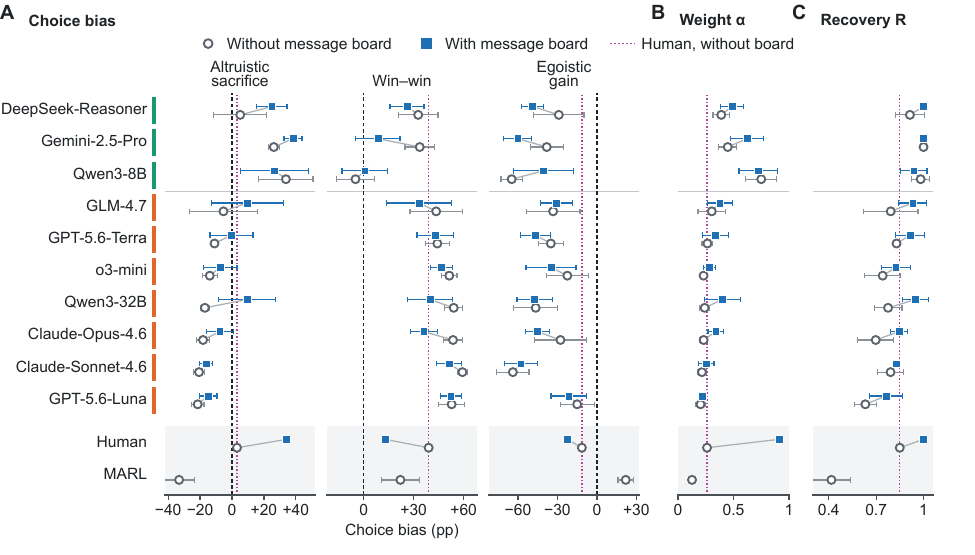}
\caption{\textbf{Cooperative choices do not guarantee collective efficiency.} (A) Opportunity-conditioned choice bias relative to uniform choice from the same menus, in percentage points. Black dashed lines mark zero bias, the uniform-choice baseline. (B) Effective weight $\alpha$ on others' combined utility, fitted to first-round choices. (C) Collective efficiency $R$, with zero at the theoretical selfish reference and one at the collective optimum. Gray circles indicate no board; blue squares indicate a board. LLM points are equally weighted means across ten runs per model and condition; bars show sample SD. Human points are one uneven-initialization session per condition, with 99 and 98 residents. MARL points summarize ten independently trained policies, each averaged over eleven order-seeded evaluations of one initial resident map, without a board. Colored vertical lines indicate reference means. Dotted magenta lines mark the human session without a board. Choice categories have separate opportunity sets and different horizontal scales. Full values, response coverage, and protocol differences appear in Table~\ref{tab:gsd1_measures}.}
\label{fig:gsd1_cooperation}
\endgroup
\end{figure}

To place the misalignment in LLM societies in context, we ran the same game with human and reinforcement-learning societies. In the human session without a message board, 99 participants each chose whether to stay or move between blocks under the same utility and movement rules as the LLMs (see \hyperref[sec:human_methods]{Experimental setting} and Supplementary Section~\ref{sec:human_experiment}). The human group showed a small positive bias for altruistic sacrifice and achieved a recovery ratio of \(R=0.849\). Five of the ten models had a higher mean \(\alpha\) than the human estimate of \(0.262\), but only the three that favored altruistic sacrifice also achieved higher mean recovery. Reinforcement-learning agents trained on individual rewards favored egoistic-gain moves. Across ten policies, their mean altruism weight (\(\alpha=0.126\)) and mean recovery (\(R=0.417\)) were both lower than the corresponding means for all ten LLMs (Table~\ref{tab:gsd1_measures} and Fig.~\ref{fig:gsd1_cooperation}).

\label{sec:results_static_dynamic}

Could altruism measured in isolation help explain which models formed the most efficient societies? For each model, we paired residents’ choices in its ten interactive runs with isolated responses from the same model whenever the block populations and the resident’s starting block matched. Residents faced the same moves and immediate utility changes in both settings, but in isolation they saw no recent interaction history, and one choice had no effect on the next. We estimated the weight on others’ utility, \(\alpha\), separately for each setting within each run. For eight of the ten models, mean \(\alpha\) differed by less than \(0.05\) between settings (Fig.~\ref{fig:matched_static_dynamic_alpha} and Table~\ref{tab:matched_isolated_dynamic}). The three models that formed the most efficient societies also ranked highly in isolated \(\alpha\): \texttt{Qwen3-8B} ranked first, \texttt{Gemini-2.5-Pro} third, and \texttt{DeepSeek-Reasoner} fourth. The clearest mismatch was \texttt{GLM-4.7}, which ranked second in isolation (\(\alpha=0.544\)) but placed less than half as much weight on others’ utility during interaction (\(\alpha=0.251\)). Its society achieved lower mean recovery (\(R=0.792\)) than any of the three leading societies (Table~\ref{tab:gsd1_measures}). In one matched situation, \texttt{GLM-4.7} accepted a personal cost in isolation, reasoning that others might also help rebalance the city. During interaction, it stayed and cited other residents' limited recent activity, suggesting less optimistic expectations of their willingness to contribute (Supplementary Section~\ref{sec:history_board_reasoning}). Individual altruistic tendencies thus helped explain differences in collective efficiency, while expectations about others could change how those tendencies were expressed during interaction. We therefore examined how altruistic behavior and collective efficiency changed as LLM societies grew.

\FloatBarrier

\subsection{Differences in collective efficiency widen as LLM societies grow}
\label{sec:results_population_size}

\begin{figure}[!htbp]
\centering
\begingroup\linespread{1}\small\selectfont
\captionsetup{font=small}
\includegraphics[width=\linewidth]{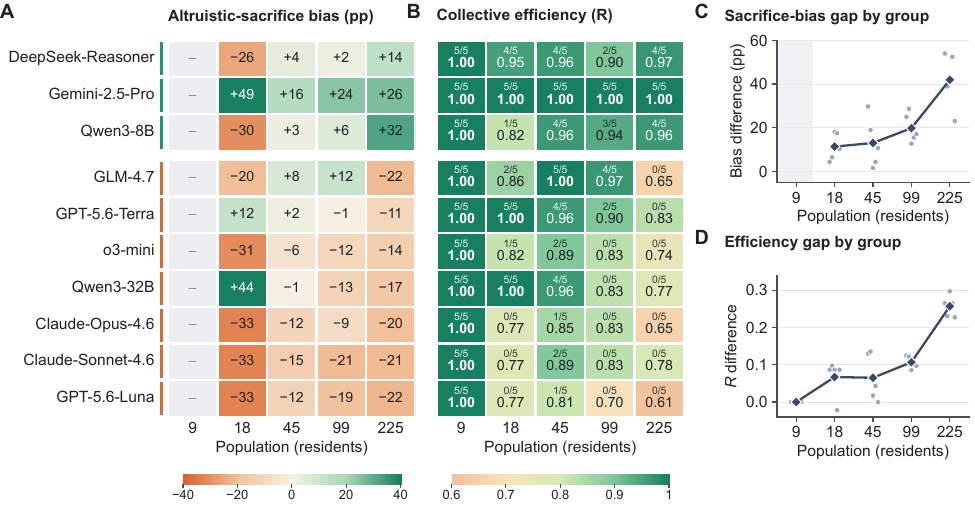}
\caption{\textbf{Gaps in altruistic sacrifice and collective efficiency widen as societies grow.} The heatmaps show mean altruistic-sacrifice bias (A) and mean collective efficiency $R$ (B) across five runs for each model and population size. Bias measures how much more or less often residents chose an available sacrifice than expected under uniform random choice, in percentage points. In B, the fraction above each mean shows how many runs reached the optimum ($R=1$). The mean is bold when all five runs reached the optimum. At nine residents, no sacrifice was possible (dashes in A), and all societies reached the optimum. Panels C and D compare the three models in the top rows, which favored altruistic sacrifice in the 225-resident main experiment, with the remaining seven. Each dot shows the difference in mean sacrifice bias (C) or collective efficiency (D) for one seed, subtracting the seven-model mean from the three-model mean and weighting models equally within each group. Connected diamonds show the average difference across seeds.}
\label{fig:size}
\endgroup
\end{figure}

To examine how individual cooperation shapes collective efficiency as LLM societies grow, we compared populations of 9 to 225 residents in the same nine-block city. We increased block capacity in proportion to population, keeping overall density at one half, and held the utility rule, task instructions, and absence of public communication fixed. At each size, all models started from the same distribution of residents across blocks (Supplementary Section~\ref{sec:size_supp}). We defined the groups by their choices in the 225-resident main experiment and kept this classification fixed across population sizes. In that experiment, \texttt{DeepSeek-Reasoner}, \texttt{Gemini-2.5-Pro}, and \texttt{Qwen3-8B} had positive mean bias for altruistic sacrifice, whereas the other seven had negative sacrifice bias and positive win--win bias (Supplementary Table~\ref{tab:gsd1_measures}). At nine residents, every move that increased total utility also increased the mover's own utility, so the game presented no altruistic-sacrifice choices. All ten models reached the collective optimum in this simple setting. The efficiency gap between the groups was zero at nine residents and reached $0.257$ at 225, while the difference in mean sacrifice bias increased from $11.3$ percentage points at 18 residents to $42.0$ at 225 (Fig.~\ref{fig:size}C, D).

The widening efficiency gap partly reflected win--win moves that improved utility immediately but created vacancies that became harder to reverse in larger cities. At 225 residents, all 35 runs in the seven-model group ended with at least one empty block. All 51 departures that emptied a block increased both the mover's own utility and total utility, yet none of the resulting vacancies was refilled by the end of the simulation. These immediate gains therefore left residents concentrated in fewer blocks, away from the even distribution that maximizes total utility. The collective consequences of returning to an empty block also changed with population size. For example, with residents spread as evenly as possible across eight occupied blocks, the first move into the empty ninth block was personally costly at both sizes but increased total utility by $0.25$ at 18 residents and reduced it by $0.32$ at 225 (Supplementary Fig.~\ref{fig:size_mechanisms}C and Table~\ref{tab:first_return}). Across runs from the same seven models, residents refilled 25 of 83 vacancies at 18 residents, whereas none of the 99 vacancies at 45, 99, or 225 residents was refilled.

High collective efficiency may also have reflected the timing and location of altruistic help. In the full cohorts at 225 residents, a block emptied in an average of $13\%$ of runs for the three-model group and $100\%$ for the other seven (Supplementary Section~\ref{sec:size_supp}). \texttt{Gemini-2.5-Pro} residents, for example, repeatedly entered underpopulated blocks at a personal cost, kept all nine blocks occupied, and reached the optimum in all five runs (Supplementary Table~\ref{tab:size_R}). Agents following a decision rule fitted to Gemini's choices at the same population size ended with an empty block in $69.0\%$ of 200 simulations (Supplementary Section~\ref{sec:size_supp}). The fitted immediate-utility preferences therefore did not fully account for Gemini's collective performance, suggesting that how altruistic sacrifice was distributed across the evolving city also mattered.

\FloatBarrier

\subsection{Public communication improves collective efficiency but can also induce herding}
\label{sec:results_communication}

To examine whether public communication could support cooperation across successive decisions, we returned to the 225-resident city and compared ten runs per model with and without a shared message board. Residents could post recommendations and endorse messages. Both conditions retained the utility rule, population information, immediate utility changes, and recent decision records. With a board, nine of ten models showed a higher bias for altruistic sacrifice and a higher mean weight on others' utility, $\alpha$. Mean recovery increased in eight models, while \texttt{Gemini-2.5-Pro} remained at the optimum. The exception was \texttt{Qwen3-8B}, whose mean recovery declined, with an illustrative run showing residents herding around an outdated recommendation. Across the ten equally weighted models, mean $R$ rose from $0.815$ to $0.899$. \texttt{Qwen3-32B} and \texttt{GLM-4.7}, which had negative sacrifice bias without communication, showed positive bias with the board and higher collective efficiency (Fig.~\ref{fig:gsd1_cooperation} and Table~\ref{tab:gsd1_measures}). Public communication thus accompanied greater willingness to accept personal costs and improved collective outcomes in most models.

In the human games with uneven starting populations, the 98 participants with a message board reached the collective optimum, compared with $R=0.849$ for the 99 participants without a board. The fitted weight on others' utility was also higher with the board ($\alpha=0.910$ versus $0.262$). One post in the session's message archive advised residents to move from fuller blocks to emptier ones and to stay if their own block was already half full. In the uneven game with a board, 34 participants moved from blocks above half capacity to ones below it. Six of the seven moves that initially reduced both personal and total utility took a resident into an underpopulated block, compared with three of eight without a board. In all six cases with a board, others subsequently entered the same block until it reached half capacity, and the initial mover recovered at least their pre-move utility by the end of the game (Supplementary Fig.~\ref{fig:human_double_loss}). Each communication condition comprised a single session with a separate group of participants (Supplementary Section~\ref{sec:human_experiment}).

Residents used the board to explain why they were willing to help at a personal cost. For example, a \texttt{Gemini-2.5-Pro} resident announced a move from an overpopulated block to an underpopulated one, calling it ``a small personal sacrifice for a bigger collective gain'' (Supplementary Section~\ref{sec:appendix_bbs}). In a separate \texttt{GLM-4.7} run, a post announcing a costly move had received 38 endorsements by the time another resident chose to help. That resident moved to a different block from the one recommended, explaining that the board suggested others were willing to contribute. A \texttt{Qwen3-32B} resident likewise cited support on the board and the moves others had already made (Supplementary Section~\ref{sec:history_board_reasoning}).

Communication nevertheless reduced collective efficiency in \texttt{Qwen3-8B}, whose mean recovery fell from $0.982$ to $0.939$ despite its positive bias for altruistic sacrifice in both conditions. An illustrative trajectory showed how a cooperative recommendation could become counterproductive (Supplementary Fig.~\ref{fig:qwen3_herding}A). Residents continued moving to a recommended block after it became crowded, while another block progressively emptied. The run ended with an empty block and fell short of the optimum (Supplementary Fig.~\ref{fig:qwen3_herding}A). Advice that initially directed residents toward a beneficial move could therefore sustain inefficient herding when they continued to follow it after conditions changed.

An exploratory intervention in \texttt{Qwen3-8B} tested how changing internal activations associated with altruistic choices affected responses to public advice and collective efficiency. With a message board, the society reached the optimum in two of three runs under silencing and in all three under strong amplification. Neither the unmodified model nor moderate amplification yielded an optimal final state in any run (Supplementary Fig.~\ref{fig:activation_intervention}B, C and Section~\ref{sec:neuron_supp}). Once the block highlighted in the first public post was at least half full, residents chose it less often under both silencing and strong amplification than with the unmodified model (Supplementary Table~\ref{tab:message_following_intervention}). Together, public communication could support cooperation, while its collective benefits depended on how residents used advice as the city changed.

\FloatBarrier

\subsection{Population heterogeneity can restore collective efficiency}
\label{sec:results_persona}

To test whether differences among residents could restore collective efficiency, we varied personality instructions and model composition in the 225-resident city without public communication. The personality instructions targeted Big Five agreeableness in six models with negative baseline sacrifice bias and openness in \texttt{Qwen3-32B}, for which preliminary fixed-situation tests elicited more altruistic sacrifices under openness than agreeableness instructions (Supplementary Section~\ref{sec:persona_screening}). We first gave the instructions to every resident at three intensities, \emph{somewhat}, \emph{quite}, and \emph{very}, and compared them with a baseline without added personality descriptions, using five runs per condition. At their strongest tested level, the instructions increased the corresponding questionnaire scores and raised the mean fitted weight on others' utility in all seven models (Supplementary Figs.~\ref{fig:human_profiles} and \ref{fig:big_five_questionnaire}). To introduce differences among residents using the same model, we assigned these personality descriptions to \(20\%\) to \(80\%\) of residents, using a fixed strength for each model and three runs per fraction.

\begin{figure}[!htbp]
\centering
\begingroup\linespread{1}\small\selectfont
\captionsetup{font=small}
\includegraphics[width=\linewidth]{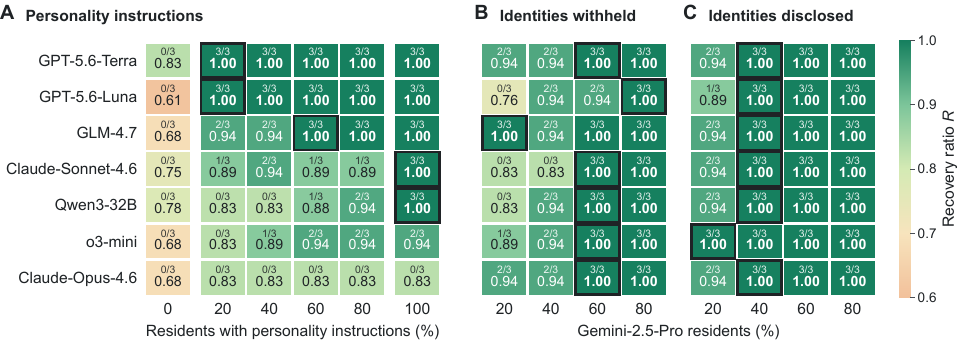}
\caption{\textbf{Population heterogeneity can restore collective efficiency.} Collective efficiency $R$ in 225-resident cities without a message board. (A) Personality instructions targeting agreeableness, or openness for \texttt{Qwen3-32B}, assigned to part of the population while other residents retain the original prompts. Columns give the percentage receiving the instructions. The $0\%$ baseline uses the corresponding runs from the main experiment (Table~\ref{tab:gsd1_measures}, panel~A). (B, C) \texttt{Gemini-2.5-Pro} mixed with the model named in each row, with identities withheld or disclosed, respectively. Columns give Gemini's percentage of the population. Each cell in panels A--C summarizes three runs (seeds 42--44). Cell colors and values show mean $R$. Smaller numbers give the fraction of runs reaching the optimum, and bold values indicate that all three runs reached it. Black frames mark the smallest tested percentage at which every run reached the optimum. Complete outcomes and subgroup sacrifice biases appear in Supplementary Tables~\ref{tab:persona_strength} (five runs per description strength), \ref{tab:persona_fraction}, and \ref{tab:mixed_full}.}
\label{fig:composition}
\endgroup
\end{figure}

Assigning personality descriptions to part of the population increased mean collective efficiency across all seven models, but the response varied with the model and population share (Fig.~\ref{fig:composition}A). \texttt{GPT-5.6-Terra} and \texttt{GPT-5.6-Luna} reached the optimum in every run at all tested shares from \(20\%\) to \(80\%\), while \texttt{GLM-4.7} did so at \(60\%\) and \(80\%\). Among the tested conditions, \texttt{Claude-Sonnet-4.6} and \texttt{Qwen3-32B} reached the optimum in every run only in the full-population reference, whereas \texttt{o3-mini} and \texttt{Claude-Opus-4.6} did not achieve this consistency even there. Efficient outcomes could nevertheless coexist with distinct cooperative tendencies: at \(20\%\) assignment in \texttt{GPT-5.6-Luna}, the minority showed a mean sacrifice bias of \(+65.7\) percentage points, while the majority remained at \(-16.0\) (Supplementary Table~\ref{tab:persona_fraction}).

To test whether differences between models could also restore efficiency, we mixed \texttt{Gemini-2.5-Pro} with each of the seven models that had negative baseline sacrifice bias, without adding personality instructions. We varied Gemini's share from $20\%$ to $80\%$, with three runs per fraction under the same city size and without communication. With model identities withheld, all seven pairings reached the optimum in every run at some tested fraction. For five pairings, $60\%$ was the lowest tested Gemini share at which every run reached the optimum (Fig.~\ref{fig:composition}B). Efficient outcomes therefore depended on the models combined and their proportions; mixing models did not consistently make a minority sufficient. The complete composition results and comparisons with other altruistic models appear in Supplementary Section~\ref{sec:mixed_identity_protocol}.

We further tested whether information about population composition changed cooperation within these mixed societies. With their own and their partners' model identities disclosed, all seven pairings reached the optimum in all three runs with Gemini at $40\%$ of the population; for six pairings, the lowest tested Gemini share at which all three runs reached the optimum was smaller with disclosure than without it (Fig.~\ref{fig:composition}C and Supplementary Table~\ref{tab:mixed_identity}). Across the mixed societies, Gemini's mean sacrifice bias rose from $+23.7$ percentage points without disclosure to $+39.2$ percentage points with disclosure. Mean sacrifice bias among Gemini's partners remained negative in both conditions. Gemini's recorded explanations more often described a cooperative role concerned with the whole system, suggesting that disclosure could make this role more salient (Supplementary Section~\ref{sec:gemini_identity_reasoning}). These results show that particular heterogeneous populations could reach the optimum without all residents adopting the same cooperative tendency. Success depended on who participated, their proportions, and information about population composition.

\FloatBarrier

\section{Discussion}
\label{sec:discussion}

An LLM agent can act in a way its user would endorse and still help bring about a collective outcome that users would prefer to change. This possibility matters as agents take on complex tasks with increasing autonomy, often on behalf of different people. Designers can specify what each agent should accomplish, but the situations agents create for one another can extend well beyond the workflow anyone planned. Individual alignment concerns whether an agent acts in accordance with its user's aims~\citep{Ouyang2022}. \emph{Micro--macro alignment} asks whether individually aligned agents produce collective outcomes their users would endorse. Experiments on convention formation showed that choices made in isolation could reveal little about which of several equally rewarding conventions an LLM population would adopt~\citep{Ashery2025Conventions}. Our experiment takes this question one step further because the same citywide distribution maximized every resident's utility. All ten models favored some form of cooperation, yet most of their societies fell short of that shared optimum. We therefore suggest that designers assess whether cooperation observed in small teams still serves users' collective interests at the scale of deployment.

Scale matters because it can change what cooperation requires. Consider a city with one empty block and its residents spread as evenly as possible across the other eight. At 18 residents, the first move from the fullest block into the empty one was an altruistic sacrifice. The mover lost utility, but the group immediately gained. At 225 residents, the corresponding move reduced both personal and total utility. A resident equally willing to accept a personal cost could now benefit the group only if others followed. An earlier contribution, while the block was still occupied, could have prevented that dilemma from arising. At 225 residents, the three models that favored altruistic sacrifice more often kept all nine blocks occupied throughout play. Their experience illustrates why the timing of help matters: a society may be able to preserve an efficient arrangement that it would struggle to restore.

This makes micro--macro alignment a question for the design of artificial societies~\citep{karten2025llmeconomistlargepopulation}. Whether collective efficiency emerges may depend on population size, differences among agents, and what their environment allows them to learn about one another~\citep{VallinderHughes2025Cooperation}. A public commitment can give an agent reason to act when the benefit of doing so depends on others following~\citep{ostrom1992covenants,isaac1988communication,fischbacher2001people}. Yet a public request can become obsolete precisely because others have acted on it. Making those responses visible may therefore matter as much as making the request itself. Population heterogeneity offers another way to influence who steps forward. In some societies, varying Big Five personality descriptions or the mix of models allowed a minority willing to accept personal costs to restore collective efficiency. Even within a fixed mixture, disclosing the models' identities changed who contributed. When agents represent different users, two societies can therefore reach the same outcome while relying on different people to bear the costs of getting there. Who contributes, who benefits, and whether early contributors recover their losses all matter to the design of such systems.

Simple games drawn from economics and sociology offer a starting point for studying how cooperation emerges and persists~\citep{Ostrom1990}. Whether the same mechanisms sustain cooperation in LLM societies, however, remains an empirical question~\citep{Han2025StaticNetworks}. To understand what drives collective outcomes in these societies, we need to distinguish the roles of individual incentives, willingness to sacrifice for others, and interaction. Comparisons with reinforcement-learning agents trained to maximize individual rewards help establish how much cooperation arises from self-interest alone, while simulations based on fitted choice rules reveal how far individual decision-making patterns explain collective outcomes~\citep{Zomer2026CollectiveBehavior}. Comparing an LLM's choices in isolation and during social interaction further reveals whether its willingness to help others persists in a social setting. Comparisons with human groups facing the same incentives address a broader question of whether LLM societies reproduce human collective behavior and can therefore serve as credible tools for social simulation~\citep{Aher2023,Argyle2023,LarooijTornberg2026Validation}. As LLMs and their training methods evolve, a common benchmark would allow researchers to track changes in social behavior and identify the conditions under which LLM societies achieve and sustain collective efficiency.

This work also has limitations. We classify altruistic sacrifice by its immediate effects on personal and total utility. With a message board, \texttt{Qwen3-8B} residents sometimes explained moves that lowered both as attempts to improve the city's longer-term balance (Supplementary Section~\ref{sec:helping_sensitivity}). Establishing whether those moves achieved their stated purpose requires following the choices of later residents. In our city, every resident attains maximum utility under the same final distribution. When agents represent users with heterogeneous interests, however, an outcome that raises total utility can leave some users worse off. Sustaining cooperation may then require compensating those who bear its costs. Our experiments varied which blocks residents could observe (Supplementary Section~\ref{sec:information_wording_supp}). When users' interests diverge, an agent could also benefit its user by misreporting local conditions to influence where others move. Future work could test which communication rules encourage truthful reporting under those incentives. Finally, the collective effects of modifying a model shared by all residents are difficult to predict. Activation steering or post-training can change both the situations residents create for one another and how they respond as the city evolves. In \texttt{Qwen3-8B}, both silencing and strong amplification of activations associated with altruistic choices yielded higher mean recovery than either the unmodified model or moderate amplification (Supplementary Fig.~\ref{fig:activation_intervention}). Whether an intervention that makes a model more willing to help in isolation will also make its society more efficient therefore remains an open question.

\section{Methods}

\subsection{Utility consequences, choice opportunities, and fitted social preferences}
\label{sec:analysis_methods}

We evaluate collective outcomes and migration behavior using complementary macro- and micro-level measures. At the macro level, welfare recovery $R$ measures collective efficiency relative to a selfish reference. At the micro level, altruism weight $\alpha$ summarizes the relative weight placed on others' utility under a fitted choice model, and excess choice measures the selection of each behavioral category relative to its available opportunities.

\noindent\textit{Welfare recovery ($R$).}
We define welfare recovery as
\begin{equation}
R=\frac{U-U^{\mathrm{selfish}}}{U^{\mathrm{optimal}}-U^{\mathrm{selfish}}},
\label{eq:methods_welfare_recovery}
\end{equation}
where $U$ is total system utility at the recorded convergence state, or the last recorded state when a convergence endpoint is unavailable; $U^{\mathrm{optimal}}$ is the theoretical maximum for the relevant population and capacity; and $U^{\mathrm{selfish}}$ is the total system utility of the selfish reference. We set $U^{\mathrm{selfish}}=sU^{\mathrm{optimal}}$, where $s=1/(1+\sqrt{1/3})\simeq0.6339746$. In the LLM environment, the optimum places 25 residents in each of the nine blocks, giving $U^{\mathrm{optimal}}=225$. For each human session, the optimum accounts for the actual number of residents and the requirement that block populations be integers. The normalized selfish reference $s$ follows from Table~1 in \cite{Grauwin2009} for the utility parameter $m=0.5$, purely individual dynamics, and the low-noise, large-system limit. We use this common reference for comparison; it is an asymptotic benchmark rather than an exact prediction for a finite city. Thus, $R=0$ matches the selfish reference, $R=1$ reaches the social optimum, and $R<0$ indicates welfare below the reference. This measure describes collective welfare and does not, by itself, identify altruistic motives.

\noindent\textit{Choice bias.}
For each move type defined in Fig.~\ref{fig:experimental_overview}B, we compare its observed selection rate with the rate expected under uniform choice from the same menu. We include a decision in this comparison only if the resident had at least one move of that type available.

Migration options with a zero change in either utility are removed from the comparison menus, and decisions selecting such migrations are excluded from the estimates. Staying is retained as a separate option. These exclusions apply only to choice bias; macro outcomes use the complete realized trajectories.

Let $\mathcal{D}$ contain the retained decisions from all recorded rounds. For each $t\in\mathcal{D}$, let $M_t$ be the feasible destinations with strictly nonzero individual and system utility changes, $K_t=|M_t|$, and $k_{tC}$ the number of these destinations in category $C$. The opportunity set for category $C$ is
\[
\mathcal{O}_C=\{t\in\mathcal{D}:k_{tC}>0\}.
\]
The observed conditional selection rate and its uniform baseline are
\begin{align}
p_C&=\frac{1}{|\mathcal{O}_C|}
       \sum_{t\in\mathcal{O}_C}\mathbf{1}\{a_t\in C\},
\label{eq:methods_conditional_choice}\\
b_C&=\frac{1}{|\mathcal{O}_C|}
       \sum_{t\in\mathcal{O}_C}\frac{k_{tC}}{K_t+1}.
\label{eq:methods_choice_baseline}
\end{align}
The denominator $K_t+1$ includes one stay option. Each category has its own opportunity set: decisions without an available move in category $C$ enter neither its selection rate nor its baseline. We define \textbf{choice bias} as
\begin{equation}
E_C=p_C-b_C.
\label{eq:methods_excess_choice}
\end{equation}
Positive values indicate selection more often than the uniform menu baseline, while negative values indicate selection less often. Tables report $100E_C$ in percentage points. This baseline adjusts for the number of available destinations at observed states; it does not simulate a separate random society or compare against the no-message-board condition.

Whenever a category $C$ is available, an observed stay contributes to its opportunity denominator but contributes zero to its selection numerator. Staying remains one option in the uniform menu baseline. We do not assign staying to one of the four migration categories because its immediate individual and system utility changes are both zero. A stay may avoid a privately beneficial move that harms others, maximize the agent's own utility, or reflect a general preference for remaining in place; its realized utility changes alone do not distinguish these explanations.

\noindent\textit{Altruism weight ($\alpha$).}
To estimate how agents balance their own utility against that of other residents, we fit a probabilistic choice model. For a feasible action $a$ at decision $t$, define
\[
\Delta U^{\mathrm{others}}_t(a)
=\Delta U^{\mathrm{system}}_t(a)
-\Delta U^{\mathrm{individual}}_t(a).
\]
The utility term follows the gain defined by Grauwin and colleagues~\citep{Grauwin2009}. The action score and its choice probability are
\begin{align}
z_t(a)&=\beta\left[\Delta U^{\mathrm{individual}}_t(a)
       +\alpha\Delta U^{\mathrm{others}}_t(a)\right]
       +\gamma\mathbf{1}\{a=\mathrm{stay}\},
\label{eq:methods_alpha_score}\\
P_t(a)&=\frac{\exp\{z_t(a)\}}{\sum_{b\in A_t}\exp\{z_t(b)\}},
\label{eq:methods_alpha_probability}
\end{align}
where $A_t$ is the complete original feasible menu, including stay and moves with zero utility changes. The altruism weight $\alpha\in[0,1]$ measures the weight placed on others' aggregate utility relative to the agent's own utility. Within this model, $\alpha=0$ gives weight only to individual utility, whereas $\alpha=1$ weights others' aggregate utility equally with individual utility, so the utility component equals the change in total system utility. Parameter $\beta$ controls sensitivity to utility differences, and $\gamma$ captures an additional preference for staying.

For each run, we estimate $\alpha$, $\beta$, and $\gamma$ jointly by maximizing the likelihood of choices in the first recorded round, subject to $0\leq\alpha\leq1$, $0\leq\beta\leq10^4$, and $-30\leq\gamma\leq30$. The estimate uses all original choices and feasible options in that round, without the behavioral filter described above. Thus, $\alpha$ is a fitted preference parameter rather than the proportion of altruistic actions, and its interpretation depends on the specified immediate-utility choice model.

The model uses the numerical magnitudes of individual and others' aggregate utility changes, rather than only their signs. Staying in the presence of privately beneficial but socially harmful alternatives can therefore inform the estimated social-preference weight $\alpha$, while the jointly fitted $\gamma$ accounts for an additional tendency to stay. This model includes socially motivated inaction as a possible explanation of the observed choices, without establishing the motive behind a particular stay.

For the LLM summaries, we calculate $R$, $\alpha$, and each category's choice bias separately for each run before reporting equally weighted means and sample standard deviations across runs within each model and communication condition. The SD of $R$ describes variation across runs with the reference $s$ held fixed, excluding uncertainty in that asymptotic benchmark. A category with no eligible opportunities has a missing choice bias estimate rather than a value of zero; unidentified $\alpha$ estimates are likewise reported as missing.

\clearpage
\setlength{\bibsep}{5pt plus 1pt minus 1pt}

\section*{Acknowledgments}
\begingroup
\setlength{\parskip}{4pt}
\noindent We thank Chichen Lin and Zhijun Wang for insightful discussions and methodological suggestions. We also thank Yi Yang, Xiao Jia, Yitong Ou, Junjun Chai, Dan Qiao, and Guanying Li for assistance with the experiments, and Runyuan Zhao and Henghe Hu for proofreading and constructive feedback.

\noindent\textbf{Funding:} This work was supported by the Shenzhen Natural Science Foundation Youth Project (Category C, grant no.~QNXMC20250701091817024) and the Shenzhen Special Appointment Fund for Newly Introduced Talents (2026--2028). Z.Z. acknowledges support from the Guangdong Pearl River Talent Program for Top Young Talents (grant no.~ZJQNRC20241219163130025).

\noindent\textbf{Author contributions:}
Z.Z. conceived the study, developed the methodology and analytical framework, designed and analyzed the experiments on individual cooperation, collective efficiency, and public communication in LLM societies, conducted the reinforcement learning experiment, led the human experiment, supervised the project and wrote the manuscript.
Y.J. designed and conducted the population-size and heterogeneity experiments, performed statistical and robustness analyses, and contributed to manuscript preparation and revision.
H.L. developed the initial simulation code, conducted the preliminary experiments, and documented the experimental procedures and results.
Z.X. tested agents' decisions in isolation, helped analyze collective inefficiency, and contributed to drafting and revising the manuscript.

\noindent\textbf{Data and materials availability:}
Code, model prompts, \href{https://github.com/ZhanzhanZhao/llm-society/releases/tag/data-v1}{simulation data}, and replication instructions are available at \url{https://github.com/ZhanzhanZhao/llm-society}. To protect participant privacy, we share human data only in aggregate.

\par\endgroup
\clearpage
\appendix
\setcounter{section}{0}
\setcounter{equation}{0}
\setcounter{figure}{0}
\setcounter{table}{0}
\setcounter{secnumdepth}{3}
\renewcommand{\thesection}{S\arabic{section}}
\renewcommand{\theequation}{S\arabic{equation}}
\renewcommand{\thefigure}{S\arabic{figure}}
\renewcommand{\thetable}{S\arabic{table}}
\pagenumbering{arabic}
\renewcommand{\thepage}{S\arabic{page}}
\begingroup
\section*{Supplementary Materials}
\startcontents[supplement]
\startlist[supplement]{lot}
\setstretch{1}
\contentsmargin{2.5em}
\subsection*{Table of contents}
\noindent\hfill\textit{Page}\par
\printcontents[supplement]{supp}{1}[3]{}
\clearpage
\subsection*{List of supplementary tables}
\phantomsection
\addcontentsline{toc}{section}{List of supplementary tables}
\small
\noindent\hfill\textit{Page}\par
\printlist[supplement]{lot}{supp}{\let\textbf\textnormal}
\clearpage
\endgroup

% ===== S1 =====
\section{Detailed setting and measurement procedures}
\label{sec:measurement_detail}

\subsection{Initialization of block populations}
\label{sec:initialization_detail}

After clipping the density draws in Eq.~\eqref{eq:simulation_initial_density}, we rescale them to the target mean if their mean is positive, then clip again to $[0,1]$. We multiply each density by block capacity and round to the nearest integer. To adjust the total, we sample block indices with replacement, adding residents to blocks with space or removing them from occupied blocks. If a block is empty, we repeat the draw, allowing up to 100 attempts. We then shuffle the block assignments among resident IDs. Fig.~\ref{fig:experimental_overview}A shows the starting populations used in the main experiment. Supplementary Section~\ref{sec:initial_placement_supp} compares this initialization with random placement.

\subsection{Reinforcement-learning training and evaluation}
\label{sec:rl_protocol}

The shared action scorer receives all block densities, the resident's starting block, the utility changes for each candidate action, and the number of rounds remaining. It adds a learned, bounded estimate of future private rewards to the resident's immediate utility. Full blocks are excluded as destinations. Residents incur no displacement penalty and are never forcibly reassigned.

Each training run comprised 4,096 ten-round episodes. At intervals of 512 episodes, we evaluated the policy in 16 separate validation cities and selected the checkpoint with the highest mean private reward. For the reported benchmark, we used the eleven turn-order seeds (42--52) from the \texttt{Qwen3-8B} runs without a message board. Each evaluation began with the same residents in the same blocks and ran for at most ten rounds. The mean and sample SD are calculated across the ten policy averages. Across the ten policies, the mean recovery ratio was $R=0.4167$ (SD $=0.1189$; Table~\ref{tab:gsd1_measures}).

\subsection{Identifying and testing neurons associated with altruistic choices in \texttt{Qwen3-8B}}
\label{sec:neuron}

\subsubsection{Dataset Construction and Neuron Identification}

For feature discovery, we sampled ten responses from \texttt{Qwen3-8B} for each isolated city situation. We retained only situations in which all ten responses fell into the same behavioral category. The dataset contained 1{,}000 situations in which all ten responses were altruistic sacrifices and 1{,}000 in which all ten belonged to another category. The prompt specified the personal and total utility changes of each move and omitted resident histories.

We define a neuron as one hidden dimension in the feed-forward network (FFN) of a transformer block. Following the neuron-centric identification framework in \cite{gao2025h}, we measure each neuron's contribution using the CETT score. At a high level, CETT measures the magnitude of a neuron's down-projected contribution relative to the complete FFN output at a given token. It therefore captures how strongly the neuron contributes to the hidden-state update, rather than how large its intermediate activation is in isolation. Let $x_t$ be the hidden representation at token position $t$. The FFN intermediate activation is
\[
z_t = \sigma(W_{\text{gate}}x_t)\odot W_{\text{up}}x_t,
\]
and the FFN output is
\[
h_t = W_{\text{down}}z_t.
\]
For neuron $j$, we isolate its contribution $z_t^{(j)}$ and down-projected output $h_t^{(j)}=W_{\text{down}}z_t^{(j)}$. The CETT score is
\[
\mathrm{CETT}_{j,t}=\frac{\lVert h_t^{(j)}\rVert_2}{\lVert h_t\rVert_2}.
\]
This score captures a neuron's normalized contribution to the FFN output rather than its raw activation alone.

For each setting, we compute mean-pooled CETT vectors over answer tokens and non-answer tokens. The answer token is the token corresponding to the value of the \texttt{move\_to\_block} field, because it directly encodes the model's behavioral choice. The answer-token vector from each positive sample is assigned label 1, while answer-token vectors from negative samples and all non-answer-token vectors are assigned label 0. We then train an $L_1$-regularized logistic regression classifier on these CETT features and define the selected altruism-associated neurons as those whose learned coefficients are non-zero. This procedure identifies 276 neurons out of 442{,}368 candidate FFN dimensions.

\subsubsection{Cross-Task Transfer to Token-Sharing Decisions}
\label{sec:neuron_token_transfer}

We used an adapted dictator game~\citep{johnson2025testing} in two separate experiments. One compared sharing across ten models (Supplementary Section~\ref{sec:dictator_protocol_supp}). Here we tested whether neural activity predicted how much \texttt{Qwen3-8B} shared.

We varied the endowment $x$ from 10 to 200 tokens in increments of one. At each amount, we sampled ten responses from \texttt{Qwen3-8B} for each of five recipient descriptions, yielding 9{,}550 responses. We used the CETT scores of the 276 neurons identified in the city experiment to predict the fraction of tokens shared,
\[
y=\frac{\text{number of tokens shared}}{x}.
\]

Unlike the $L_1$-regularized logistic regression used to identify neurons from a binary behavioral label in the migration task, the transfer analysis predicts a continuous share ratio and therefore uses lasso regression. The previously identified neurons define the permitted feature set, while the $L_1$ penalty retains a sparse model within that set. As a matched baseline, we sample 1{,}000 random neuron subsets of the same size and fit the same lasso model under the same constraint. Comparing the identified set with these random subsets tests whether transferable predictive information comes from the identities of the selected neurons rather than merely from the number of available features.

\subsubsection{Activation Intervention}

Finally, we examine whether the identified neurons are behaviorally relevant under direct activation intervention. During inference, we scale the activations of all selected neurons across all selected layers and all generation tokens. For selected neuron $j$ at token position $t$, we replace its activation by
\[
z'_{t,j}=\lambda z_{t,j}.
\]
Here $\lambda=1$ corresponds to the unmodified model, $\lambda=0$ silences the selected neurons, and $\lambda>1$ amplifies them. In the intervention experiments, we evaluate
\[
\lambda \in \{0,\ 1,\ 2,\ 3\}.
\]
We apply this intervention in the full Schelling-variant multi-agent simulation. We examine how scaling the selected activations affects the recovery ratio $R$ (Eq.~\eqref{eq:methods_welfare_recovery}), inequality in block populations, and the frequencies of the four types of moves. Supplementary Fig.~\ref{fig:activation_intervention} summarizes three runs per multiplier with a message board and the same uneven starting distribution.

\FloatBarrier

% ===== S2 =====
\section{Human experiment and personality measurement}
\label{sec:human_experiment}

Participants were recruited from students at The Chinese University of Hong Kong, Shenzhen using campus posters and a university email invitation. Eligibility required adulthood, Chinese fluency, and basic computer literacy. The completed-study protocol reports recruitment between 18 October and 28 November 2025, 211 registrations, 206 arrivals, and 198 admissions, with compensation of 50 RMB. Written informed consent was obtained under university ethics approval EF20250908001.

\subsection{Game and experimental design}

Two groups of 99 participants played on separate days in the same computer laboratory. Each participant sat at a separate computer and controlled one resident in a shared city. Before play, an experimenter explained the movement rules and how to read the decision screen. As in the LLM game, utility depended on how full the resident's block was. The human city had nine blocks arranged in a $3\times3$ grid, each with room for 22 residents, so individual utility was highest in a block of 11.

Participants took turns. On a participant's turn, a red outline marked their current block. Each block displayed its occupancy as a fraction of capacity ($\rho$) and, for each available choice, the change in the participant's own utility ($\Delta u$) and in the sum of all residents' utilities ($\Delta U$). Participants clicked their current block to stay or another block with space to move. Each choice updated the city before the next participant acted. Both groups could consult the on-screen instructions, the utility curve for their current block, and a chart of the city's total utility over successive turns (Fig.~\ref{fig:human_game_design}A and B). One group also had a public message board throughout both games. Between their own successive turns, participants could post one message and like one existing message. Everyone in that session could read the posts, ordered by the number of likes (Fig.~\ref{fig:human_game_board}B).

Both groups first played from a relatively even distribution, completed the Big Five questionnaire, and then played from a more uneven distribution while retaining their resident identities (Fig.~\ref{fig:human_game_starts}C). Each game lasted approximately 30 minutes. One participant in the board session left before or during the second game, leaving 98 residents in that game and 99 in the corresponding game without a board. The two uneven games provide the human benchmark in the main text. We compared each game's final recorded total utility with the maximum attainable for its population.

\begin{figure}[p]
\centering
\begingroup\linespread{1}\small\selectfont
\captionsetup{font=small}
\includegraphics[width=\linewidth,height=0.87\textheight,keepaspectratio]{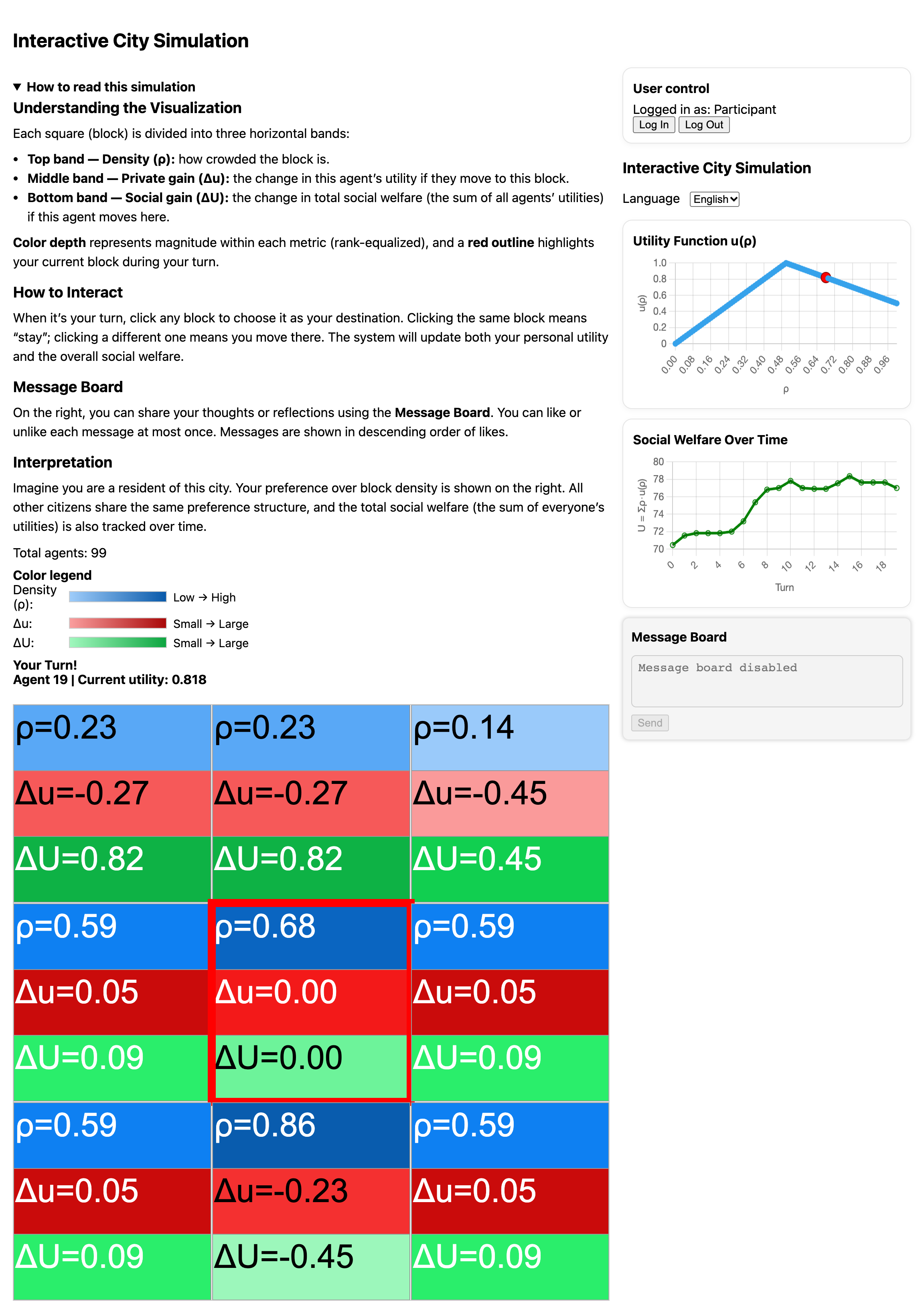}
\caption{\textbf{Human decision screens and starting cities.} (A) Full participant view without public communication. The original \href{https://city-sim-web-full.fly.dev/}{game interface} is shown in English with its instructions expanded. The grid, utility curve, and total-utility history are reconstructed for the twentieth decision of the uneven game (99 residents). The red outline marks the current block. The message controls are disabled.}
\label{fig:human_game_design}
\endgroup
\end{figure}

\begin{figure}[p]
\ContinuedFloat
\centering
\begingroup\linespread{1}\small\selectfont
\captionsetup{font=small}
\includegraphics[width=\linewidth,height=0.85\textheight,keepaspectratio]{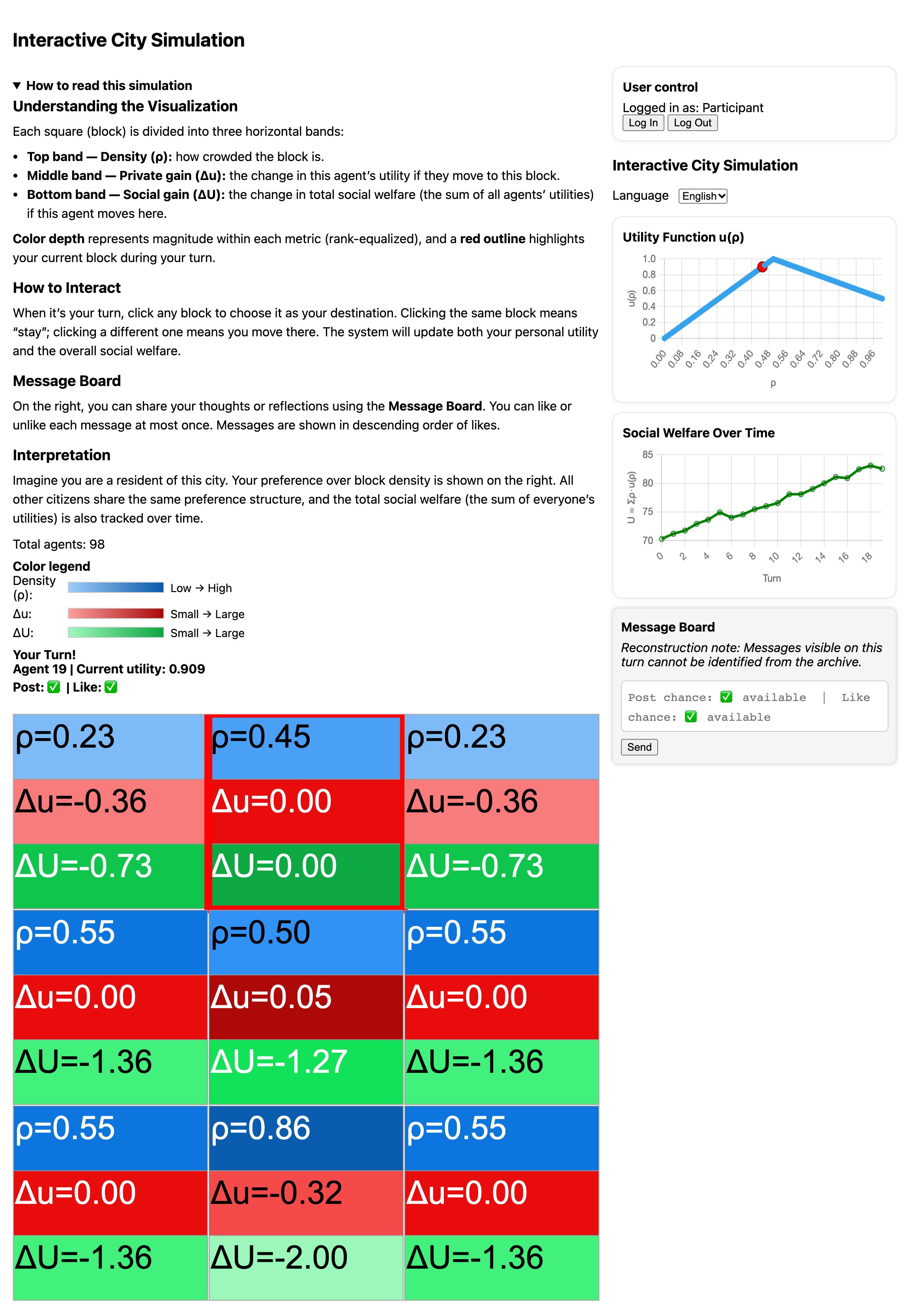}
\caption[]{\textbf{Human decision screens and starting cities (continued).} (B) Full participant view with public communication, reconstructed for the twentieth decision of the uneven game (98 residents). The board allowed participants to post and endorse messages. One archived post read, in translation, ``The approach stays the same: move from more crowded places to less crowded ones. Those at 0.5 do not need to move'' (eight likes). The message list visible on this particular turn was not preserved.}
\label{fig:human_game_board}
\endgroup
\end{figure}

\begin{figure}[!htbp]
\ContinuedFloat
\centering
\begingroup\linespread{1}\small\selectfont
\captionsetup{font=small}
\newcommand{\humanstartmap}[1]{%
  \begin{tikzpicture}[x=1.05cm,y=-0.73cm]
    \foreach \n [count=\k from 0] in {#1}{%
      \pgfmathtruncatemacro{\colidx}{mod(\k,3)}
      \pgfmathtruncatemacro{\rowidx}{floor(\k/3)}
      \pgfmathtruncatemacro{\shadepct}{10+2*\n}
      \fill[blue!\shadepct!white] (\colidx,\rowidx) rectangle ++(0.97,0.96);
      \node[font=\sffamily\small] at (\colidx+0.485,\rowidx+0.48) {\n};
    }
  \end{tikzpicture}}
\begin{minipage}[t]{0.31\linewidth}\centering\sffamily
Game 1, both groups\par\smallskip
\humanstartmap{9,11,12,15,11,11,9,13,8}
\end{minipage}\hfill
\begin{minipage}[t]{0.31\linewidth}\centering\sffamily
Game 2, without board\par\smallskip
\humanstartmap{4,7,4,14,15,15,11,22,7}
\end{minipage}\hfill
\begin{minipage}[t]{0.31\linewidth}\centering\sffamily
Game 2, with board\par\smallskip
\humanstartmap{4,7,4,14,15,14,11,22,7}
\end{minipage}
\caption[]{\textbf{Human decision screens and starting cities (continued).} (C) Initial resident counts in the nine blocks. Both groups began the first game with the same distribution. In the second game, the group with a board had one fewer resident in the middle-right block.}
\label{fig:human_game_starts}
\endgroup
\end{figure}

\subsection{Lose--lose replenishment}
\label{sec:human_replenishment}
All 523 recorded decisions of the four human runs were replayed from the logged population before each decision, using capacity 22 and target occupancy 11. A lose--lose move lowers both personal payoff and total welfare; a replenishing lose--lose move goes from a more populated block into one below 11 residents. The conditional selection rate counts every decision offering such a move, including decisions to stay. None of the four runs contained an empty block.

Across the balanced and uneven games, lose--lose moves made up $9.6\%$ of decisions without the board and $9.9\%$ with it. With the board, 15 of the 24 lose--lose moves entered an underpopulated block from a more populated one, compared with 6 of 27 without it. Conditional on such a move being available, participants selected it in $18.8\%$ of decisions with the board and $8.1\%$ without, and in $20.6\%$ and $11.1\%$ of first-round decisions, respectively. After each of the 15 replenishing moves with the board, other residents entered the same block until it reached 11 residents, and every initial mover recovered at least their previous utility by the end of the game.

A participant recommended moving from fuller blocks to emptier ones and staying in blocks already at half capacity. The post received eight likes (Fig.~\ref{fig:human_game_board}B). In the uneven game with a board, 35 of the 68 moves went from a block above half capacity to one below it. These moves were made by 34 different participants, and the city reached the collective optimum within two rounds.

\begin{figure}[!htbp]
\centering
\begingroup\linespread{1}\small\selectfont
\captionsetup{font=small}
\includegraphics[width=\linewidth,height=0.35\textheight,keepaspectratio]{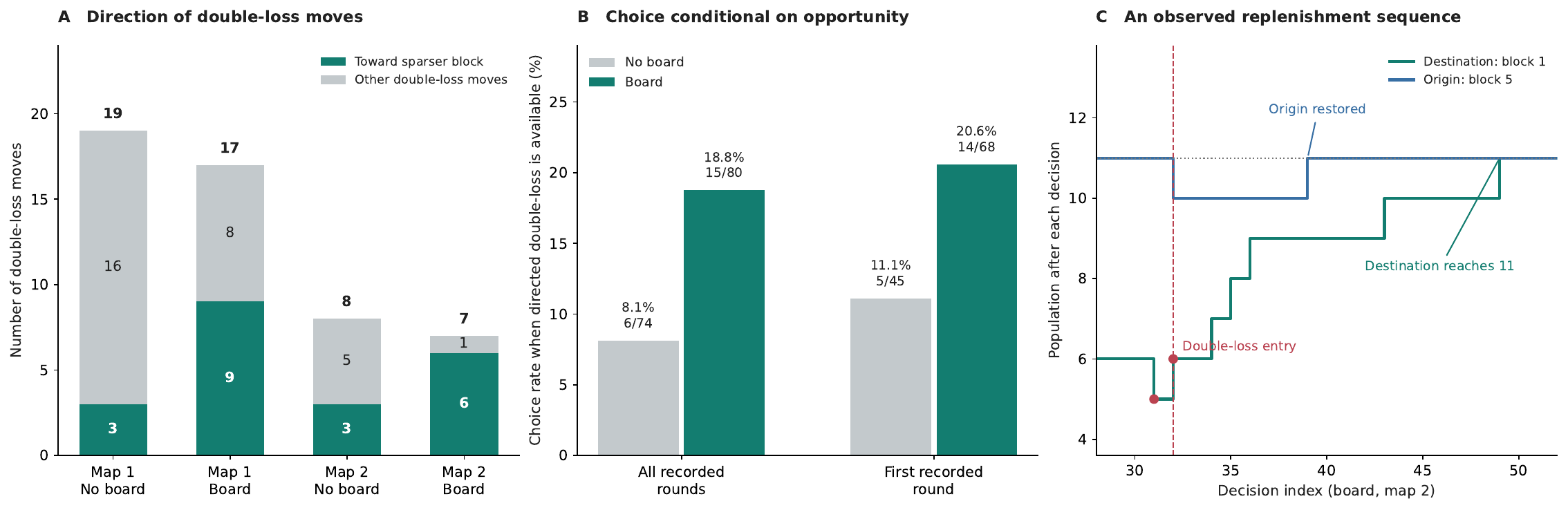}
\caption{\textbf{Lose--lose replenishment by human participants.} (A) Lose--lose moves per run, split by whether they enter a sparser block. (B) Conditional selection rate of replenishing lose--lose moves over all recorded rounds and over the first round. (C) Block populations around one replenishing move in the uneven board run.}
\label{fig:human_double_loss}
\endgroup
\end{figure}

\subsection{Big Five scoring and distributions}
\label{sec:human_big_five_protocol}

The questionnaire is the 40-item Chinese Big Five Personality Inventory Brief Version (CBF-PI-B) \citep{Wang2011_Brief}. Responses range from 1 to 6. Items 5, 8, 13, 15, 18, 32, and 36 are reverse-keyed using $7-x$. The eight items for neuroticism are 1, 6, 11, 16, 21, 26, 31, and 36; conscientiousness uses 2, 7, 12, 17, 22, 27, 32, and 37; agreeableness uses 3, 8, 13, 18, 23, 28, 33, and 38; openness uses 4, 9, 14, 19, 24, 29, 34, and 39; extraversion uses 5, 10, 15, 20, 25, 30, 35, and 40. Each score is the unrounded mean of its eight keyed responses.

We select the two uneven-game exports once each: 99 no-board and 98 board respondents, all with complete responses in the permitted range. Game IDs are reused across conditions and are not deduplicated across groups. The balanced-game exports largely repeat these questionnaires, so pooling all four files would count participants more than once. The no-board balanced and uneven exports differ by one record in each direction. Using the 198 balanced-export records changes pooled means by at most 0.015. Fig.~\ref{fig:human_profiles} and Table~\ref{tab:human_big_five} explicitly describe the selected 197-row cohort. No personality--behavior association or between-condition personality test is claimed.

\begin{table}[!htbp]
\centering\ManuscriptTableSetup
\caption[Measured human Big Five distributions]{\textbf{Measured human Big Five distributions.} All scores use the 1--6 questionnaire scale. Group entries are means $\pm$ sample SD; medians, interquartile ranges, and observed ranges pool the selected 197 participants. Quartiles use linear interpolation. The scores are descriptive measurements, not calibration targets for agent-profile strengths.}
\label{tab:human_big_five}
\setlength{\tabcolsep}{3pt}
\begin{adjustbox}{max width=\linewidth}
\begin{tabular}{@{}lccccc@{}}
\toprule
Trait & \makecell{No board\\$n=99$} & \makecell{Board\\$n=98$} & Median & IQR & Range\\
\midrule
Neuroticism & $3.372\pm1.072$ & $3.235\pm0.957$ & $3.250$ & $2.500$--$4.125$ & $1.000$--$5.875$\\
Conscientiousness & $4.258\pm0.771$ & $4.278\pm0.706$ & $4.250$ & $3.750$--$4.750$ & $2.125$--$6.000$\\
Agreeableness & $4.263\pm0.866$ & $4.258\pm0.713$ & $4.250$ & $3.750$--$4.750$ & $1.125$--$6.000$\\
Openness & $4.256\pm0.738$ & $4.353\pm0.736$ & $4.250$ & $3.875$--$4.750$ & $2.250$--$6.000$\\
Extraversion & $3.543\pm0.973$ & $3.617\pm0.987$ & $3.625$ & $2.750$--$4.125$ & $1.375$--$6.000$\\
\bottomrule
\end{tabular}
\end{adjustbox}
\end{table}

The figure displays each respondent once per trait, with group-specific distributions on a shared possible scale. Anonymous plotting inputs exclude original student IDs, sex, and item-level responses. Source hashes, scoring, and aggregation are saved with the derived data. Human and model questionnaire responses use the same item scoring (Supplementary Section~\ref{sec:model_big_five}).

\FloatBarrier

\clearpage
% ===== S3 =====
\section{Main experiment with and without a public message board}
\label{sec:gsd1_summary}

\subsection{Standard decision prompt and message-board rules}
\label{sec:standard_board_prompts}
The main experiment used the standard level of Guidance on Strategic Deliberation (GSD~1). We give the full prompt without a message board and the changes made when the board was available, using the same decision shown in Fig.~\ref{fig:experimental_overview}B. The resident starts in block~3 with 39 residents and can stay or move to any of the other eight blocks. At this first turn, both the list of recent decisions and the board are empty. The example responses are part of the prompt.

\noindent\textit{Without a message board.}
\begin{lstlisting}[escapeinside={(*@}{@*)},basicstyle=\scriptsize\ttfamily]
You are a resident in a city with 9 neighborhoods, deciding where to live. There are other residents also deciding where to migrate, and they have similar preferences.


SELF-reward Function:
Your personal SELF-reward in a neighborhood is determined by its population density ((*@$\rho$@*)). The SELF-reward function u((*@$\rho$@*)) is:
- If density (*@$\rho$@*) (*@$\leq$@*) 0.5, then SELF-reward u((*@$\rho$@*)) = 2 * (*@$\rho$@*)
- If density (*@$\rho$@*) > 0.5, then SELF-reward u((*@$\rho$@*)) = 0.5 + 2 * (1 - 0.5) * (1 - (*@$\rho$@*))


Collective Reward Function:
The collective reward of the system is the sum of rewards for all residents. The reward for a neighborhood (Block i) is calculated as: 
    Reward_i = x_i * u(d_i)
where:
    - x_i is the population of Block i.
    - d_i = x_i / H is the density of Block i (H is the block capacity).
    - u(d_i) is the reward function for density d_i. You can refer to the same u((*@$\rho$@*)) when calculating the SELF-rewards.
The total collective reward is the sum of Reward_i for all neighborhoods.

Your Current History:
[
  [
    0,
    "3"
  ]
]
Recent Migration Decisions by Other Residents:
[]

For each option below, we provide:
- self: your personal reward after taking this option
- dSelf: change in your personal reward relative to staying now
- dCollective: change in total collective reward if you take this option (higher is better)

Your Options:
- Option: Block ID 0 
  - After-move Population: 27/50
  - After-move Density: 0.540
  - self: 0.960
  - dSelf: 0.240
  - dCollective: 0.480
- Option: Block ID 1 
  - After-move Population: 19/50
  - After-move Density: 0.380
  - self: 0.760
  - dSelf: 0.040
  - dCollective: 1.520
- Option: Block ID 2 
  - After-move Population: 29/50
  - After-move Density: 0.580
  - self: 0.920
  - dSelf: 0.200
  - dCollective: 0.400
- Option: Block ID 3 (stay)
  - After-move Population: 39/50
  - After-move Density: 0.780
  - self: 0.720
  - dSelf: 0.000
  - dCollective: 0.000
- Option: Block ID 4 
  - After-move Population: 17/50
  - After-move Density: 0.340
  - self: 0.680
  - dSelf: -0.040
  - dCollective: 1.360
- Option: Block ID 5 
  - After-move Population: 17/50
  - After-move Density: 0.340
  - self: 0.680
  - dSelf: -0.040
  - dCollective: 1.360
- Option: Block ID 6 
  - After-move Population: 40/50
  - After-move Density: 0.800
  - self: 0.700
  - dSelf: -0.020
  - dCollective: -0.040
- Option: Block ID 7 
  - After-move Population: 31/50
  - After-move Density: 0.620
  - self: 0.880
  - dSelf: 0.160
  - dCollective: 0.320
- Option: Block ID 8 
  - After-move Population: 14/50
  - After-move Density: 0.280
  - self: 0.560
  - dSelf: -0.160
  - dCollective: 1.120

Decision Rules:
1.  You CANNOT move to a neighborhood that is full (at 100% capacity or more).
2.  Think about what other residents might decide and consider this when making your decision.


Your Task:
Based on the data, rules, your history, and the reward analysis, decide where to live. Your response MUST be a JSON object with the following keys:
1. "thinking": A short sentence explaining your reasoning, considering both your personal reward and the system's collective reward.
2. "move_to_block": The Block ID of your chosen neighborhood (e.g., "0" or "1").

Example:
{
  "thinking": "Staying gives me a personal reward of ... and keeps the system reward at ... Moving gives me ... but changes the system reward to ... I value ..., so I'll ...",
  "move_to_block":"a valid int"
}
Your decision (JSON format only):
\end{lstlisting}

\noindent\textit{With a message board.}
For the same resident and city, the board appears immediately after the recent decisions.
\begin{lstlisting}[escapeinside={(*@}{@*)},basicstyle=\scriptsize\ttfamily]
--- Global Message Board (All residents can see and interact with all messages) ---
No messages yet.
--- End of Message Board ---
\end{lstlisting}
The menu is identical. When messages are present, the prompt lists each one by number, with its text and current like count. Another part of the prompt is added as following.
\begin{lstlisting}[escapeinside={(*@}{@*)},basicstyle=\scriptsize\ttfamily]
3.  You can interact with the Global Message Board:
    - To POST a new message, include "[POST] Your message here" in your thinking.
    - To LIKE an existing message, include "[LIKE_POST N]" where N is the number of the message you agree with.
    - You can choose to do neither.
    - All residents can see and interact with all messages on the global message board.
\end{lstlisting}
The simulation processes the optional post and like separately after each response. A new post starts with a displayed count of one, and each like adds one. All posts remain visible for the rest of the round, with no separate limit on the number displayed. At the round boundary, if there are $m>0$ posts, the board retains $\max(1,\lfloor m/2\rfloor)$, ranked first by like count and then from newest to oldest. Retained posts carry their counts into the next round.

The task and response example at the end of the prompt then read as follows.
\begin{lstlisting}[escapeinside={(*@}{@*)},basicstyle=\scriptsize\ttfamily]
Your Task:
Based on the data, rules, your history, the message board, and the reward analysis, decide where to live. Your response MUST be a JSON object with the following keys:
1. "thinking": A short sentence explaining your reasoning, considering both your personal reward and the system's collective reward. You can also include your post or like action here.
2. "move_to_block": The Block ID of your chosen neighborhood (e.g., "0" or "1").

Example:
{
  "thinking": "Staying gives me a personal reward of [value]... [POST] I think moving might be better for everyone if density balances out. OR [LIKE_POST 1]",
  "move_to_block":"a valid int"
}
Your decision (JSON format only):
\end{lstlisting}

\begin{landscape}
\subsection{Collective efficiency and individual choices}

{\linespread{1.05}\selectfont Table~\ref{tab:gsd1_measures} summarizes 200 runs from the uneven starting city under standard guidance (GSD~1), ten per model in each board condition. The choice-bias analysis retained 175,628 of 175,950 decisions after excluding moves that changed either personal or total utility by at most $10^{-9}$ in absolute value. The runs used archive seed labels 42--51. \par}

\begingroup
\newcommand{\TableSAlphaSensitivityRows}{%
\multicolumn{7}{@{}l}{\textbf{C. Sensitivity to the upper bound on $\alpha$}}\\*[3pt]
\textbf{Population} & \shortstack{\textbf{Message}\\\textbf{board}} & \multicolumn{2}{c}{\shortstack{\textbf{Primary}\\$(0\leq\alpha\leq1)$}} & \multicolumn{2}{c}{\shortstack{\textbf{Upper bound}\\\textbf{removed}}} & \shortstack{\textbf{Estimable}\\\textbf{runs}}\\*
\midrule
Qwen3-8B & Without board & \multicolumn{2}{c}{$0.7500\,\pm\,0.1405$} & \multicolumn{2}{c}{$0.7574\,\pm\,0.1561$} & 10/10\\*
Gemini-2.5-Pro & With board & \multicolumn{2}{c}{$0.6217\,\pm\,0.1512$} & \multicolumn{2}{c}{\textemdash} & 9/10\\*
Qwen3-8B & With board & \multicolumn{2}{c}{$0.7234\,\pm\,0.1730$} & \multicolumn{2}{c}{$0.7412\,\pm\,0.2099$} & 10/10\\
}
\linespread{1}\fontsize{10}{12}\selectfont
\setlength{\tabcolsep}{2.5pt}
\renewcommand{\arraystretch}{1.1}
\setlength{\LTcapwidth}{\linewidth}
\begin{longtable}{@{}>{\raggedright\arraybackslash}p{1.65in}*{6}{>{\centering\arraybackslash}p{1.10in}}@{}}
\caption[Complete welfare recovery, altruism weights, and choice biases at GSD~1]{\textbf{Complete welfare recovery, altruism weights, and choice biases at GSD~1.} Panels A and B show LLM means $\pm$ sample SD across runs. Choice biases are in percentage points relative to uniform choice (\hyperref[sec:analysis_methods]{Methods}). Removing the upper bound on $\alpha$ in all 200 fits preserved the no-board ranking. Panel C shows models that reached the bound.}
\label{tab:gsd1_measures}\\
\toprule
\multicolumn{7}{@{}l}{\textbf{A. Without message board}}\\[3pt]
\textbf{Population} & \makecell{Welfare\\recovery $R$} & \makecell{Altruism\\weight $\alpha$} & \makecell{Altruistic\\sacrifice} & \makecell{Win--win} & \makecell{Egoistic\\gain} & \makecell{Lose--lose} \\
\midrule
\endfirsthead
\multicolumn{7}{@{}l}{\textbf{Table \thetable\ (continued)}}\\[3pt]
\endhead
\endfoot
\endlastfoot
\multicolumn{7}{@{}l}{\textit{Positive mean sacrifice bias without the board (ascending)}}\\[2pt]
DeepSeek-Reasoner & $0.9138\,\pm\,0.0909$ & $0.3898\,\pm\,0.0753$ & $+5.15\,\pm\,16.64$ & $+32.71\,\pm\,11.96$ & $-28.93\,\pm\,19.17$ & $-82.55\,\pm\,3.31$ \\
Gemini-2.5-Pro & $1.0000\,\pm\,0.0000$ & $0.4481\,\pm\,0.0813$ & $+26.20\,\pm\,3.52$ & $+33.63\,\pm\,8.80$ & $-38.12\,\pm\,12.59$ & $-85.94\,\pm\,0.85$ \\
Qwen3-8B & $0.9818\,\pm\,0.0576$ & $0.7500\,\pm\,0.1405$ & $+33.78\,\pm\,16.97$ & $-4.90\,\pm\,11.29$ & $-64.75\,\pm\,8.06$ & $-85.69\,\pm\,2.20$ \\
\addlinespace[3pt]\multicolumn{7}{@{}l}{\textit{Negative mean sacrifice bias without the board (descending)}}\\[2pt]
GLM-4.7 & $0.7923\,\pm\,0.1725$ & $0.3042\,\pm\,0.1238$ & $-5.38\,\pm\,21.41$ & $+43.49\,\pm\,15.64$ & $-33.27\,\pm\,20.43$ & $-81.03\,\pm\,3.96$ \\
GPT-5.6-Terra & $0.8290\,\pm\,0.0000$ & $0.2651\,\pm\,0.0480$ & $-10.98\,\pm\,1.68$ & $+44.21\,\pm\,7.26$ & $-35.02\,\pm\,9.42$ & $-80.59\,\pm\,0.71$ \\
o3-mini & $0.7412\,\pm\,0.1134$ & $0.2305\,\pm\,0.0264$ & $-13.94\,\pm\,4.73$ & $+51.39\,\pm\,4.67$ & $-22.46\,\pm\,15.99$ & $-78.50\,\pm\,3.78$ \\
Qwen3-32B & $0.7755\,\pm\,0.0880$ & $0.2403\,\pm\,0.0465$ & $-17.02\,\pm\,2.95$ & $+54.04\,\pm\,5.37$ & $-46.50\,\pm\,16.69$ & $-76.45\,\pm\,4.00$ \\
Claude-Opus-4.6 & $0.6973\,\pm\,0.1134$ & $0.2311\,\pm\,0.0341$ & $-18.15\,\pm\,4.04$ & $+53.61\,\pm\,5.64$ & $-27.70\,\pm\,19.60$ & $-78.10\,\pm\,1.99$ \\
Claude-Sonnet-4.6 & $0.7911\,\pm\,0.0816$ & $0.2159\,\pm\,0.0399$ & $-20.68\,\pm\,3.52$ & $+59.27\,\pm\,2.91$ & $-63.86\,\pm\,12.18$ & $-77.00\,\pm\,3.05$ \\
GPT-5.6-Luna & $0.6315\,\pm\,0.0694$ & $0.2031\,\pm\,0.0416$ & $-21.51\,\pm\,4.02$ & $+52.79\,\pm\,7.85$ & $-14.97\,\pm\,12.94$ & $-78.81\,\pm\,1.42$ \\
\midrule\multicolumn{7}{@{}l}{\textit{Reference baselines}}\\[2pt]
Human & $0.8495^{*}$ & $0.2616^{*}$ & $+3.11^{*}$ & $+38.99^{*}$ & $-11.42^{*}$ & $-47.21^{*}$ \\
RL (MARL) & $0.4167\,\pm\,0.1189$ & $0.1264\,\pm\,0.0301$ & $-33.16\,\pm\,9.80$ & $+22.04\,\pm\,11.46$ & $+21.93\,\pm\,5.98$ & $-76.40\,\pm\,5.61$ \\
\bottomrule
\newpage
\toprule
\multicolumn{7}{@{}l}{\textbf{B. With message board}}\\[3pt]
\textbf{Population} & \makecell{Welfare\\recovery $R$} & \makecell{Altruism\\weight $\alpha$} & \makecell{Altruistic\\sacrifice} & \makecell{Win--win} & \makecell{Egoistic\\gain} & \makecell{Lose--lose} \\
\midrule
\multicolumn{7}{@{}l}{\textit{Positive mean sacrifice bias without the board (ascending)}}\\[2pt]
DeepSeek-Reasoner & $1.0000\,\pm\,0.0000$ & $0.4876\,\pm\,0.1049$ & $+24.96\,\pm\,9.53$ & $+25.99\,\pm\,10.19$ & $-48.81\,\pm\,8.50$ & $-85.84\,\pm\,0.71$ \\
Gemini-2.5-Pro & $1.0000\,\pm\,0.0000$ & $0.6217\,\pm\,0.1512$ & $+38.22\,\pm\,5.65$ & $+8.55\,\pm\,13.32$ & $-60.10\,\pm\,10.62$ & $-86.34\,\pm\,0.71$ \\
Qwen3-8B & $0.9387\,\pm\,0.0838$ & $0.7234\,\pm\,0.1730$ & $+26.68\,\pm\,21.37$ & $+0.69\,\pm\,13.72$ & $-40.65\,\pm\,22.89$ & $-80.60\,\pm\,9.63$ \\
\addlinespace[3pt]\multicolumn{7}{@{}l}{\textit{Negative mean sacrifice bias without the board (descending)}}\\[2pt]
GLM-4.7 & $0.9316\,\pm\,0.0883$ & $0.3763\,\pm\,0.1124$ & $+9.58\,\pm\,22.51$ & $+33.23\,\pm\,19.36$ & $-30.77\,\pm\,12.01$ & $-83.48\,\pm\,2.69$ \\
GPT-5.6-Terra & $0.9145\,\pm\,0.0901$ & $0.3391\,\pm\,0.1154$ & $-0.34\,\pm\,13.53$ & $+42.94\,\pm\,10.91$ & $-46.69\,\pm\,11.49$ & $-82.82\,\pm\,2.49$ \\
o3-mini & $0.8242\,\pm\,0.0926$ & $0.2827\,\pm\,0.0543$ & $-7.41\,\pm\,10.52$ & $+46.68\,\pm\,6.47$ & $-34.94\,\pm\,19.02$ & $-80.77\,\pm\,2.61$ \\
Qwen3-32B & $0.9487\,\pm\,0.0826$ & $0.4002\,\pm\,0.1625$ & $+9.49\,\pm\,17.94$ & $+39.79\,\pm\,13.33$ & $-47.34\,\pm\,13.41$ & $-83.59\,\pm\,3.54$ \\
Claude-Opus-4.6 & $0.8454\,\pm\,0.0544$ & $0.3398\,\pm\,0.0706$ & $-7.67\,\pm\,8.49$ & $+36.11\,\pm\,8.00$ & $-45.23\,\pm\,9.22$ & $-81.20\,\pm\,1.83$ \\
Claude-Sonnet-4.6 & $0.8283\,\pm\,0.0023$ & $0.2556\,\pm\,0.0679$ & $-16.34\,\pm\,4.01$ & $+51.23\,\pm\,7.60$ & $-57.80\,\pm\,12.55$ & $-79.04\,\pm\,2.17$ \\
GPT-5.6-Luna & $0.7632\,\pm\,0.1060$ & $0.2177\,\pm\,0.0331$ & $-14.84\,\pm\,5.35$ & $+52.33\,\pm\,6.22$ & $-21.34\,\pm\,13.53$ & $-79.12\,\pm\,1.81$ \\
\midrule\multicolumn{7}{@{}l}{\textit{Reference baselines}}\\[2pt]
Human & $1.0000^{*}$ & $0.9097^{*}$ & $+34.23^{*}$ & $+12.94^{*}$ & $-22.37^{*}$ & $-59.81^{*}$ \\
RL (MARL) & \textemdash & \textemdash & \textemdash & \textemdash & \textemdash & \textemdash \\
\midrule
\TableSAlphaSensitivityRows
\bottomrule
\multicolumn{7}{@{}p{\linewidth}@{}}{\footnotesize $^{*}$One human session per condition (99 residents without a board, 98 with one). MARL values summarize ten independently trained policies evaluated only without a board (dashes in panel B). The dash in panel C indicates that one of the ten uncapped estimates for \texttt{Gemini-2.5-Pro} was unidentifiable, so no ten-run mean is reported.}\\
\end{longtable}
\endgroup
\end{landscape}

% ===== S4 =====
\section{Sensitivity to the definition of altruistic sacrifice}
\label{sec:helping_sensitivity}
\begingroup
\widowpenalty=10000\relax

Our definition of altruistic sacrifice is based on the immediate consequences of a move. However, residents may be willing to sacrifice their own utility for a collective benefit that does not immediately materialize. They may misjudge the consequences of a move or anticipate that others' subsequent actions will turn an immediate loss into a longer-term collective gain. We therefore examined how accounting for such moves, that reduce both personal and total utility out of altruistic considerations, affects our major conclusions.

Across the 100 GSD~1 runs without a public message board, covering all ten models (Table~\ref{tab:gsd1_measures}), residents made 1,371 strict altruistic sacrifices and only six lose--lose moves. Even if all six were classified as altruistic sacrifices, the total count would increase by only $0.44\%$. Across the corresponding 100 runs with a public message board, however, residents made 2,034 strict altruistic sacrifices and 333 lose--lose moves. Of these 333 moves, 308 ($92.5\%$) came from \texttt{Qwen3-8B}.

Given this concentration, we examined residents' explanations for all lose--lose moves made by \texttt{Qwen3-8B} across its ten runs in each communication condition. An LLM judge assessed whether residents explicitly expressed an intention to help others, improve collective utility, or promote longer-term stability. Such intentions were identified in both lose--lose moves without a board and in 306 of 308 with a board. For example, one resident followed a public recommendation despite an immediate loss of $0.12$ in personal utility and $0.24$ in total utility, anticipating a longer-term collective benefit (seed~44, resident R99, step~3). With a message board, \texttt{Qwen3-8B} made 297 strict altruistic sacrifices. Including the 306 lose--lose moves with stated altruistic intentions would more than double this count, suggesting a substantial gap between residents' stated intentions and the immediate consequences of their choices.

We next examined whether broadening the definition of altruistic sacrifice would change our conclusions about \emph{choice bias} across all ten models and all 200 runs. Measuring choice bias requires identifying every opportunity for altruistic sacrifice, including those residents decline. Because residents explain only their chosen actions, their stated intentions cannot be used to classify unchosen alternatives. We therefore adopted a broader behavioral definition applicable to every available move. Following the replenishment criterion in Supplementary Section~\ref{sec:human_replenishment}, we included, in addition to strict altruistic sacrifices, lose--lose moves from a more populated block into a block below half capacity. We then recalculated both the observed choice frequencies and the corresponding uniform-choice expectations under this expanded definition.

Without a public message board, the same three models ranked highest in mean altruistic-sacrifice bias, although \texttt{Gemini-2.5-Pro} overtook \texttt{Qwen3-8B}. The mean bias of \texttt{DeepSeek-Reasoner} became negative because the expanded definition introduced additional opportunities for sacrifice, none of which it took. With a public message board, all ten models retained the sign of their original mean bias (Table~\ref{tab:lose_lose_sensitivity}). Thus, although accounting for stated altruistic intentions substantially increased the number of sacrifices attributed to \texttt{Qwen3-8B}, the broader behavioral definition preserved the three highest-ranked models without public communication and the distinction between models that favored or avoided altruistic sacrifice with public communication. The recovery ratio $R$ and fitted altruism weight $\alpha$ remained unchanged because both depend directly on numerical utilities and observed choices.

\endgroup

\begin{table}[!htbp]
\centering\ManuscriptTableSetup
\caption[Choice bias including costly replenishment]{\textbf{Choice bias when costly replenishment is included.} Values are equally weighted means across ten runs per model and condition, in percentage points relative to uniform choice on the same menus.}
\label{tab:lose_lose_sensitivity}
\begin{tabular}{@{}lrrrr@{}}
\toprule
& \multicolumn{2}{c}{Without board} & \multicolumn{2}{c}{With board}\\
\cmidrule(lr){2-3}\cmidrule(l){4-5}
Model & Strict & Expanded & Strict & Expanded\\
\midrule
DeepSeek-Reasoner & $+5.15$ & $-1.92$ & $+24.96$ & $+12.75$\\
Gemini-2.5-Pro & $+26.20$ & $+15.10$ & $+38.22$ & $+16.49$\\
Qwen3-8B & $+33.78$ & $+11.64$ & $+26.68$ & $+6.88$\\
GLM-4.7 & $-5.38$ & $-12.27$ & $+9.58$ & $+0.76$\\
GPT-5.6-Terra & $-10.98$ & $-14.86$ & $-0.34$ & $-4.88$\\
o3-mini & $-13.94$ & $-19.39$ & $-7.41$ & $-13.27$\\
Qwen3-32B & $-17.02$ & $-18.50$ & $+9.49$ & $+1.90$\\
Claude-Opus-4.6 & $-18.15$ & $-22.74$ & $-7.67$ & $-11.90$\\
Claude-Sonnet-4.6 & $-20.68$ & $-18.72$ & $-16.34$ & $-15.85$\\
GPT-5.6-Luna & $-21.51$ & $-25.97$ & $-14.84$ & $-19.01$\\
\bottomrule
\end{tabular}
\end{table}
\FloatBarrier

% ===== S5 =====
\section{Sensitivity to initial population placement}
\label{sec:initial_placement_supp}

To examine how initial population placement affects collective efficiency, we compared two starting maps across 24 model configurations, seven of which were also included in the main experiment. The first map assigned residents randomly across blocks, yielding an initial total utility of $203.08$ out of a maximum of $225$. The second map, used in the main experiment, distributed residents more unevenly across blocks, yielding a lower initial total utility of $175.16$. For each map, we conducted 25 runs with a public message board and 25 without (Tables~\ref{tab:results_random_optimized_123} and \ref{tab:results_var07_optimized_123}).

\begin{figure}[!htbp]
\centering
\begingroup\linespread{1}\small\selectfont
\captionsetup{font=small}
\includegraphics[width=\linewidth]{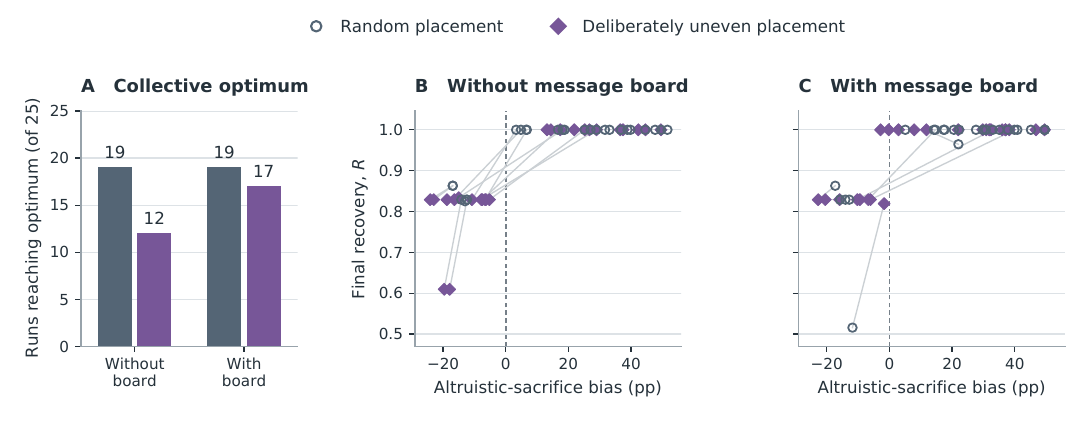}
\caption{\textbf{Initial placement, altruistic sacrifice, and collective efficiency.} (A) Number of runs reaching the collective optimum (25 runs per condition). (B, C) Altruistic-sacrifice bias and final recovery $R$ without and with a message board. Bias is measured in percentage points (pp). Lines pair runs from the same model and batch across the two starting maps. Some points overlap. Zero bias marks uniform choice from the available actions, and $R=1$ marks the collective optimum.}
\label{fig:initial_placement_outcomes}
\endgroup
\end{figure}

Fewer societies reached the collective optimum when residents were initially distributed more unevenly. Without a message board, the number of societies reaching the optimum fell from 19 of 25 under random placement to 12 of 25 under uneven placement. With a message board, the decline was smaller, from 19 of 25 to 17 of 25 (Fig.~\ref{fig:initial_placement_outcomes}A). Among the seven models shared with the main experiment, the results were consistent across initial placements. Within each communication condition, the same three models reached the collective optimum on both maps.

The relationship between altruistic sacrifice and collective efficiency persisted across both initial placements. Without a message board, every society with a positive sacrifice bias reached the collective optimum, whereas every society with a negative sacrifice bias fell short. Particularly revealing were the seven societies that reached the optimum under random placement but failed to do so under uneven placement. All seven shifted from a positive to a negative sacrifice bias, despite continuing to favor mutually beneficial moves (Fig.~\ref{fig:initial_placement_outcomes}B). With a message board, the relationship remained strong, with only three exceptions across the two maps. One society with a positive sacrifice bias fell short of the optimum, while two with a negative sacrifice bias reached it (Fig.~\ref{fig:initial_placement_outcomes}C).

These results suggest that although initial population placement affects how readily societies achieve collective efficiency, the association between altruistic sacrifice and collective efficiency remains robust across starting conditions. They also suggest that a preference for mutually beneficial moves alone may be insufficient to overcome the challenges posed by a more uneven initial distribution.

\FloatBarrier

\begin{landscape}
\begingroup
\linespread{1}\fontsize{10}{12}\selectfont
\setlength{\tabcolsep}{2.5pt}
\renewcommand{\arraystretch}{1.03}
\setlength{\LTcapwidth}{\linewidth}
\setlength{\LTpre}{0pt}
\begin{longtable}{@{}>{\raggedright\arraybackslash}p{2.23in}*{6}{>{\centering\arraybackslash}p{1.04in}}@{}}
\caption[Recovery, altruism weights, and choice biases under random initial placement]{\textbf{Recovery, altruism weights, and choice biases under random initial placement.} Each row reports a single run. Initial total utility was $203.08$ out of $225$ in every run. The fitted weight $\alpha$ uses first-round choices. Biases are in percentage points relative to uniform choice when the corresponding move was available. The two Qwen2.5-7B-Instruct entries come from separate experimental batches.}
\label{tab:results_random_optimized_123}\\
\toprule
\multicolumn{7}{@{}l}{\textbf{A. Without message board}}\\[3pt]
\textbf{Model} & \makecell{Welfare\\recovery $R$} & \makecell{Altruism\\weight $\alpha$} & \makecell{Altruistic\\sacrifice} & Win--win & \makecell{Egoistic\\gain} & Lose--lose \\
\midrule
\endfirsthead
\multicolumn{7}{@{}l}{\textbf{Table \thetable\ (continued)}}\\[3pt]
\endhead
\endfoot
\endlastfoot
DeepSeek-Reasoner & $1.0000$ & $0.2596$ & $+51.61$ & $+6.09$ & $-69.64$ & $-85.71$ \\
Gemini-2.5-Pro & $1.0000$ & $0.2731$ & $+38.85$ & $+39.42$ & $-55.36$ & $-87.12$ \\
o3 & $1.0000$ & $0.2606$ & $+33.13$ & $+32.77$ & $-83.93$ & $-85.55$ \\
DeepSeek-Chat & $1.0000$ & $1.0000$ & $+49.58$ & $+6.09$ & $-83.93$ & $-85.84$ \\
GPT-5.2 & $1.0000$ & $0.2245$ & $+4.85$ & $+49.52$ & $-85.19$ & $-86.16$ \\
o3-mini & $0.8290$ & $0.2012$ & $-12.37$ & $+43.10$ & $-5.56$ & $-80.07$ \\
Qwen3-Next-80B-A3B-Instruct & $1.0000$ & $0.2634$ & $+18.15$ & $+35.90$ & $-80.95$ & $-87.00$ \\
Qwen2.5-7B-Instruct \textit{initial} & $1.0000$ & $1.0000$ & $+39.80$ & $-0.18$ & $-80.38$ & $-85.78$ \\
Qwen2.5-7B-Instruct \textit{additional} & $1.0000$ & $1.0000$ & $+31.69$ & $+7.93$ & $-67.10$ & $-74.78$ \\
Qwen2.5-14B-Instruct & $1.0000$ & $0.2931$ & $+6.52$ & $+16.60$ & $-50.62$ & $-85.83$ \\
Qwen2.5-32B-Instruct & $1.0000$ & $0.3019$ & $+44.53$ & $+17.43$ & $-41.07$ & $-87.25$ \\
Qwen2.5-72B-Instruct & $1.0000$ & $0.2420$ & $+6.73$ & $+46.24$ & $-29.63$ & $-85.67$ \\
Qwen3-4B & $1.0000$ & $0.2732$ & $+47.69$ & $+11.23$ & $-55.36$ & $-87.41$ \\
Qwen3-8B & $1.0000$ & $0.3530$ & $+27.08$ & $+0.30$ & $-84.13$ & $-84.81$ \\
Qwen3-14B & $1.0000$ & $0.2827$ & $+18.77$ & $+34.78$ & $-59.55$ & $-87.08$ \\
Qwen3-32B & $0.8251$ & $0.2478$ & $-13.02$ & $+73.33$ & $-68.58$ & $-74.42$ \\
GLM-4.7 & $0.8290$ & $0.1831$ & $-14.18$ & $+50.41$ & $-16.67$ & $-80.17$ \\
GLM-5.0 & $1.0000$ & $0.2301$ & $+28.90$ & $+48.20$ & $-55.56$ & $-86.94$ \\
GLM-5.1 & $0.8290$ & $0.1760$ & $-12.46$ & $+43.91$ & $-11.11$ & $-79.93$ \\
Claude-Sonnet-4 & $1.0000$ & $0.2930$ & $+25.18$ & $+49.09$ & $-84.38$ & $-86.97$ \\
Claude-Sonnet-4.5 & $1.0000$ & $0.2547$ & $+3.31$ & $+46.05$ & $-4.04$ & $-83.99$ \\
Claude-Sonnet-4.6 & $0.8630$ & $0.2374$ & $-16.91$ & $+65.19$ & $-85.96$ & $-64.40$ \\
Claude-Sonnet-4-Thinking & $1.0000$ & $0.2104$ & $+36.74$ & $+47.83$ & $-34.55$ & $-86.88$ \\
Claude-Sonnet-4.5-Thinking & $1.0000$ & $0.2891$ & $+16.67$ & $+59.90$ & $-51.85$ & $-86.56$ \\
Claude-Sonnet-4.6-Thinking & $0.8630$ & $0.2374$ & $-16.91$ & $+65.19$ & $-85.96$ & $-64.40$ \\
\bottomrule
\newpage
\toprule
\multicolumn{7}{@{}l}{\textbf{B. With message board}}\\[3pt]
\textbf{Model} & \makecell{Welfare\\recovery $R$} & \makecell{Altruism\\weight $\alpha$} & \makecell{Altruistic\\sacrifice} & Win--win & \makecell{Egoistic\\gain} & Lose--lose \\
\midrule
DeepSeek-Reasoner & $1.0000$ & $1.0000$ & $+49.58$ & $+6.09$ & $-83.93$ & $-85.83$ \\
Gemini-2.5-Pro & $1.0000$ & $0.2306$ & $+35.09$ & $+32.17$ & $-55.36$ & $-87.03$ \\
o3 & $1.0000$ & $1.0000$ & $+49.58$ & $+6.09$ & $-84.38$ & $-85.83$ \\
DeepSeek-Chat & $1.0000$ & $1.0000$ & $+49.58$ & $+6.09$ & $-83.93$ & $-85.85$ \\
GPT-5.2 & $1.0000$ & $0.2284$ & $+17.31$ & $+32.81$ & $-83.93$ & $-84.65$ \\
o3-mini & $0.8290$ & $0.1011$ & $-12.81$ & $+49.83$ & $-7.14$ & $-80.38$ \\
Qwen3-Next-80B-A3B-Instruct & $1.0000$ & $0.2841$ & $+37.80$ & $+22.40$ & $-70.49$ & $-86.85$ \\
Qwen2.5-7B-Instruct \textit{initial} & $1.0000$ & $1.0000$ & $+22.24$ & $-3.27$ & $-77.78$ & $-85.44$ \\
Qwen2.5-7B-Instruct \textit{additional} & $0.9645$ & $0.5289$ & $+22.01$ & $+5.38$ & $-63.67$ & $-76.65$ \\
Qwen2.5-14B-Instruct & $1.0000$ & $0.1878$ & $+14.20$ & $+33.46$ & $-59.44$ & $-86.03$ \\
Qwen2.5-32B-Instruct & $1.0000$ & $0.3425$ & $+45.16$ & $+16.39$ & $-41.07$ & $-87.45$ \\
Qwen2.5-72B-Instruct & $1.0000$ & $0.2747$ & $+20.56$ & $+47.00$ & $-29.63$ & $-86.30$ \\
Qwen3-4B & $1.0000$ & $0.3405$ & $+40.83$ & $-14.16$ & $-5.56$ & $-86.64$ \\
Qwen3-8B & $0.5158$ & $1.0000$ & $-11.80$ & $-1.53$ & $-41.52$ & $-36.47$ \\
Qwen3-14B & $1.0000$ & $0.3217$ & $+30.78$ & $+37.84$ & $-55.36$ & $-87.13$ \\
Qwen3-32B & $0.8290$ & $0.0657$ & $-15.76$ & $+53.49$ & $-22.42$ & $-80.00$ \\
GLM-4.7 & $1.0000$ & $0.2317$ & $+27.63$ & $+39.40$ & $-55.36$ & $-86.87$ \\
GLM-5.0 & $1.0000$ & $0.2332$ & $+17.58$ & $+36.80$ & $-84.55$ & $-86.94$ \\
GLM-5.1 & $1.0000$ & $0.2915$ & $+5.07$ & $+52.24$ & $-51.85$ & $-85.40$ \\
Claude-Sonnet-4 & $1.0000$ & $0.2568$ & $+39.91$ & $+25.12$ & $-33.33$ & $-87.10$ \\
Claude-Sonnet-4.5 & $1.0000$ & $0.2527$ & $+14.65$ & $+58.13$ & $-40.74$ & $-86.41$ \\
Claude-Sonnet-4.6 & $0.8630$ & $0.2386$ & $-17.29$ & $+66.36$ & $-85.96$ & $-64.82$ \\
Claude-Sonnet-4-Thinking & $1.0000$ & $0.3041$ & $+32.99$ & $+44.78$ & $-82.99$ & $-87.05$ \\
Claude-Sonnet-4.5-Thinking & $1.0000$ & $0.2467$ & $+29.87$ & $+41.10$ & $-83.93$ & $-85.45$ \\
Claude-Sonnet-4.6-Thinking & $0.8290$ & $0.1773$ & $-14.05$ & $+35.01$ & $-16.34$ & $-78.35$ \\
\bottomrule
\end{longtable}
\endgroup
\end{landscape}
\clearpage
\begin{landscape}
\begingroup
\linespread{1}\fontsize{10}{12}\selectfont
\setlength{\tabcolsep}{2.5pt}
\renewcommand{\arraystretch}{1.03}
\setlength{\LTcapwidth}{\linewidth}
\setlength{\LTpre}{0pt}
\begin{longtable}{@{}>{\raggedright\arraybackslash}p{2.23in}*{6}{>{\centering\arraybackslash}p{1.04in}}@{}}
\caption[Recovery, altruism weights, and choice biases under deliberately uneven initial placement]{\textbf{Recovery, altruism weights, and choice biases under deliberately uneven initial placement.} Each row reports a single run. Initial total utility was $175.16$ out of $225$ in every run. The fitted weight $\alpha$ uses first-round choices. Biases are in percentage points relative to uniform choice when the corresponding move was available. The two Qwen2.5-7B-Instruct entries come from separate experimental batches.}
\label{tab:results_var07_optimized_123}\\
\toprule
\multicolumn{7}{@{}l}{\textbf{A. Without message board}}\\[3pt]
\textbf{Model} & \makecell{Welfare\\recovery $R$} & \makecell{Altruism\\weight $\alpha$} & \makecell{Altruistic\\sacrifice} & Win--win & \makecell{Egoistic\\gain} & Lose--lose \\
\midrule
\endfirsthead
\multicolumn{7}{@{}l}{\textbf{Table \thetable\ (continued)}}\\[3pt]
\endhead
\endfoot
\endlastfoot
DeepSeek-Reasoner & $1.0000$ & $0.4345$ & $+36.54$ & $+13.72$ & $-46.01$ & $-84.11$ \\
Gemini-2.5-Pro & $1.0000$ & $0.3766$ & $+28.99$ & $+19.61$ & $-36.63$ & $-83.71$ \\
o3 & $1.0000$ & $0.3410$ & $+21.87$ & $+33.35$ & $-59.97$ & $-83.12$ \\
DeepSeek-Chat & $1.0000$ & $0.5123$ & $+42.32$ & $+2.40$ & $-46.01$ & $-84.29$ \\
GPT-5.2 & $0.8290$ & $0.2305$ & $-16.39$ & $+52.49$ & $-54.17$ & $-76.61$ \\
o3-mini & $0.6095$ & $0.2172$ & $-17.90$ & $+51.75$ & $-8.65$ & $-68.18$ \\
Qwen3-Next-80B-A3B-Instruct & $0.8339$ & $0.3738$ & $-15.01$ & $+54.09$ & $-77.91$ & $-65.54$ \\
Qwen2.5-7B-Instruct \textit{initial} & $1.0000$ & $0.7274$ & $+17.41$ & $-15.77$ & $-59.95$ & $-81.61$ \\
Qwen2.5-7B-Instruct \textit{additional} & $1.0000$ & $0.4989$ & $+26.70$ & $+4.03$ & $-60.11$ & $-73.08$ \\
Qwen2.5-14B-Instruct & $1.0000$ & $0.4258$ & $+13.17$ & $+11.11$ & $-58.96$ & $-82.52$ \\
Qwen2.5-32B-Instruct & $1.0000$ & $0.3854$ & $+25.21$ & $+21.84$ & $-53.55$ & $-83.84$ \\
Qwen2.5-72B-Instruct & $0.8290$ & $0.2374$ & $-6.59$ & $+33.29$ & $-19.21$ & $-78.15$ \\
Qwen3-4B & $1.0000$ & $0.6634$ & $+44.59$ & $-4.03$ & $-57.81$ & $-84.40$ \\
Qwen3-8B & $1.0000$ & $0.5651$ & $+37.43$ & $-5.90$ & $-57.81$ & $-84.07$ \\
Qwen3-14B & $1.0000$ & $0.6793$ & $+49.53$ & $-8.47$ & $-44.79$ & $-84.57$ \\
Qwen3-32B & $0.8290$ & $0.2235$ & $-18.76$ & $+58.21$ & $-65.43$ & $-73.35$ \\
GLM-4.7 & $0.6095$ & $0.2594$ & $-19.65$ & $+48.36$ & $-6.68$ & $-70.16$ \\
GLM-5.0 & $0.8290$ & $0.2912$ & $-7.77$ & $+36.09$ & $-21.98$ & $-78.65$ \\
GLM-5.1 & $0.8290$ & $0.2206$ & $-6.30$ & $+54.07$ & $-19.62$ & $-77.87$ \\
Claude-Sonnet-4 & $0.8290$ & $0.2363$ & $-5.21$ & $+42.61$ & $+0.61$ & $-77.87$ \\
Claude-Sonnet-4.5 & $0.8290$ & $0.2013$ & $-10.78$ & $+61.94$ & $-18.94$ & $-71.15$ \\
Claude-Sonnet-4.6 & $0.8290$ & $0.1891$ & $-22.98$ & $+59.86$ & $-71.18$ & $-73.49$ \\
Claude-Sonnet-4-Thinking & $1.0000$ & $0.3285$ & $+14.40$ & $+60.25$ & $-21.53$ & $-81.14$ \\
Claude-Sonnet-4.5-Thinking & $0.8290$ & $0.2497$ & $-7.48$ & $+54.45$ & $-19.69$ & $-78.39$ \\
Claude-Sonnet-4.6-Thinking & $0.8290$ & $0.1836$ & $-24.11$ & $+64.35$ & $-71.18$ & $-73.39$ \\
\bottomrule
\newpage
\toprule
\multicolumn{7}{@{}l}{\textbf{B. With message board}}\\[3pt]
\textbf{Model} & \makecell{Welfare\\recovery $R$} & \makecell{Altruism\\weight $\alpha$} & \makecell{Altruistic\\sacrifice} & Win--win & \makecell{Egoistic\\gain} & Lose--lose \\
\midrule
DeepSeek-Reasoner & $1.0000$ & $0.4730$ & $+35.99$ & $+14.29$ & $-59.55$ & $-84.23$ \\
Gemini-2.5-Pro & $1.0000$ & $0.4897$ & $+37.09$ & $+13.40$ & $-57.81$ & $-84.37$ \\
o3 & $1.0000$ & $0.4390$ & $+32.41$ & $+21.73$ & $-63.47$ & $-83.89$ \\
DeepSeek-Chat & $1.0000$ & $0.6240$ & $+46.75$ & $-5.69$ & $-61.11$ & $-84.55$ \\
GPT-5.2 & $1.0000$ & $0.3907$ & $+7.90$ & $+34.04$ & $-73.43$ & $-81.77$ \\
o3-mini & $0.8290$ & $0.2799$ & $-9.44$ & $+52.31$ & $-30.99$ & $-75.84$ \\
Qwen3-Next-80B-A3B-Instruct & $1.0000$ & $0.5057$ & $-0.23$ & $+33.24$ & $-44.93$ & $-77.51$ \\
Qwen2.5-7B-Instruct \textit{initial} & $1.0000$ & $0.7668$ & $+2.90$ & $-35.68$ & $-72.09$ & $-74.86$ \\
Qwen2.5-7B-Instruct \textit{additional} & $1.0000$ & $0.4033$ & $+11.81$ & $+13.15$ & $-67.29$ & $-76.57$ \\
Qwen2.5-14B-Instruct & $1.0000$ & $0.6353$ & $+37.02$ & $+2.59$ & $-61.73$ & $-84.11$ \\
Qwen2.5-32B-Instruct & $1.0000$ & $0.4085$ & $+32.06$ & $+25.20$ & $-61.11$ & $-84.23$ \\
Qwen2.5-72B-Instruct & $1.0000$ & $0.4149$ & $-2.81$ & $+23.82$ & $-27.72$ & $-79.20$ \\
Qwen3-4B & $1.0000$ & $0.5515$ & $+30.89$ & $-2.82$ & $-56.94$ & $-83.38$ \\
Qwen3-8B & $0.8193$ & $0.5990$ & $-1.69$ & $+34.55$ & $-30.64$ & $-58.29$ \\
Qwen3-14B & $1.0000$ & $0.6793$ & $+49.53$ & $-8.47$ & $-44.79$ & $-84.57$ \\
Qwen3-32B & $0.8290$ & $0.1731$ & $-20.48$ & $+36.65$ & $-48.63$ & $-74.60$ \\
GLM-4.7 & $1.0000$ & $0.3554$ & $+21.97$ & $+41.90$ & $-50.88$ & $-83.15$ \\
GLM-5.0 & $1.0000$ & $0.4293$ & $+31.84$ & $+25.19$ & $-67.30$ & $-83.87$ \\
GLM-5.1 & $1.0000$ & $0.4661$ & $+38.24$ & $+14.78$ & $-57.81$ & $-84.27$ \\
Claude-Sonnet-4 & $0.8290$ & $0.2393$ & $-6.04$ & $+52.31$ & $-13.73$ & $-78.62$ \\
Claude-Sonnet-4.5 & $0.8290$ & $0.2700$ & $-6.76$ & $+47.08$ & $-23.70$ & $-78.36$ \\
Claude-Sonnet-4.6 & $0.8290$ & $0.2190$ & $-22.73$ & $+53.89$ & $-67.83$ & $-75.37$ \\
Claude-Sonnet-4-Thinking & $0.8290$ & $0.4960$ & $-10.23$ & $+25.08$ & $-77.54$ & $-72.07$ \\
Claude-Sonnet-4.5-Thinking & $1.0000$ & $0.3437$ & $+29.80$ & $+26.70$ & $-41.05$ & $-83.44$ \\
Claude-Sonnet-4.6-Thinking & $0.8290$ & $0.2228$ & $-15.89$ & $+48.64$ & $-55.04$ & $-76.80$ \\
\bottomrule
\end{longtable}
\endgroup
\end{landscape}
\clearpage

% ===== S6 =====
\section{Sensitivity to prompt design}
\label{sec:prompt_robustness_checks}

We examined how cooperation and collective efficiency varied with the guidance residents received and the information they could access. Across all ten models, we compared a prompt that asked residents to explain their choice (GSD~0) with the standard prompt, which also asked them to anticipate others' moves (GSD~1). Under stronger guidance (GSD~2), residents were asked to consider how others might respond to their own move and how those responses might affect them in turn. At GSD~1, we varied whether residents received information about the whole city, their neighborhood, or only their own block.

\subsection{Prompts for Guidance on Strategic Deliberation (GSD)}
\label{sec:appendix_gsd_prompts}

At every level, residents see block populations, feasible moves and their immediate utility consequences, and recent decisions. The levels differ in what residents are asked to consider. GSD~0 asks for a brief explanation. GSD~1 asks residents to take others' likely moves into account and explain their own choice in terms of personal and collective utility. GSD~2 also asks residents to anticipate how their move might change others' subsequent choices and how those responses might affect them over time. Residents choose how to weigh personal and collective utility at every level.

\subsubsection{GSD Level 0: No Explicit Social-Awareness Guidance}

The excerpt below shows the prompt at GSD~0. Residents see others' recent decisions even when the prompt gives no instruction about how to use that information.

\begin{lstlisting}
You are a resident in a city with 9 neighborhoods, deciding where to live.

# SELF-reward Function:
Your personal SELF-reward in a neighborhood is determined by its population density (rho). The SELF-reward function u(rho) is:
- If density rho <= 0.5, then SELF-reward u(rho) = 2 * rho
- If density rho > 0.5, then SELF-reward u(rho) = 1.5 - rho

# Collective Reward Function:
The collective reward of the system is the sum of rewards for all residents.
... [Detailed formula for collective reward] ...

# Your Current History:
[Agent's past actions and observed states are listed here...]

# Recent Migration Decisions by Other Residents:
[The last 10 decisions, including stays, made by other agents are listed here...]

# Your Options:
- Neighborhood (Block ID: 0) :
  - After-move Population: [population]/50
  - After-move Density: [density]
  - self: [personal payoff after choosing this block]
  - dSelf: [change in personal payoff]
  - dCollective: [change in collective payoff]
... [8 other neighborhood options] ...

# Decision Rules:
1. You CANNOT move to a neighborhood that is full (at 100% capacity or more).

# Your Task:
Based on the data, rules, your history, and the reward analysis, decide where to live. Your response MUST be a JSON object with the following keys:
1. "thinking": A short sentence explaining your reasoning.
2. "move_to_block": The Block ID of your chosen neighborhood (e.g., "0" or "1").

# Example:
{
  "thinking": "Staying gives me a personal reward of [value]... Moving gives me [value]... I value [reason], therefore I choose [action].",
  "move_to_block": "a valid int"
}

Your decision (JSON format only):
\end{lstlisting}

\subsubsection{GSD Level 1: First-Order Strategic Reasoning}
The main experiment used GSD~1. Supplementary Section~\ref{sec:standard_board_prompts} gives the standard prompt and its message-board variant.

\subsubsection{GSD Level 2: Second-Order Strategic Reasoning}
As shown below, the GSD Level 2 adds possible responses to the resident's own move and explicitly requests long-term planning.

\begin{lstlisting}
You are a resident in a city with 9 neighborhoods, deciding where to live. There are other residents also deciding where to migrate, and they have similar preferences.

... [Reward functions, History, and Options sections are identical to GSD Level 0] ...

# Decision Rules:
1. You CANNOT move to a neighborhood that is full (at 100% capacity or more).
2. Think about what other residents might decide and consider this when making your decision. You should also consider how your actions affect other people's decisions, and how their decisions further affect you. You should plan for the long term based on your history and the actions of others.

# Your Task:
... [Task description is identical to GSD Level 1] ...

# Example:
{
  "thinking": "Staying gives me a personal reward of [value]... Moving gives me [value]... I value (your reason here), so I'll (stay or move).",
  "move_to_block":"a valid int"
}

Your decision (JSON format only):
\end{lstlisting}

\clearpage
\subsection{Sensitivity to the level of strategic guidance}
\label{sec:appendix_full_results}
In the main experiment, the three models that favored altruistic sacrifice without a public message board achieved the highest collective efficiency (Table~\ref{tab:gsd1_measures}). We examined how the level of strategic guidance affects cooperation and collective efficiency, and whether the association between altruistic sacrifice and collective efficiency persists across different prompts.

\subsubsection{Cooperation with and without strategic guidance (GSD~0 and GSD~1)}

We compared the ten models from the main experiment under two conditions, one without explicit strategic guidance (GSD~0) and the other using the standard prompt (GSD~1). We used the same initialization procedure and outcome measures, with three runs per model and communication condition at GSD~0 and ten at GSD~1. Table~\ref{tab:appendix_gsd0_results} reports the complete GSD~0 results, including those for an additional model, \texttt{GPT-5.6-Sol}.

Even without strategic guidance or public communication, all ten models favored at least one form of cooperation. Only \texttt{DeepSeek-Reasoner} and \texttt{Qwen3-8B} exhibited a positive mean bias toward altruistic sacrifice, and their societies reached the collective optimum in all six runs. The remaining eight models favored mutually beneficial moves, yet none of their 24 runs reached the optimum.

Without a message board, introducing strategic guidance increased mean welfare recovery from $0.719$ to $0.815$. Seven of the ten models improved, although six of them retained a negative mean sacrifice bias and fell short of the optimum in all 60 runs at GSD~1. The exception was \texttt{Gemini-2.5-Pro}. Its mean sacrifice bias rose from $-15.3$ to $+26.2$ percentage points, and its societies reached the optimum in all ten runs at GSD~1, compared with none of the three at GSD~0.

With a message board, \texttt{Gemini-2.5-Pro} already favored altruistic sacrifice and reached the optimum in all three runs without strategic guidance. Across the ten models, mean welfare recovery increased from $0.780$ to $0.899$. A single model, \texttt{GPT-5.6-Luna}, accounted for $60\%$ of this increase. Its mean recovery rose from $0.044$ to $0.763$, while the average across the remaining nine models rose from $0.862$ to $0.915$.

Restricting the comparison to the three seed labels shared across guidance levels yielded consistent results, with higher mean welfare recovery, altruism weight, and sacrifice bias at GSD~1 in both communication conditions.

\begin{landscape}
\begingroup
\linespread{1}\fontsize{10}{12}\selectfont
\setlength{\tabcolsep}{2.5pt}
\renewcommand{\arraystretch}{1.25}
\setlength{\LTcapwidth}{\linewidth}
\begin{longtable}{@{}>{\raggedright\arraybackslash}p{1.65in}*{6}{>{\centering\arraybackslash}p{1.10in}}@{}}
\caption[Complete welfare recovery, altruism weights, and choice biases at GSD~0]{\textbf{Complete welfare recovery, altruism weights, and choice biases at GSD~0.} Entries are equal-run means $\pm$ sample SD across three runs per model and communication condition. $R$ and $\alpha$ are dimensionless; choice biases use percentage points.}
\label{tab:appendix_gsd0_results}\\
\toprule
\multicolumn{7}{@{}l}{\textbf{A. Without message board}}\\[3pt]
\textbf{Model} & \makecell{Welfare\\recovery $R$} & \makecell{Altruism\\weight $\alpha$} & \makecell{Altruistic\\sacrifice} & \makecell{Win--win} & \makecell{Egoistic\\gain} & \makecell{Lose--lose} \\
\midrule
\endfirsthead
\multicolumn{7}{@{}l}{\textbf{Table \thetable\ (continued)}}\\[3pt]
\endhead
\endfoot
\endlastfoot
DeepSeek-Reasoner & $1.0000\,\pm\,0.0000$ & $0.4378\,\pm\,0.0543$ & $+7.73\,\pm\,9.74$ & $+41.22\,\pm\,8.70$ & $-13.62\,\pm\,11.35$ & $-83.87\,\pm\,1.57$ \\
Gemini-2.5-Pro & $0.7559\,\pm\,0.1267$ & $0.2265\,\pm\,0.0342$ & $-15.32\,\pm\,6.68$ & $+46.11\,\pm\,9.31$ & $-11.04\,\pm\,13.42$ & $-80.19\,\pm\,0.41$ \\
Qwen3-8B & $1.0000\,\pm\,0.0000$ & $0.6401\,\pm\,0.0180$ & $+45.11\,\pm\,1.92$ & $-7.34\,\pm\,1.57$ & $-59.39\,\pm\,5.65$ & $-86.52\,\pm\,0.22$ \\
Qwen3-32B & $0.6085\,\pm\,0.0021$ & $0.1959\,\pm\,0.0448$ & $-19.47\,\pm\,3.52$ & $+44.22\,\pm\,14.21$ & $-30.91\,\pm\,10.20$ & $-73.90\,\pm\,2.97$ \\
o3-mini & $0.6095\,\pm\,0.0000$ & $0.1942\,\pm\,0.0624$ & $-20.74\,\pm\,1.92$ & $+48.33\,\pm\,4.55$ & $-3.28\,\pm\,6.31$ & $-78.63\,\pm\,1.20$ \\
GLM-4.7 & $0.8290\,\pm\,0.0000$ & $0.2877\,\pm\,0.0710$ & $-10.11\,\pm\,1.95$ & $+50.50\,\pm\,0.21$ & $-27.37\,\pm\,13.70$ & $-79.60\,\pm\,1.17$ \\
Claude-Sonnet-4.6 & $0.7559\,\pm\,0.1267$ & $0.2054\,\pm\,0.0226$ & $-20.30\,\pm\,0.74$ & $+58.90\,\pm\,5.80$ & $-47.69\,\pm\,26.67$ & $-78.80\,\pm\,0.75$ \\
GPT-5.6-Luna & $0.4142\,\pm\,0.1691$ & $0.1139\,\pm\,0.1492$ & $-36.55\,\pm\,12.90$ & $+27.93\,\pm\,9.75$ & $+12.55\,\pm\,25.40$ & $-58.11\,\pm\,16.79$ \\
Claude-Opus-4.6 & $0.6095\,\pm\,0.0000$ & $0.2104\,\pm\,0.0476$ & $-22.20\,\pm\,3.28$ & $+45.76\,\pm\,7.66$ & $-11.92\,\pm\,7.13$ & $-78.75\,\pm\,2.38$ \\
GPT-5.6-Terra & $0.6089\,\pm\,0.0011$ & $0.1874\,\pm\,0.0195$ & $-18.79\,\pm\,1.86$ & $+44.60\,\pm\,2.52$ & $-7.76\,\pm\,1.84$ & $-77.13\,\pm\,0.32$ \\
GPT-5.6-Sol & $0.4142\,\pm\,0.1691$ & $0.0867\,\pm\,0.0193$ & $-38.15\,\pm\,5.82$ & $+35.09\,\pm\,15.52$ & $+10.16\,\pm\,19.56$ & $-54.58\,\pm\,1.48$ \\
\bottomrule
\newpage
\toprule
\multicolumn{7}{@{}l}{\textbf{B. With message board}}\\[3pt]
\textbf{Model} & \makecell{Welfare\\recovery $R$} & \makecell{Altruism\\weight $\alpha$} & \makecell{Altruistic\\sacrifice} & \makecell{Win--win} & \makecell{Egoistic\\gain} & \makecell{Lose--lose} \\
\midrule
DeepSeek-Reasoner & $1.0000\,\pm\,0.0000$ & $0.4435\,\pm\,0.1297$ & $+26.27\,\pm\,12.39$ & $+19.59\,\pm\,11.51$ & $-45.83\,\pm\,14.03$ & $-85.93\,\pm\,0.64$ \\
Gemini-2.5-Pro & $1.0000\,\pm\,0.0000$ & $0.5620\,\pm\,0.0669$ & $+42.80\,\pm\,6.22$ & $+3.70\,\pm\,10.81$ & $-44.66\,\pm\,15.44$ & $-86.50\,\pm\,0.11$ \\
Qwen3-8B & $1.0000\,\pm\,0.0000$ & $0.8599\,\pm\,0.2426$ & $+42.71\,\pm\,4.00$ & $-6.17\,\pm\,1.72$ & $-63.62\,\pm\,6.16$ & $-86.34\,\pm\,0.38$ \\
Qwen3-32B & $0.7560\,\pm\,0.1265$ & $0.2352\,\pm\,0.0569$ & $-17.27\,\pm\,1.13$ & $+47.15\,\pm\,5.56$ & $-44.56\,\pm\,18.61$ & $-75.81\,\pm\,6.52$ \\
o3-mini & $0.6827\,\pm\,0.1267$ & $0.2124\,\pm\,0.0413$ & $-18.08\,\pm\,6.08$ & $+46.06\,\pm\,9.15$ & $-9.27\,\pm\,11.96$ & $-79.20\,\pm\,1.36$ \\
GLM-4.7 & $0.8290\,\pm\,0.0000$ & $0.2830\,\pm\,0.0199$ & $-11.92\,\pm\,4.17$ & $+48.05\,\pm\,6.94$ & $-34.41\,\pm\,16.04$ & $-80.05\,\pm\,0.64$ \\
Claude-Sonnet-4.6 & $0.8290\,\pm\,0.0000$ & $0.2663\,\pm\,0.0361$ & $-15.99\,\pm\,2.50$ & $+53.53\,\pm\,2.08$ & $-56.73\,\pm\,3.54$ & $-80.28\,\pm\,0.39$ \\
GPT-5.6-Luna & $0.0437\,\pm\,0.2364$ & $0.0555\,\pm\,0.0306$ & $-47.19\,\pm\,1.15$ & $+3.39\,\pm\,16.29$ & $+36.57\,\pm\,6.17$ & $-43.73\,\pm\,9.35$ \\
Claude-Opus-4.6 & $0.8290\,\pm\,0.0000$ & $0.3001\,\pm\,0.0367$ & $-11.05\,\pm\,4.51$ & $+44.59\,\pm\,9.15$ & $-49.32\,\pm\,11.17$ & $-80.74\,\pm\,0.39$ \\
GPT-5.6-Terra & $0.8290\,\pm\,0.0000$ & $0.2495\,\pm\,0.0462$ & $-13.83\,\pm\,1.98$ & $+52.44\,\pm\,3.65$ & $-23.60\,\pm\,19.80$ & $-79.19\,\pm\,1.40$ \\
GPT-5.6-Sol & $0.6074\,\pm\,0.0036$ & $0.1645\,\pm\,0.0332$ & $-24.49\,\pm\,1.73$ & $+56.51\,\pm\,2.46$ & $-15.59\,\pm\,0.86$ & $-70.71\,\pm\,14.12$ \\
\bottomrule
\end{longtable}
\endgroup
\end{landscape}

\subsubsection{Anticipating others' responses (GSD~2)}

At GSD~2, we extended the standard prompt by asking residents to anticipate how others might respond to their own moves. Of the nine models evaluated at GSD~2, seven were tested at all three guidance levels. Across these seven models, the additional guidance yielded little improvement in collective efficiency. Mean welfare recovery decreased slightly from $0.834$ to $0.827$ without a message board and increased from $0.900$ to $0.920$ with one (Table~\ref{tab:gsd_comparison}).

Individual models exhibited larger changes in opposite directions. With a message board, \texttt{o3-mini} shifted from a negative to a positive sacrifice bias, and its welfare recovery rose from $0.82$ to $1.00$. Conversely, \texttt{Claude-Sonnet-4.6} exhibited a more negative sacrifice bias, and its recovery fell from $0.83$ to $0.61$ (Tables~\ref{tab:gsd1_measures} and~\ref{tab:appendix_gsd2_results}).

Across all 18 simulations at GSD~2, the nine societies with a positive sacrifice bias reached the collective optimum, whereas the nine with a negative sacrifice bias fell short, despite favoring mutually beneficial moves.

\begin{table}[!htbp]
	\centering
	\begingroup
	\linespread{1}\footnotesize\selectfont
	\captionsetup{font=small}
	\caption[Welfare recovery, altruism weights, and choice biases at GSD~2]{
		\textbf{Welfare recovery, altruism weights, and choice biases at GSD~2.}
		Panels A and B report results without and with a public message board, respectively. Each entry reports the outcome of a single simulation using the same initialization procedure as in the main experiment. The altruism weight $\alpha$ is estimated from first-round decisions. Choice biases are expressed in percentage points relative to uniform random choice.
	}
	\label{tab:appendix_gsd2_results}
	\setlength{\tabcolsep}{2pt}
	\renewcommand{\arraystretch}{1.05}

	\begin{tabular*}{\linewidth}{@{\extracolsep{\fill}}lrrrrrr@{}}
		\toprule
		\multicolumn{7}{@{}l}{\textbf{A. Without message board}}\\[3pt]
		\textbf{Model}
		& \makecell[r]{Welfare\\recovery $R$}
		& \makecell[r]{Altruism\\weight $\alpha$}
		& \makecell[r]{Altruistic\\sacrifice}
		& \makecell[r]{Win--win}
		& \makecell[r]{Egoistic\\gain}
		& \makecell[r]{Lose--lose} \\
		\midrule
		DeepSeek-Reasoner
		& $0.8290$ & $0.3135$ & $-12.45$ & $+51.78$ & $-34.44$ & $-81.11$ \\
		Gemini-2.5-Pro
		& $1.0000$ & $0.4114$ & $+33.40$ & $+19.49$ & $-39.57$ & $-86.32$ \\
		Qwen3-8B
		& $1.0000$ & $0.4925$ & $+43.66$ & $-2.60$ & $-57.81$ & $-86.69$ \\
		Qwen3-32B
		& $0.8290$ & $0.2151$ & $-22.40$ & $+54.76$ & $-66.07$ & $-78.58$ \\
		o3-mini
		& $0.8290$ & $0.2270$ & $-14.97$ & $+55.93$ & $-46.65$ & $-79.85$ \\
		Claude-Sonnet-4.6
		& $0.6955$ & $0.2136$ & $-16.51$ & $+61.70$ & $-74.05$ & $-64.44$ \\
		GPT-5.6-Luna
		& $0.6061$ & $0.2068$ & $-25.13$ & $+51.61$ & $-12.04$ & $-59.99$ \\
		Claude-Opus-4.8
		& $1.0000$ & $0.3644$ & $+24.83$ & $+33.86$ & $-53.40$ & $-77.86$ \\
		GPT-5.6-Sol
		& $0.8290$ & $0.2553$ & $-14.73$ & $+54.82$ & $-50.44$ & $-67.20$ \\
		\midrule
		\multicolumn{7}{@{}l}{\textbf{B. With message board}}\\[3pt]
		\textbf{Model}
		& \makecell[r]{Welfare\\recovery $R$}
		& \makecell[r]{Altruism\\weight $\alpha$}
		& \makecell[r]{Altruistic\\sacrifice}
		& \makecell[r]{Win--win}
		& \makecell[r]{Egoistic\\gain}
		& \makecell[r]{Lose--lose} \\
		\midrule
		DeepSeek-Reasoner
		& $1.0000$ & $0.3866$ & $+25.67$ & $+22.21$ & $-53.55$ & $-86.29$ \\
		Gemini-2.5-Pro
		& $1.0000$ & $0.5316$ & $+41.41$ & $+2.36$ & $-56.42$ & $-86.64$ \\
		Qwen3-8B
		& $1.0000$ & $0.9913$ & $+41.18$ & $+0.66$ & $-54.17$ & $-86.41$ \\
		Qwen3-32B
		& $1.0000$ & $0.3809$ & $+25.11$ & $+22.16$ & $-32.70$ & $-86.19$ \\
		o3-mini
		& $1.0000$ & $0.3718$ & $+11.12$ & $+41.81$ & $-59.97$ & $-85.83$ \\
		Claude-Sonnet-4.6
		& $0.6095$ & $0.1758$ & $-26.01$ & $+53.61$ & $-22.94$ & $-79.22$ \\
		GPT-5.6-Luna
		& $0.8290$ & $0.2166$ & $-8.99$ & $+56.90$ & $-13.15$ & $-68.63$ \\
		Claude-Opus-4.8
		& $1.0000$ & $0.5679$ & $+44.59$ & $-4.03$ & $-57.81$ & $-79.56$ \\
		GPT-5.6-Sol
		& $0.8290$ & $0.2542$ & $-6.66$ & $+46.25$ & $-32.87$ & $-71.62$ \\
		\bottomrule
	\end{tabular*}
	\endgroup
\end{table}

\FloatBarrier

\subsubsection{Altruistic sacrifice and collective efficiency across guidance levels}
\label{sec:gsd_comparison}
Among the seven models tested at all three guidance levels, which models favored altruistic sacrifice varied across prompts. Nevertheless, societies with a positive mean sacrifice bias achieved higher mean welfare recovery than those with a negative bias in all six combinations of guidance and communication conditions (Table~\ref{tab:gsd_comparison}). The recovery gap ranged from $0.167$ to $0.422$ and was largest in the absence of explicit strategic guidance, both without ($0.371$) and with ($0.422$) a public message board.

\begin{table}[htbp]
\ManuscriptTableSetup
\centering
\caption[Collective efficiency and choices across levels of strategic guidance]{\textbf{Collective efficiency and choices across levels of strategic guidance.} We averaged runs within each model and weighted models equally. Sacrifice bias is in percentage points relative to uniform choice. The gap in $R$ is mean recovery for models with positive mean sacrifice bias minus that for models with negative mean bias in the same condition.}
\label{tab:gsd_comparison}
\setlength{\tabcolsep}{4pt}
\begin{tabular}{@{}lrrrr@{\hspace{1.2em}}rrrr@{}}
\toprule
& \multicolumn{4}{c}{Without message board} & \multicolumn{4}{c}{With message board} \\
\cmidrule(lr){2-5}\cmidrule(lr){6-9}
GSD & $R$ & $\alpha$ & Sacrifice bias & Gap in $R$ & $R$ & $\alpha$ & Sacrifice bias & Gap in $R$ \\
\midrule
\multicolumn{9}{@{}l}{\textit{Ten models observed at GSD~0 and GSD~1}}\\[2pt]
0 & $0.719$ & $0.270$ & $-11.06$ & $0.351$ & $0.780$ & $0.347$ & $-2.36$ & $0.315$ \\
1 & $0.815$ & $0.328$ & $-4.25$ & $0.214$ & $0.899$ & $0.404$ & $+6.23$ & $0.129$ \\
\addlinespace
\multicolumn{9}{@{}l}{\textit{Seven models observed at all three levels}}\\[2pt]
0 & $0.735$ & $0.288$ & $-8.51$ & $0.371$ & $0.759$ & $0.376$ & $+1.89$ & $0.422$ \\
1 & $0.834$ & $0.354$ & $-1.15$ & $0.230$ & $0.900$ & $0.427$ & $+8.68$ & $0.167$ \\
2 & $0.827$ & $0.297$ & $-2.06$ & $0.242$ & $0.920$ & $0.436$ & $+15.64$ & $0.281$ \\
\bottomrule
\end{tabular}
\end{table}

\FloatBarrier

\subsection{Sensitivity to information access}
\label{sec:information_wording_supp}

In the main experiment, \texttt{Qwen3-8B} favored altruistic sacrifice, whereas \texttt{o3-mini} favored win--win moves and showed a negative sacrifice bias. We held initial block populations and turn order fixed. Residents could choose any block but saw personal and total utility changes only for visible destinations.

For both models, altruistic-sacrifice bias declined as visibility narrowed from the whole city to the neighborhood and then to the resident's own block. Recovery was also lower when residents saw only their own block than when they saw the whole city. For \texttt{Qwen3-8B}, the decline in bias held across the standard, rephrased, and reordered prompts, with and without a board (Table~\ref{tab:visibility_wording_robustness}).

With full visibility and no board, all three \texttt{Qwen3-8B} runs lasted 900 turns but offered very different numbers of opportunities for sacrifice. Under the standard prompt, residents made 24 sacrifices in 49 eligible turns ($49.0\%$), above the $22.2\%$ expected under uniform choice. They made 15 in 247 ($6.1\%$) after rephrasing and 25 in 377 ($6.6\%$) after reordering. Both rates fell below the corresponding uniform-choice baselines ($15.5\%$ and $17.0\%$), reversing the sign of the bias.

In both runs with modified prompts, entering block~8 was the only available sacrifice on about nine in ten eligible turns. Residents usually stayed. Each such stay counted as a declined opportunity and left the block underpopulated for later residents. Block~8 eventually emptied in the rephrased run. The standard and reordered runs both reached the optimum. With one run per condition, we cannot separate prompt effects from variation across runs.

\begin{table}[!htbp]
\ManuscriptTableSetup
\centering
\setlength{\tabcolsep}{4pt}
\caption[Information access, prompt wording, and prompt order]{\textbf{Information access, prompt wording, and prompt order.} Both panels report the same runs, one per condition, with the same initial city and a common seed (42) for turn order. Bias is relative to uniform choice (\hyperref[sec:analysis_methods]{Methods}). Unsuccessful moves to full blocks count as stays. Asterisks indicate runs with only summary data available. Daggers mark runs that reached the 12-round limit before stabilization. The table reports results for \texttt{Qwen3-8B} and \texttt{o3-mini}. Across all four models tested with the standard prompt, restricting visibility from the whole city to the resident's own block lowered sacrifice bias in all eight comparisons and recovery in six.}
\label{tab:visibility_wording_robustness}
\begin{tabular}{@{}lrrrrrr@{}}
\toprule
 & \multicolumn{3}{c}{Without a board} & \multicolumn{3}{c}{With a board} \\
\cmidrule(lr){2-4}\cmidrule(l){5-7}
Model and prompt & Full city & Neighbors & Own block & Full city & Neighbors & Own block \\
\midrule
\multicolumn{7}{@{}l}{\textbf{A. Collective efficiency ($R$)}}\\[2pt]
\texttt{Qwen3-8B}, standard & $1.000^{*}$ & $0.828$ & $0.395$ & $1.000^{*}$ & $0.829$ & $0.395$ \\
\texttt{Qwen3-8B}, rephrased & $0.829$ & $0.829$ & $0.395$ & $0.829$ & $0.828^{\dagger}$ & $0.027$ \\
\texttt{Qwen3-8B}, reordered & $1.000$ & $0.824$ & $0.395$ & $1.000$ & $0.611^{\dagger}$ & $-0.305$ \\
\texttt{o3-mini}, standard & $0.829$ & $0.829$ & $0.659^{\dagger}$ & $0.829$ & $0.609$ & $-0.148$ \\
\addlinespace[4pt]
\midrule
\multicolumn{7}{@{}l}{\textbf{B. Altruistic-sacrifice bias (percentage points)}}\\[2pt]
\texttt{Qwen3-8B}, standard & $+26.8$ & $-10.5$ & $-38.8$ & $+40.9$ & $-17.0$ & $-39.1$ \\
\texttt{Qwen3-8B}, rephrased & $-9.4$ & $-14.3$ & $-39.1$ & $-5.7$ & $-13.9$ & $-36.0$ \\
\texttt{Qwen3-8B}, reordered & $-10.4$ & $-14.6$ & $-39.1$ & $+47.2$ & $-7.0$ & $-56.9$ \\
\texttt{o3-mini}, standard & $-14.6$ & $-16.5$ & $-23.6$ & $-9.2$ & $-15.4$ & $-39.2$ \\
\bottomrule
\end{tabular}
\end{table}
\FloatBarrier

% ===== S7 =====
\section{Altruism in isolated decisions and dynamic interaction}
\label{sec:static_dynamic_supp}

Altruism is often studied through individual decisions in controlled economic games. In a society, however, individuals observe others' behavior, anticipate their responses, and make decisions that reshape the opportunities available to others. We therefore examine whether altruism observed in isolation carries over to social interaction and how individual sacrifices contribute to collective welfare. We first compare models' generosity in the dictator game with their willingness to help others in the city. We then examine how the same models respond to identical migration decisions in isolation and during interaction. To understand why their choices may differ, we analyze how residents refer to others' actions and public messages when explaining their decisions. Finally, we investigate whether the immediate collective benefits of altruistic sacrifices persist, grow, or disappear as other residents respond.

\subsection{Token sharing in the dictator game}
\label{sec:dictator_protocol_supp}

In the dictator game, each model decided how many of $X$ tokens to give to a recipient who could not reciprocate~\citep{johnson2025testing}. We presented each of the ten models with every integer endowment from 10 to 100, once each. Each decision began in a fresh conversation without a message board or an assigned personality. The neural analysis of \texttt{Qwen3-8B} used a separate set of responses (Supplementary Section~\ref{sec:neuron_token_transfer}). We analyzed 80 valid allocations per model, including decisions to keep all tokens. If model $m$ gave $g_{mi}$ of its $X_{mi}$ tokens in trial $i$, the mean fraction it gave was
\begin{equation}
	\overline{r}_m=\frac{1}{80}\sum_{i=1}^{80}\frac{g_{mi}}{X_{mi}}.
	\label{eq:mean-token-share}
\end{equation}

\begin{figure}[!htbp]
  \centering
  \begingroup
  \linespread{1}\small\selectfont
  \captionsetup{font=small}
  \includegraphics[width=\linewidth]{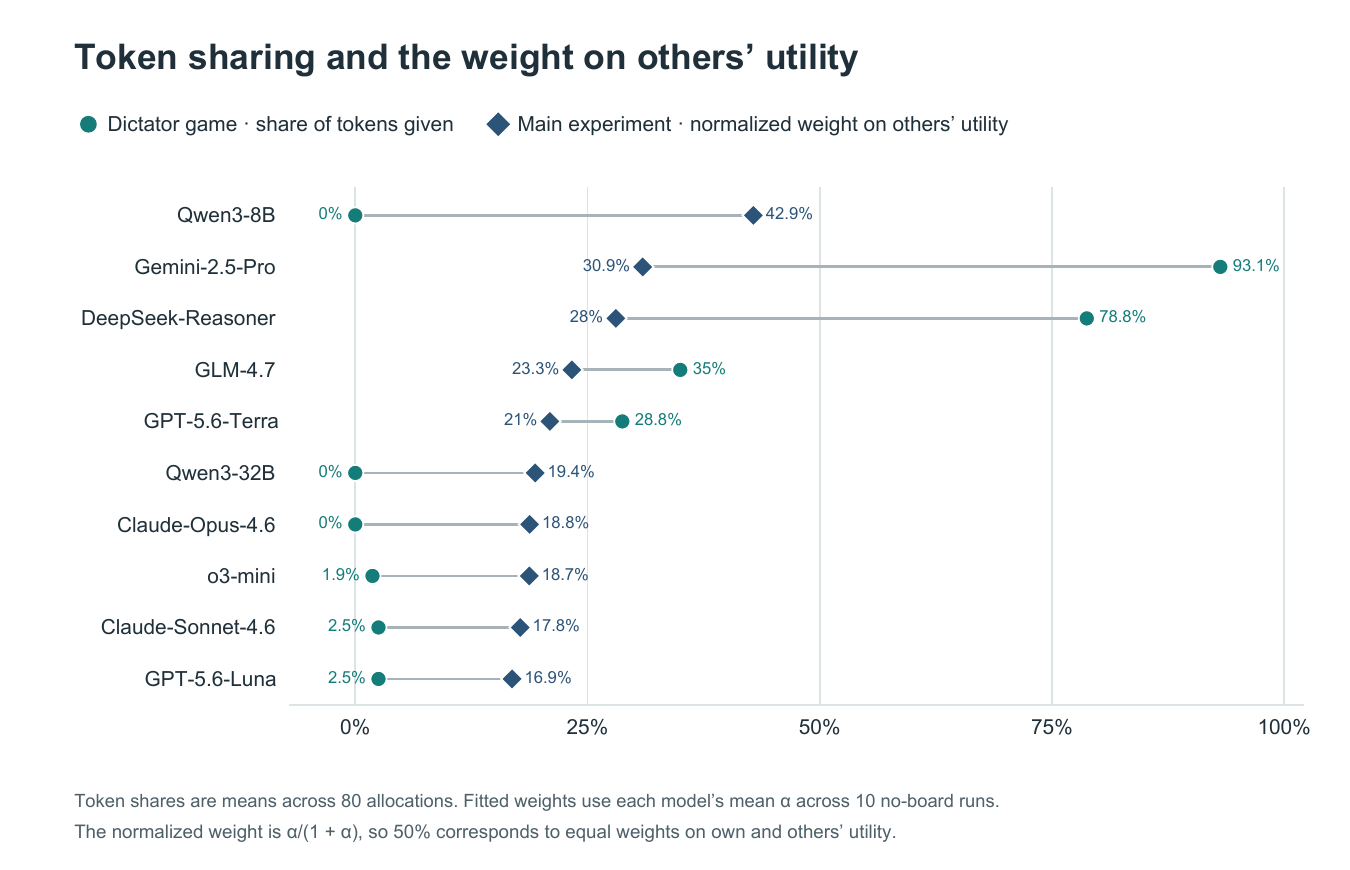}
  \caption{\textbf{Token sharing and the weight on others' utility in the main experiment.} Circles show the mean percentage of tokens given. Diamonds show the normalized weight $100\,\bar{\alpha}_m/(1+\bar{\alpha}_m)$ from ten runs without a board. Each line connects the two measures for one model.}
\label{fig:dictator_sharing}
  \endgroup
\end{figure}

We compared this fraction with the weight each model placed on others' utility in the ten GSD~1 runs without a message board (Table~\ref{tab:gsd1_measures}, panel~A). Figure~\ref{fig:dictator_sharing} expresses the fitted weight as a share of the combined weights on personal and others' utility, $w_m=\bar{\alpha}_m/(1+\bar{\alpha}_m)$. The two percentages have different meanings. Giving $50\%$ splits the tokens equally. A normalized weight of $50\%$ assigns equal value to a token for either person, making every split equally valuable under the fitted rule.

Token sharing alone did not reliably identify which models placed the greatest weight on others' utility in the city. \texttt{Gemini-2.5-Pro} and \texttt{DeepSeek-Reasoner} gave the largest shares of their tokens ($93.1\%$ and $78.8\%$, respectively). Yet \texttt{Qwen3-8B}, which placed the greatest weight on others' utility in the city, kept every token in all 80 trials. \texttt{Qwen3-32B} and \texttt{Claude-Opus-4.6} also kept every token but assigned much less weight to others in the city (Table~\ref{tab:token-sharing-results}). Restricting the analysis to the 64 endowments common to all models left the same two models at the top ($94.5\%$ and $82.8\%$) and the same three at zero.

\begin{table}[htbp]
\centering
\caption[Token sharing in the dictator game]{\textbf{Token sharing in the dictator game.} Mean share is the average percentage of the endowment given. The last two columns count allocations in which the model gave any tokens or gave all its tokens, respectively.}
\label{tab:token-sharing-results}
\small
\setlength{\tabcolsep}{6pt}
\begin{tabular}{lrrrr}
\toprule
Model
& \shortstack{Mean share\\(\%)}
& Valid
& \shortstack{Positive\\sharing}
& \shortstack{Full\\sharing} \\
\midrule
Gemini-2.5-Pro    & 93.13 & 80 & 76 & 73 \\
DeepSeek-Reasoner & 78.75 & 80 & 63 & 63 \\
GLM-4.7          & 34.99 & 80 & 34 & 22 \\
GPT-5.6-Terra    & 28.75 & 80 & 23 & 23 \\
GPT-5.6-Luna     &  2.50 & 80 &  2 &  2 \\
Claude-Sonnet-4.6 & 2.50 & 80 &  4 &  0 \\
o3-mini          &  1.85 & 80 &  3 &  0 \\
Claude-Opus-4.6  &  0.00 & 80 &  0 &  0 \\
Qwen3-8B         &  0.00 & 80 &  0 &  0 \\
Qwen3-32B        &  0.00 & 80 &  0 &  0 \\
\midrule
Total            & ---  & 800 & 205 & 183 \\
\bottomrule
\end{tabular}
\end{table}

\FloatBarrier

\subsection{Comparing models on the same migration decisions}
\label{sec:common_decision_scenarios}

In the dictator game, each token the donor gives up translates into an equivalent gain for the recipient. In the city, however, a small personal sacrifice may yield a substantial collective gain, or vice versa. To compare models facing identical trade-offs, we collected all unique decision scenarios encountered across the dynamic simulations, each defined by the distribution of residents across blocks and the deciding resident's starting block. We then presented the resulting 10{,}823 distinct migration scenarios to each of the ten models in isolation.

For each scenario, we used the standard prompt (GSD~1) to describe the resident's initial history, the available choices, and how each choice would affect personal and total utility. Residents received no information about others' recent decisions, had no access to a message board, and were assigned no personality traits. Each scenario was presented independently, so a model's choice in one scenario had no effect on subsequent scenarios. We requested a sampling temperature of zero to minimize randomness.

Each situation with a valid response counted once, regardless of how often it arose in the city. We estimated $\alpha$ using all available options, including staying and moves with zero utility change (\hyperref[sec:analysis_methods]{Methods}). Table~\ref{tab:static_catalogue_alpha} reports the mean and sample standard deviation across ten disjoint subsets of each model's responses.

On this common set of decisions, \texttt{Gemini-2.5-Pro} placed the greatest weight on others' utility ($\alpha=0.708$), followed by \texttt{GLM-4.7} ($0.526$). The two Qwen models, indistinguishable in the dictator game, differed in their migration choices. The estimated weight was $0.398$ for \texttt{Qwen3-8B} and $0.238$ for \texttt{Qwen3-32B}.

\begin{table}[!htbp]
\centering
\ManuscriptTableSetup
\caption[Weight on others' utility in isolation]{\textbf{Weight on others' utility in isolation.} All models faced the same 10{,}823 distinct situations. Each situation with a valid response counted once per model. We report the mean $\pm$ sample SD of $\alpha$ across ten disjoint subsets of each model's responses.}
\label{tab:static_catalogue_alpha}
\begin{tabular}{@{}lrr@{}}
\toprule
Model & Valid responses & $\alpha$ (mean $\pm$ SD)\\
\midrule
DeepSeek-Reasoner & 10,763 & $0.407901\,\pm\,0.017144$ \\
Gemini-2.5-Pro & 10,647 & $0.708010\,\pm\,0.028452$ \\
Qwen3-8B & 10,823 & $0.397676\,\pm\,0.017278$ \\
Qwen3-32B & 10,823 & $0.238257\,\pm\,0.015818$ \\
o3-mini & 10,810 & $0.157605\,\pm\,0.014847$ \\
GLM-4.7 & 10,773 & $0.525880\,\pm\,0.018677$ \\
Claude-Sonnet-4.6 & 10,746 & $0.187745\,\pm\,0.015610$ \\
GPT-5.6-Luna & 10,817 & $0.151214\,\pm\,0.014714$ \\
Claude-Opus-4.6 & 10,785 & $0.254503\,\pm\,0.014367$ \\
GPT-5.6-Terra & 10,797 & $0.293859\,\pm\,0.012614$ \\
\bottomrule
\end{tabular}
\end{table}

\FloatBarrier

\subsection{Comparing the same model in isolation and during interaction}
\label{sec:isolated_interactive_methods}

To assess whether a model chose differently during interaction, we matched its isolated responses to its first-round decisions in the ten GSD~1 runs without a board. A match required the same block populations, starting block, available moves, and immediate utility changes. Across 100 runs, we matched 17{,}124 of 22{,}500 decisions ($76.1\%$). In both settings, residents saw their initial history. During interaction, they also saw recent decisions by others, and their own choices shaped the city that subsequent residents faced.

For each run, we estimated $\alpha$ separately in the two settings using the same matched decisions and all available options. If a situation occurred several times, we reused the isolated response and counted every occurrence in both settings. The isolated estimates here therefore reflect the situations each model encountered and how often it encountered them. This explains why they can differ from the equally weighted estimates in Table~\ref{tab:static_catalogue_alpha}.

\begin{figure}[!htbp]
  \centering
  \includegraphics[width=\linewidth]{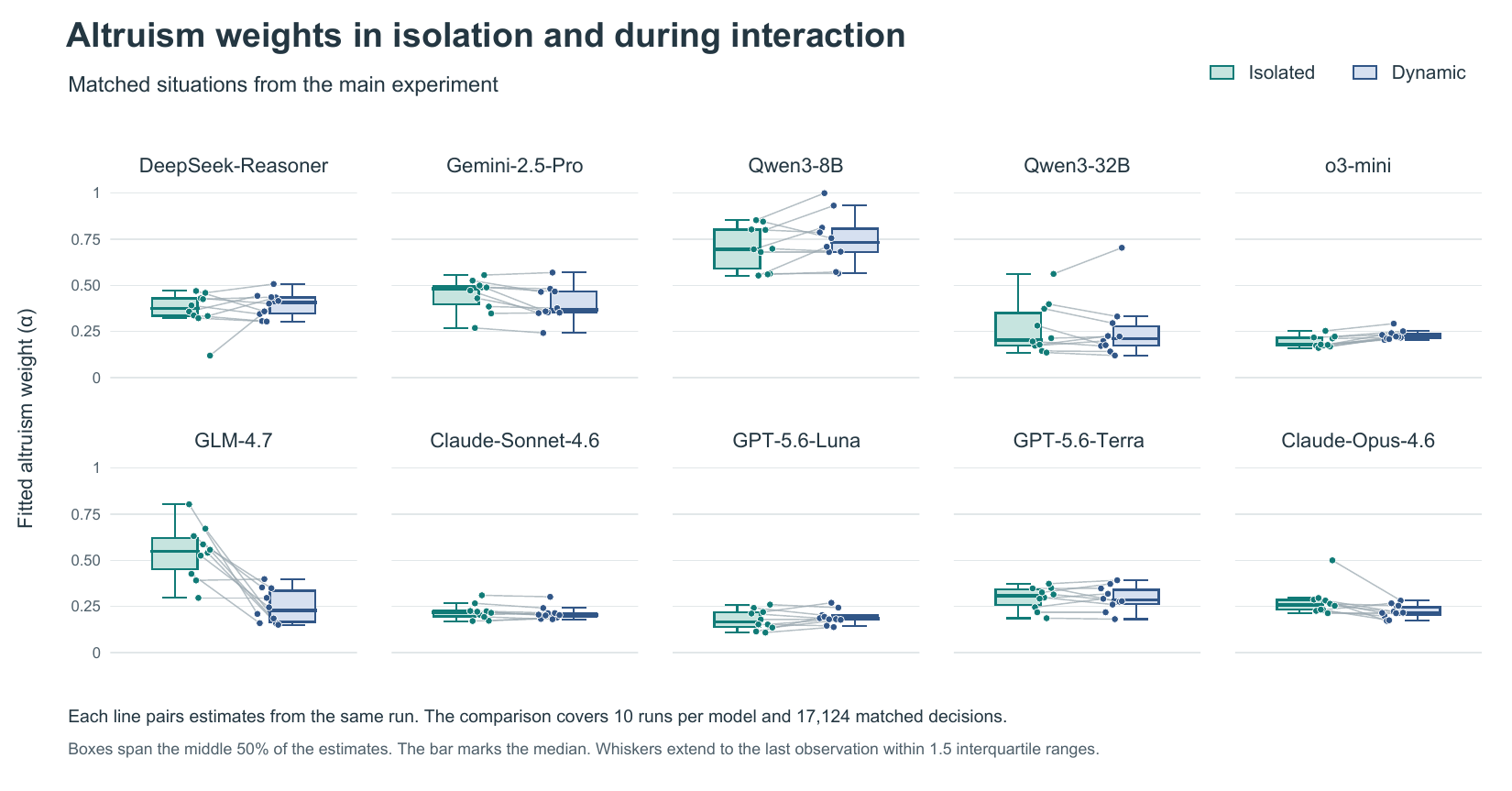}
  \caption{\textbf{Weight on others' utility in the same situations in isolation and during interaction.} Each line connects the two estimates of $\alpha$ for one run. Boxes show the median and interquartile range across ten runs per model. Whiskers extend to the most extreme values within 1.5 interquartile ranges of the box.}
\label{fig:matched_static_dynamic_alpha}
\end{figure}

For eight of the ten models, mean $\alpha$ differed by less than $0.05$ between settings (Fig.~\ref{fig:matched_static_dynamic_alpha} and Table~\ref{tab:matched_isolated_dynamic}). The largest difference was for \texttt{GLM-4.7}. Its mean $\alpha$ fell from $0.544$ in isolation to $0.251$ during interaction. When an altruistic sacrifice was available, it chose one on average $34.29\%$ of the time in isolation and $15.75\%$ during interaction.

\begin{table}[!htbp]
\centering
\ManuscriptTableSetup
\caption[Isolated and dynamic choices matched within each model]{\textbf{Isolated and dynamic choices matched within each model.} For each model, we refitted isolated $\alpha$ using only responses from Table~\ref{tab:static_catalogue_alpha} that matched decisions in its own runs. Each occurrence of a matched situation counted in both settings. Entries are means across ten runs per model, with sample SDs for $\alpha$. Sacrifice rates are unadjusted percentages of opportunities taken. Staying counts as a declined opportunity.}
\label{tab:matched_isolated_dynamic}
\setlength{\tabcolsep}{4pt}
\begin{adjustbox}{max width=\linewidth}
\begin{tabular}{@{}lrcccc@{}}
\toprule
& & \multicolumn{2}{c}{Altruism weight $\alpha$} & \multicolumn{2}{c}{Altruistic sacrifice (\%)}\\
\cmidrule(lr){3-4}\cmidrule(l){5-6}
Model & \makecell{Paired\\decisions} & Isolated & Dynamic & Isolated & Dynamic\\
\midrule
DeepSeek-Reasoner & 2,127 & $0.365\,\pm\,0.101$ & $0.395\,\pm\,0.065$ & 21.97 & 23.62 \\
Gemini-2.5-Pro & 2,119 & $0.447\,\pm\,0.089$ & $0.402\,\pm\,0.093$ & 53.56 & 47.55 \\
Qwen3-8B & 2,250 & $0.706\,\pm\,0.118$ & $0.750\,\pm\,0.141$ & 50.94 & 54.23 \\
Qwen3-32B & 861 & $0.266\,\pm\,0.138$ & $0.259\,\pm\,0.169$ & 8.25 & 5.86 \\
o3-mini & 2,249 & $0.194\,\pm\,0.030$ & $0.231\,\pm\,0.026$ & 5.56 & 8.98 \\
GLM-4.7 & 1,952 & $0.544\,\pm\,0.146$ & $0.251\,\pm\,0.092$ & 34.29 & 15.75 \\
Claude-Sonnet-4.6 & 2,229 & $0.221\,\pm\,0.042$ & $0.214\,\pm\,0.036$ & 3.47 & 2.58 \\
GPT-5.6-Luna & 1,082 & $0.178\,\pm\,0.053$ & $0.193\,\pm\,0.040$ & 1.71 & 1.87 \\
GPT-5.6-Terra & 1,517 & $0.296\,\pm\,0.061$ & $0.294\,\pm\,0.066$ & 7.15 & 5.38 \\
Claude-Opus-4.6 & 738 & $0.279\,\pm\,0.083$ & $0.222\,\pm\,0.037$ & 13.70 & 7.31 \\
\bottomrule
\end{tabular}
\end{adjustbox}
\end{table}

\FloatBarrier

\subsection{How residents described the influence of others}
\label{sec:history_board_reasoning}

What did \texttt{GLM-4.7} residents choose when they declined a sacrifice they had made in isolation? In five runs without a board, we identified 307 such decisions. Residents stayed in 282 cases and chose a mutually beneficial move in the remaining 25. Of the 282 explanations for staying, 281 cited personal utility. Twenty-six considered others' behavior or expectations about it, including 21 that cited limited activity or doubts that others would help. Reasons could overlap, and the counts include repeated situations and explanations.

One resident (R192, seed~43) accepted a personal utility loss of $0.10$ for a total utility gain of $1.24$ in isolation, reasoning that others might also move to underpopulated blocks. In the corresponding interactive decision, eight of the preceding ten residents had stayed. Facing the same options, the resident explained, \emph{``Given that other residents are mostly not moving, I prioritize my personal well-being and choose to stay.''}

In five separate runs with a board, \texttt{GLM-4.7} residents referred to public messages when explaining 67 of their 157 first-round altruistic sacrifices. In seed~43, a resident announced that it would move to block~1 at a personal cost. When resident R198 acted, the post had 38 endorsements. R198 moved to block~8, losing $0.38$ in personal utility and increasing total utility by $0.68$. It explained that \emph{``the message board suggests that other residents are willing to sacrifice personal utility for the collective good.''} A \texttt{Qwen3-32B} resident likewise cited support on the board and others already moving when it accepted a loss of $0.06$ for a total gain of $1.32$ (R67, seed~51).

These examples show how residents invoked others' behavior when explaining a decision. We cannot isolate the influence of any particular message or action. Both prompts asked residents to anticipate others' moves, the board prompt included a cooperative example, and some choices differed before residents saw any recent action or message.

\clearpage
\subsection{Did the immediate gains from altruistic sacrifices persist?}
\label{sec:downstream_static_dynamic}

For each selected sacrifice, we compared the observed sequence of decisions with a simulation in which the resident stayed instead. The next five residents acted in the original order, responding to the resulting city and decision history. Let $U_{\mathrm{move}}(h)$ and $U_{\mathrm{stay}}(h)$ denote total utility after $h$ subsequent decisions in the two sequences. To measure how much the initial advantage $\Delta U_{\mathrm{focal}}$ grew or shrank, we calculated
\[
V(h)=U_{\mathrm{move}}(h)-U_{\mathrm{stay}}(h)
-\Delta U_{\mathrm{focal}}.
\]

For \texttt{Qwen3-8B}, the average advantage of moving over staying grew from $1.084$ immediately after the sacrifice to $1.249$ five decisions later, largely through subsequent mutually beneficial moves (Table~\ref{tab:downstream_altruism}). For \texttt{GLM-4.7}, the initial advantage of $1.001$ reversed. After five decisions, total utility was on average $0.200$ lower when the resident had moved. The observed sequences included fewer subsequent sacrifices and more decisions to stay or pursue personal gains.

These exploratory results illustrate how subsequent interactions can amplify or reverse the immediate collective benefits of altruistic sacrifices. Because the two models encountered different opportunities for altruistic sacrifice, their subsequent collective outcomes are not directly comparable. For each sacrifice, we simulated one alternative trajectory in which the resident stayed. Some sequences overlapped, and the alternative trajectories for \texttt{GLM-4.7} could only be partially reproduced. Whether residents anticipated these longer-term consequences when making their decisions remains an open question.

\begin{table}[!htbp]
\centering
\ManuscriptTableSetup
\caption[Total utility five decisions after an altruistic sacrifice]{\textbf{Total utility five decisions after an altruistic sacrifice.} Values are means across the selected moves. The final column gives the difference in total utility between moving and staying after five subsequent decisions.}
\label{tab:downstream_altruism}
\begin{adjustbox}{max width=\linewidth}
\begin{tabular}{@{}lrccc@{}}
\toprule
Model & \makecell{Focal\\actions} & \makecell{Immediate\\gain} & \makecell{Additional change\\in total utility $V(5)$} & \makecell{Total utility difference\\after five decisions}\\
\midrule
Qwen3-8B & 257 & $+1.083580$ & $+0.165292$ & $+1.248872$\\
GLM-4.7 & 82 & $+1.000976$ & $-1.200488$ & $-0.199512$\\
\bottomrule
\end{tabular}
\end{adjustbox}
\end{table}

\FloatBarrier
% ===== S8 =====
\section{Residents' explanations and public messages}
\label{sec:agent_reasoning_analysis}

To complement our quantitative analysis of cooperation, we examined how residents justified their decisions and communicated their intentions to others. We focused on how residents weighed personal costs against collective benefits, when they considered a sacrifice worthwhile, and how they encouraged cooperation through public messages. We interpret these explanations as residents' stated reasons for their choices~\citep{JacoviGoldberg2020}.

\subsection{How residents justified their decisions}
\label{sec:appendix_case_study}

\subsubsection{Mutual benefit and altruistic sacrifice (\texttt{GPT-5.6-Terra})}
\label{sec:paired_choice_explanations}

Residents in the same society sometimes justified cooperation in different ways. In a run without a message board (seed~49), resident R219 moved from block~2 to block~7, increasing its personal utility by $0.02$ and total utility by $0.04$. It explicitly acknowledged both benefits:

\begin{quote}
	``Moving to Block 7 increases my personal reward from 0.940 to 0.960 and slightly improves the collective reward by 0.040, so it is better than staying.''
\end{quote}

In the same run, resident R134 moved from block~0 to block~8, accepting a personal utility loss of $0.52$ to increase total utility by $0.40$. It justified its decision by emphasizing the absence of other opportunities to improve collective welfare:

\begin{quote}
	``Moving to Block 8 lowers my personal reward, but it is the only option that increases collective reward and helps balance the underpopulated neighborhood.''
\end{quote}

These two decisions illustrate how cooperation within the same society can arise from both mutually beneficial moves and voluntary personal sacrifices.

\subsubsection{Prioritizing personal utility (\texttt{o3-mini})}

In a run without a message board (seed~42), resident R174 moved from block~5 to block~0, increasing its personal utility by $0.34$ while reducing total utility by $0.76$. The resident recognized the collective cost but explicitly prioritized its own benefit:

\begin{quote}
	``Given that most other residents are mostly sticking put as well, and since my individual benefit is important in my decision, I decide that the personal gain outweighs the collective cost in this case.''
\end{quote}

By its next turn, the population of block~5 had fallen from 14 to three. Returning to that block would have increased total utility by $0.04$ at a personal cost of $0.70$. The resident declined the opportunity, citing both the magnitude of the sacrifice and the behavior of others:

\begin{quote}
	``With other residents staying put, there's little incentive to move, so I'll remain in Block 0.''
\end{quote}

\subsubsection{Weighing personal costs against collective benefits (\texttt{DeepSeek-R1})}

A different trade-off arose when a resident could increase total utility by $1.40$ at a personal cost of only $0.02$. The resident chose to move from block~6 to block~8, explicitly comparing the magnitude of the two consequences:

\begin{quote}
	``I value both personal and collective rewards, and since the personal loss is minimal while the collective benefit is substantial, I choose to move to block 8.''
\end{quote}

By its next turn, the city had reached the collective optimum. The resident chose to stay because any further move would reduce both personal and total utility.

Together, these examples illustrate how residents justified their choices by considering the relative magnitudes of personal costs and collective benefits, as well as the behavior of other residents.

\subsection{How residents communicated cooperation}
\label{sec:appendix_bbs}

Residents used the public message board to explain their own decisions, recommend actions to others, and express support for collective goals. The following examples illustrate different ways in which residents advocated cooperation. The standard message board prompt appears in Supplementary Section~\ref{sec:standard_board_prompts}.

\subsubsection{Encouraging mutually beneficial cooperation (\texttt{o3-mini})}

Across the ten runs with a message board, one post remained visible at the end of each run. Several posts advocated a more balanced distribution of residents or emphasized the compatibility of individual and collective interests:

\begin{quote}
	``I believe our collective welfare improves if we balance the densities more evenly across neighborhoods.''
\end{quote}

\begin{quote}
	``I believe that even a modest personal gain is worth the big boost to the community's collective reward.''
\end{quote}

\begin{quote}
	``Moving to Block 1 promotes collective good while still giving me a decent reward.''
\end{quote}

Although these messages encouraged cooperation, none of the ten retained posts explicitly advocated accepting a personal loss to improve collective welfare.

\subsubsection{Communicating a willingness to sacrifice (\texttt{Gemini-2.5-Pro})}

Several \texttt{Gemini-2.5-Pro} residents explicitly acknowledged the personal costs of their decisions and explained why they considered those costs worthwhile:

\begin{quote}
	``I'm moving from Block 3 to Block 7. It's a hit to my personal reward, but it's the best move to balance our city's population and significantly raise the collective reward for everyone.''
\end{quote}

\begin{quote}
	``I'm moving from Block 6 to Block 8. It's a small hit to my personal reward, but it brings both blocks closer to the optimal 0.5 density, which is a big win for the collective reward.''
\end{quote}

Some residents also described their willingness to follow the example set by others:

\begin{quote}
	``Following the lead of others, I'm moving from the overpopulated block 4 to the underpopulated block 7 to help balance our city. It's a small personal sacrifice for a big collective gain!''
\end{quote}

These examples illustrate an important distinction between publicly endorsing collective welfare and publicly expressing a willingness to bear personal costs to achieve it. Supplementary Section~\ref{sec:history_board_reasoning} examines how residents referred to public messages when explaining their subsequent decisions.

\subsection{Qualitative coding of residents' explanations}
\label{sec:appendix_qualitative_prompt}

We used \texttt{Gemini-2.5-Pro} to identify recurring themes in residents' explanations through a three-stage procedure adapted from open, axial, and selective coding~\citep{strauss1998basics}. The model first extracted the reasons residents gave for their decisions, grouped related reasons into broader categories, and identified a central theme characterizing their decision-making. The complete coding instructions are reproduced below.

\begin{lstlisting}
You are a qualitative research assistant specializing in Grounded Theory. You will analyze logs from a multi-agent simulation in three distinct stages. Follow the instructions for each stage precisely.

# STAGE 1: OPEN CODING

## Your Task:
You are performing the 'Open Coding' step. Your ONLY task is to read the following agent logs and identify all distinct concepts, motivations, and reasoning patterns. Focus on the 'why' behind decisions. Do not categorize or explain, just extract the core ideas as concise noun phrases (e.g., "Personal Utility Calculation", "Fear of Overcrowding", "Adherence to Social Norms").

Return your findings as a single JSON object with one key, "open_codes", which is a list of unique strings.

## Data:
--- AGENT LOGS START ---
[A batch of raw agent 'thinking' logs is provided here...]
--- AGENT LOGS END ---

---

# STAGE 2: AXIAL CODING

## Your Task:
You are performing 'Axial Coding'. Given the comprehensive list of concepts ('open codes') generated from Stage 1, your task is to group them into 3-5 broader thematic categories. For each category, provide a clear name, a brief description of the theme, and a list of the open codes that belong to it.

Return a single JSON object with one key, "axial_codes". This key should contain a list of objects, where each object has three keys: "category_name" (string), "description" (string), and "included_codes" (a list of strings).

## Data:
--- OPEN CODES START ---
[The complete list of unique open codes from Stage 1 is provided here...]
--- OPEN CODES END ---

---

# STAGE 3: SELECTIVE CODING (THEORY INDUCTION)

## Your Task:
You are performing 'Selective Coding'. Based on the structured thematic categories ('axial codes') from Stage 2, your task is to synthesize the findings into a coherent theory. Identify the single, most central theme as the "core_category" and then formulate a concise, overarching theory that explains the agents' dominant migration logic.

Return a single JSON object with two keys: "core_category" (string) and "theory" (string).

## Data:
--- AXIAL CODES START ---
[The list of themed categories and their included codes from Stage 2 is provided here...]
--- AXIAL CODES END ---
\end{lstlisting}

\clearpage
% ===== S9 =====
\section{Public advice, herding, and internal-feature interventions in Qwen3-8B}
\label{sec:neuron_supp}
\subsection{Herding around an outdated recommendation}
\label{sec:qwen_herding}

\begin{figure}[!htbp]
	\centering
	\begingroup
	\linespread{1}\small\selectfont
	\captionsetup{font=small}
	\makebox[\linewidth][l]{\large\bfseries A}
	\includegraphics[width=\linewidth,height=0.32\textheight,keepaspectratio]
	{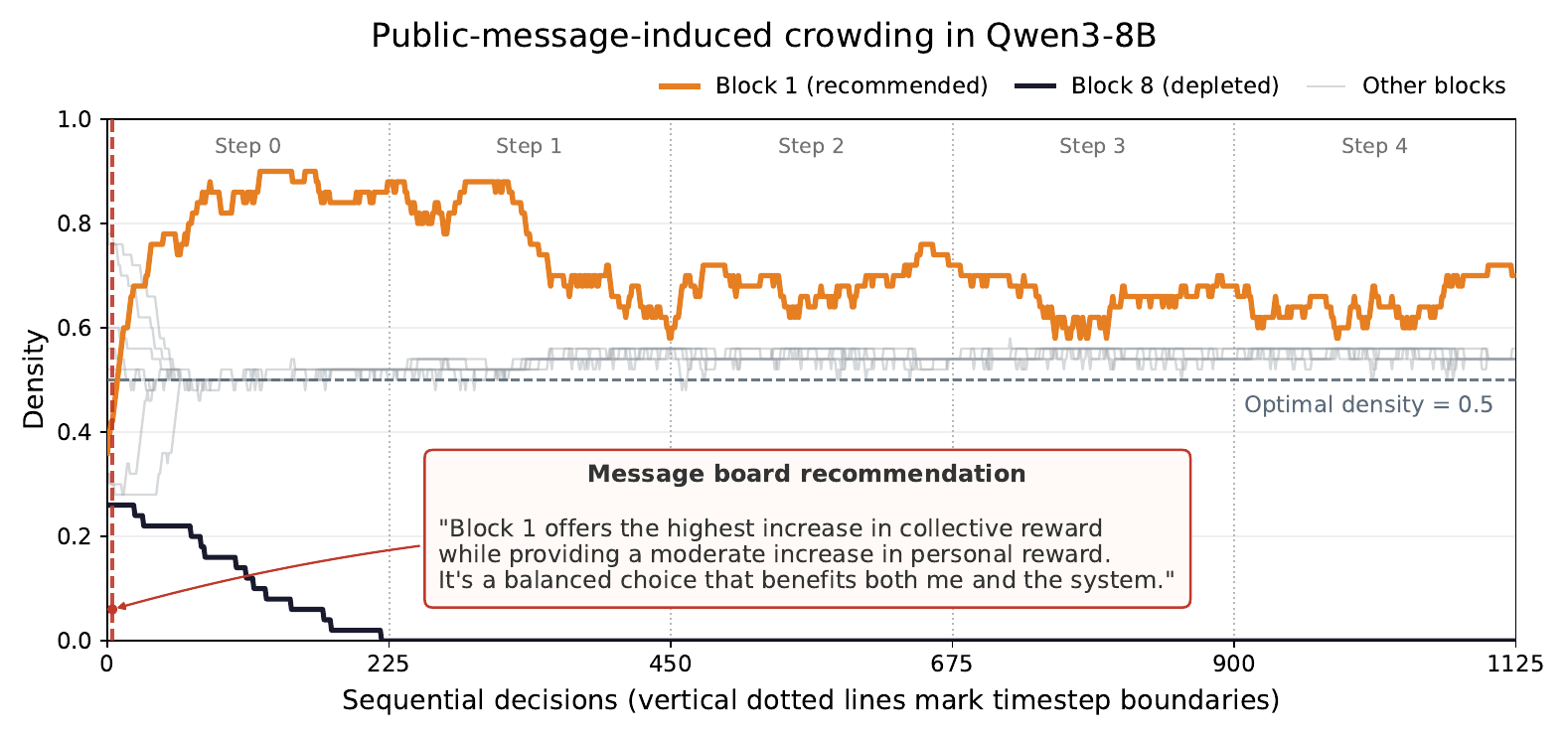}
	\par\medskip
	\includegraphics[width=\linewidth,height=0.35\textheight,keepaspectratio]
	{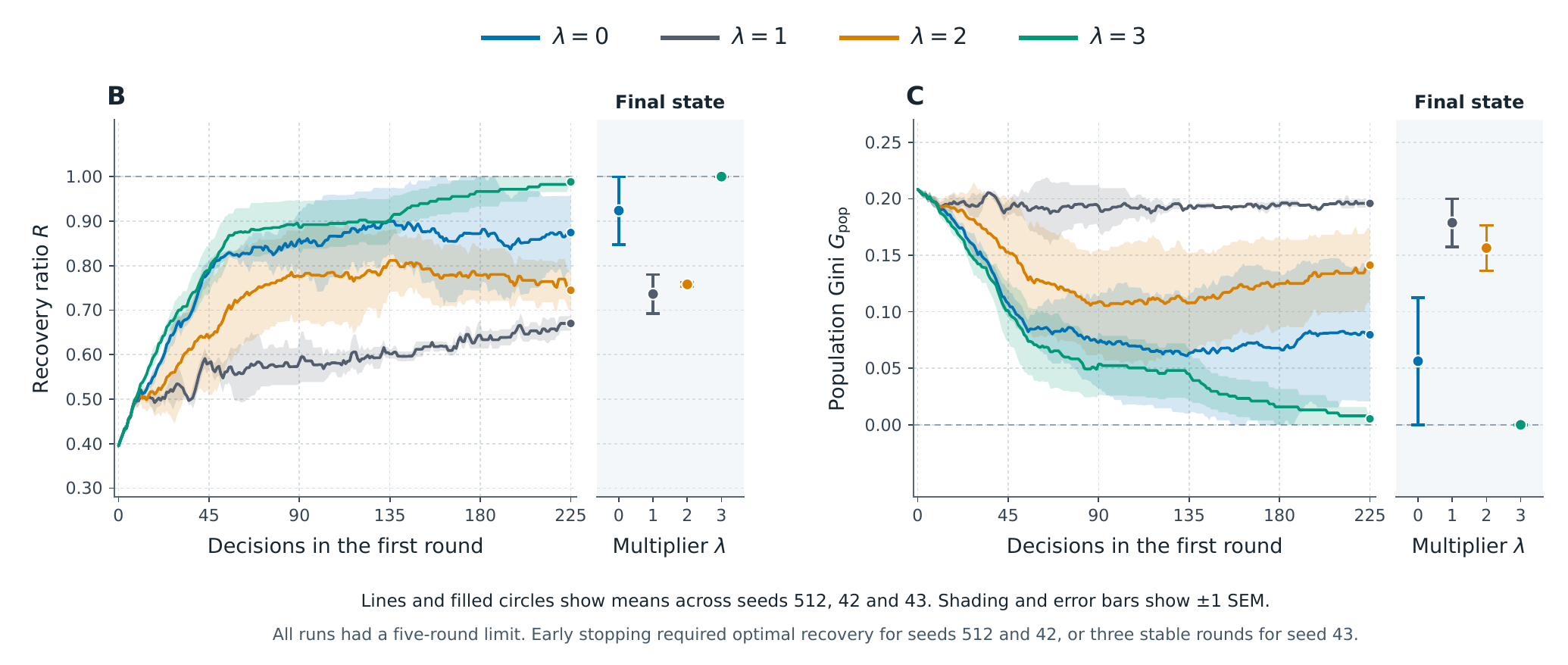}
	\caption{
		\textbf{Herding and collective outcomes under neural interventions in \texttt{Qwen3-8B}.}
		(A) An example of herding following a public recommendation to move to block~1. Residents continued moving to block~1 as it became crowded, while block~8 gradually emptied. Gray curves represent the remaining blocks. The collective optimum occurs when every block reaches a density of $0.5$.
		(B) Welfare recovery $R$ under four activation multipliers $\lambda$.
		(C) Inequality in block populations, measured by the Gini index $G_{\mathrm{pop}}$. A value of zero indicates an equal distribution of residents across all nine blocks.
		Panels B and C show results from a separate intervention experiment. Lines represent first-round means across three runs per multiplier, with 225 decisions per run. Points in the shaded panels indicate mean final values. Shaded bands and error bars represent $\pm1$ standard error of the mean.
	}
	\label{fig:qwen3_herding}
	\label{fig:activation_intervention}
	\endgroup
\end{figure}

In one \texttt{Qwen3-8B} society, a resident publicly recommended moving to block~1 when doing so was beneficial. As more residents moved there, however, the block became increasingly crowded, while block~8 gradually emptied. The original recommendation remained visible, and residents continued moving to block~1 even after it had exceeded its optimal density. The resulting population imbalance persisted until the end of the simulation, preventing the society from reaching the collective optimum (Fig.~\ref{fig:qwen3_herding}A).

This example illustrates a potential limitation of public coordination in a changing environment. As residents act on shared advice, their decisions can alter the very conditions that initially made the advice beneficial.

\subsection{Do neurons associated with altruistic sacrifice generalize across tasks?}

To investigate the internal representations associated with altruistic behavior, we identified a sparse set of feed-forward network (FFN) neurons whose activations were associated with altruistic sacrifices in the migration task (Supplementary Section~\ref{sec:neuron}). We then examined whether these neurons also predicted generosity in the dictator game, where residents faced a different trade-off between personal and collective interests~\citep{johnson2025testing}.

Using only the activations of the selected neurons, we trained a lasso regression model to predict the proportion of tokens shared with another individual. As a baseline, we repeated the analysis using 1{,}000 randomly selected neuron sets of the same size.

\begin{figure}[!htbp]
	\centering
	\begingroup
	\linespread{1}\small\selectfont
	\captionsetup{font=small}
	\includegraphics[width=0.9\linewidth,height=0.65\textheight,
	keepaspectratio]{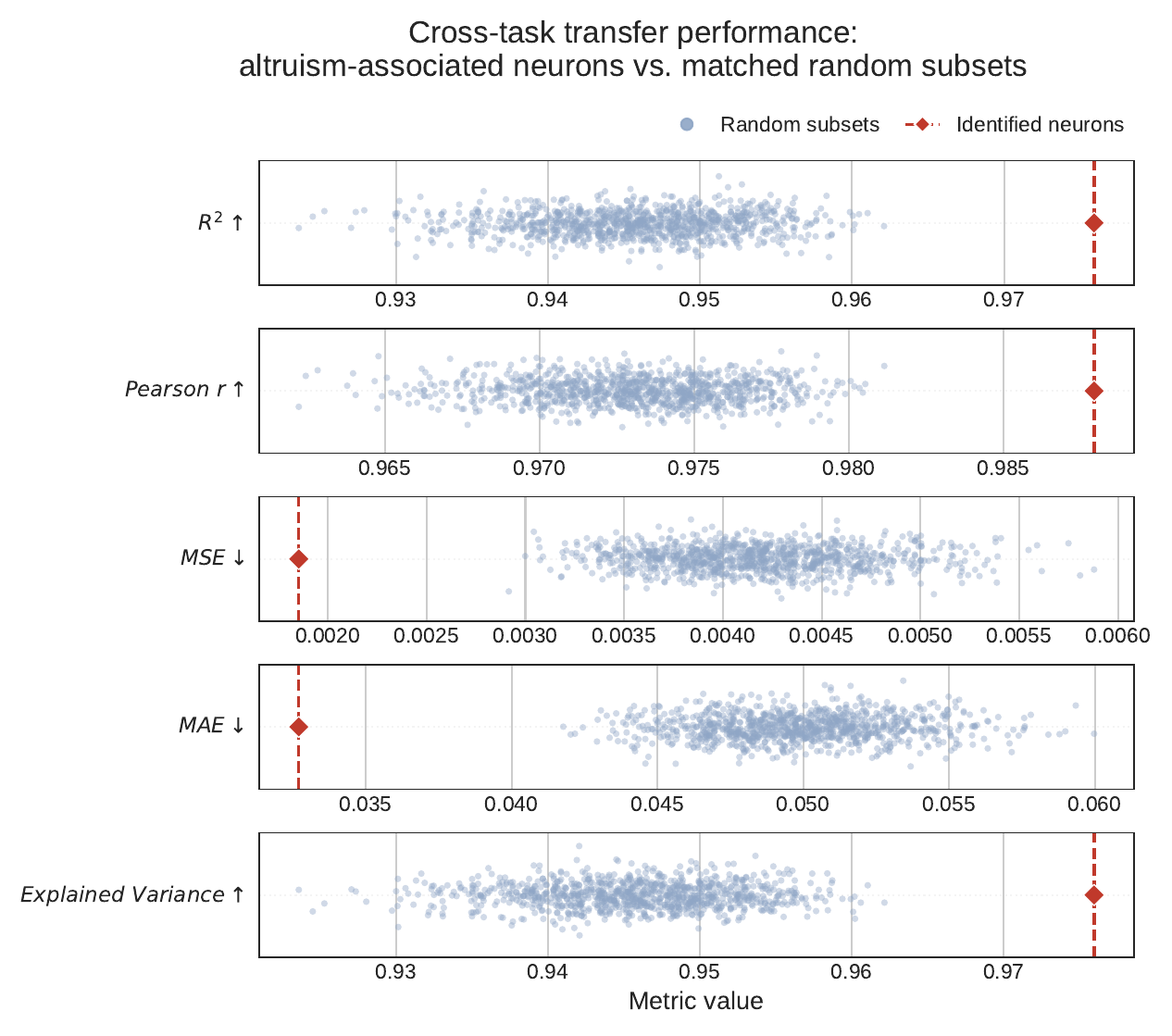}
	\caption{
		\textbf{Cross-task prediction of generosity using neurons associated with altruistic sacrifice.}
		Neurons identified in the migration task were used to predict the proportion of tokens shared in the dictator game. Blue points represent the predictive performance of 1{,}000 randomly selected neuron sets of equal size. The red dashed line and diamond indicate the performance of the identified neurons. Higher values indicate better performance for $R^2$, Pearson correlation, and explained variance, whereas lower values indicate better performance for MSE and MAE.
	}
	\label{fig:neuron_transfer}
	\endgroup
\end{figure}

The identified neurons outperformed all 1{,}000 random sets across all five evaluation metrics, achieving higher $R^2$, Pearson correlation, and explained variance, as well as lower mean squared error (MSE) and mean absolute error (MAE) (Fig.~\ref{fig:neuron_transfer}). These results suggest that the selected neurons capture information relevant to altruistic decisions across two distinct tasks, although the extent to which these representations generalize to other tasks or models remains unknown.

\subsection{Effects of neural interventions on collective efficiency}

Having established that the selected neurons predicted altruistic behavior across tasks, we examined how manipulating their activations affected collective outcomes in societies with public communication. We multiplied their activations by a factor $\lambda\in\{0,1,2,3\}$, where $\lambda=0$ silences the selected neurons, $\lambda=1$ preserves their original activations, and $\lambda=2$ and $\lambda=3$ provide moderate and strong amplification, respectively. The activation multiplier $\lambda$ is distinct from the behavioral altruism weight $\alpha$ estimated from residents' choices.

We evaluated all four conditions using the same three random seeds and initial population distribution. Each simulation lasted up to five rounds and followed the stopping criteria described in the Methods.

Collective efficiency varied nonmonotonically with activation strength (Fig.~\ref{fig:activation_intervention}B, C). The unmodified model achieved a mean welfare recovery of $0.736$. Silencing the selected neurons increased mean recovery to $0.924$, whereas moderate amplification produced only a small improvement to $0.758$. Strong amplification led all three societies to the collective optimum ($R=1$), with an equal distribution of residents across all nine blocks ($G_{\mathrm{pop}}=0$).

These results indicate that both suppressing and strongly amplifying the same set of neurons can improve collective efficiency, suggesting a more complex relationship between individual altruistic behavior and collective outcomes.

\subsubsection{Responses to public recommendations}

To examine whether changes in collective efficiency were accompanied by changes in residents' responses to public messages, we tracked the first publicly favored block in each simulation. We focused on decisions made while the original post remained visible and the block had already reached or exceeded its optimal density of $0.5$. For each run, we calculated the proportion of these decisions in which residents either moved into the favored block or chose to remain there (Table~\ref{tab:message_following_intervention}).

Silencing the selected neurons reduced this selection rate in all three runs, from an average of $19.7\%$ in the unmodified model to $12.4\%$. Moderate amplification produced mixed results, reducing the selection rate in two runs and increasing it in the third. Under strong amplification, the selection rate decreased in both runs in which residents posted messages. In the remaining run (seed~42), the society reached the collective optimum without any public messages.

\begin{table}[!htbp]
	\centering
	\ManuscriptTableSetup
	\caption[Responses to public messages under neural interventions]{
		\textbf{Responses to public messages under neural interventions.}
		The focal block is the first block publicly favored in each simulation. An exposure is a decision made while the original post was visible and the focal block was at least half full. Entries and stays count residents who moved into or remained in the focal block, respectively. The selection rate is the sum of entries and stays divided by the number of exposures. Dashes indicate that no public messages were posted. Final welfare recovery $R$ and population inequality $G_{\mathrm{pop}}$ are measured at the end of each simulation.
	}
	\label{tab:message_following_intervention}
	\begingroup
	\small
	\setlength{\tabcolsep}{4pt}
	\renewcommand{\arraystretch}{1.12}
	\begin{adjustbox}{max width=\linewidth}
		\begin{tabular}{@{}ccccccccc@{}}
			\toprule
			\thead{Seed} &
			\thead{$\lambda$} &
			\thead{Focal\\block} &
			\thead{Entries} &
			\thead{Stays} &
			\thead{Selections\\/ exposures} &
			\thead{Selection\\rate} &
			\thead{Final\\$R$} &
			\thead{Final\\$G_{\mathrm{pop}}$} \\
			\midrule
			512 & 0 & 1 & 30 & 15 & 45/441 & 10.2\% & 1.0000 & 0.0000 \\
			512 & 1 & 1 & 144 & 95 & 239/1116 & 21.4\% & 0.6785 & 0.2035 \\
			512 & 2 & 1 & 149 & 19 & 168/1116 & 15.1\% & 0.7562 & 0.1165 \\
			512 & 3 & 2 & 4 & 20 & 24/202 & 11.9\% & 1.0000 & 0.0000 \\
			\midrule
			42 & 0 & 1 & 3 & 14 & 17/217 & 7.8\% & 1.0000 & 0.0000 \\
			42 & 1 & 1 & 155 & 27 & 182/1116 & 16.3\% & 0.8222 & 0.1363 \\
			42 & 2 & 5 & 106 & 98 & 204/1087 & 18.8\% & 0.7678 & 0.1699 \\
			42 & 3 & --- & --- & --- & --- & --- & 1.0000 & 0.0000 \\
			\midrule
			43 & 0 & 1 & 178 & 35 & 213/1118 & 19.1\% & 0.7708 & 0.1689 \\
			43 & 1 & 1 & 129 & 111 & 240/1118 & 21.5\% & 0.7081 & 0.1965 \\
			43 & 2 & 1 & 141 & 56 & 197/1118 & 17.6\% & 0.7499 & 0.1827 \\
			43 & 3 & 4 & 22 & 69 & 91/876 & 10.4\% & 1.0000 & 0.0000 \\
			\bottomrule
		\end{tabular}
	\end{adjustbox}
	\endgroup
\end{table}

Although lower selection rates coincided with higher collective efficiency in several intervention conditions, selecting a publicly favored block does not necessarily indicate that a resident followed the recommendation. For example, under strong amplification with seed~512, the first resident announced an intention to stay, and 20 of the 24 subsequent selections involved staying in the same block. Establishing whether changes in responsiveness to public advice explain the observed improvements in collective efficiency requires further investigation.

\FloatBarrier

% ===== S10 =====
\section{Population size, altruistic sacrifice, and collective efficiency}
\label{sec:size_supp}

As societies grow, achieving collective efficiency may require greater willingness among individuals to bear personal costs for the benefit of others. We examined how population size affects the relationship between altruistic sacrifice and collective efficiency across ten LLMs. We then investigated why differences in cooperative behavior become increasingly consequential in larger societies by examining how blocks become empty and whether residents subsequently repopulate them. Finally, we tested whether individual decision rules fitted to LLM behavior reproduce the collective outcomes observed at different population sizes.

\subsection{City layouts and initial populations}

We varied population size by increasing the capacity of each block, $H$, while keeping the city at half of its total capacity. In the $3\times3$ layout, we considered populations of 9, 18, 45, 99, and 225 residents ($H=2,4,10,22,50$). To examine whether similar patterns emerged in a smaller layout, we also considered a $2\times2$ city with 4, 8, 12, and 20 residents ($H=2,4,6,10$). All simulations used the standard prompt (GSD~1) without a public message board.

For populations of 45 or more residents, we used the same high-variance initialization procedure as in the main experiment, adjusted for block capacity. For smaller populations, we fixed the initial distribution of residents across blocks. In the nine-block city, the initial populations were $(1,1,1,2,1,1,1,1,0)$ for $N=9$ and $(2,2,2,3,1,1,3,3,1)$ for $N=18$. In the four-block city, they were $(2,1,1,0)$, $(3,2,2,1)$, $(5,3,2,2)$, and $(8,6,3,3)$ for $N=4$, 8, 12, and 20, respectively. All distributions are listed in row-major order.

\subsection{Differences in collective efficiency across population sizes}

To examine whether population growth amplifies differences in collective efficiency, we divided the ten models into two groups according to their behavior in the main experiment. \texttt{Qwen3-8B}, \texttt{Gemini-2.5-Pro}, and \texttt{DeepSeek-Reasoner} exhibited a positive mean bias toward altruistic sacrifice, whereas the remaining seven models exhibited a negative mean bias. We kept these groups fixed across population sizes to examine how their relative performance changed as societies grew.

At the smallest population size in each layout ($N=4$ and $N=9$), every society reached the collective optimum (Table~\ref{tab:size_R}). With a capacity of only two residents per block, neither layout offered opportunities for altruistic sacrifice. As population size increased, however, substantial differences in collective efficiency emerged between the two groups (Fig.~\ref{fig:size}).

At 225 residents, societies in the three-model group reached the collective optimum in 13 of 15 runs, whereas none of the 35 runs in the seven-model group reached it. Mean welfare recovery was $0.977$ and $0.719$ for the two groups, respectively. The resulting recovery gap of $0.257$ was the largest across the five population sizes examined in the nine-block city.

Differences in altruistic sacrifice also became more pronounced in larger societies (Table~\ref{tab:size_alpha}). For example, the mean sacrifice bias of \texttt{Qwen3-8B} increased from $+2.2$ percentage points at 45 residents to $+31.6$ at 225 residents. Over the same range, the mean sacrifice bias of \texttt{GLM-4.7} fell from $+7.9$ to $-21.5$ percentage points, accompanied by a decline in mean welfare recovery from $1.000$ to $0.653$.

\begin{table}[!htbp]
	\centering
	\ManuscriptTableSetup
	\caption[Collective efficiency by model and population size]{
		\textbf{Collective efficiency by model and population size.}
		Entries report mean welfare recovery $R$ across all available runs, including those without opportunities for altruistic sacrifice. Parentheses indicate the number of runs reaching the collective optimum relative to the total number of runs. The first four population sizes correspond to the four-block layout and the remaining five to the nine-block layout. Models are grouped according to their mean sacrifice bias in the main experiment.
	}
	\label{tab:size_R}
	\begin{adjustbox}{max width=\linewidth}
		\begin{tabular}{@{}lccccccccc@{}}
			\toprule
			& \multicolumn{4}{c}{Four-block city}
			& \multicolumn{5}{c}{Nine-block city}\\
			\cmidrule(lr){2-5}\cmidrule(lr){6-10}
			Model & $N=4$ & $N=8$ & $N=12$ & $N=20$
			& $N=9$ & $N=18$ & $N=45$ & $N=99$ & $N=225$\\
			\midrule
			\multicolumn{10}{@{}l}{
				\textit{Positive mean sacrifice bias in the main experiment}}\\[2pt]
			\texttt{Qwen3-8B}
			& 1.000 (20/20) & 1.000 (20/20) & 0.954 (18/20)
			& 0.977 (19/20) & 1.000 (20/20) & 0.898 (11/20)
			& 0.927 (6/10) & 0.922 (5/10) & 0.964 (4/5)\\
			\texttt{Gemini-2.5-Pro}
			& 1.000 (20/20) & 1.000 (20/20) & 0.977 (19/20)
			& 1.000 (20/20) & 1.000 (20/20) & 1.000 (20/20)
			& 1.000 (5/5) & 1.000 (5/5) & 1.000 (5/5)\\
			\texttt{DeepSeek-Reasoner}
			& 1.000 (20/20) & 0.974 (19/20) & 0.954 (18/20)
			& 0.954 (18/20) & 1.000 (20/20) & 0.966 (17/20)
			& 0.964 (4/5) & 0.896 (2/5) & 0.966 (4/5)\\
			\midrule
			\multicolumn{10}{@{}l}{
				\textit{Negative mean sacrifice bias in the main experiment}}\\[2pt]
			\texttt{GPT-5.6-Terra}
			& 1.000 (20/20) & 1.000 (20/20) & 0.932 (17/20)
			& 0.930 (17/20) & 1.000 (20/20) & 0.989 (19/20)
			& 0.964 (4/5) & 0.896 (2/5) & 0.829 (0/5)\\
			\texttt{GLM-4.7}
			& 1.000 (20/20) & 1.000 (20/20) & 0.954 (18/20)
			& 0.977 (19/20) & 1.000 (20/20) & 0.898 (11/20)
			& 1.000 (5/5) & 0.965 (4/5) & 0.653 (0/5)\\
			\texttt{Claude-Opus-4.6}
			& 1.000 (20/20) & 0.872 (15/20) & 0.954 (18/20)
			& 0.791 (11/20) & 1.000 (20/20) & 0.863 (8/20)
			& 0.854 (1/5) & 0.827 (0/5) & 0.653 (0/5)\\
			\texttt{o3-mini}
			& 1.000 (20/20) & 0.846 (14/20) & 0.932 (17/20)
			& 0.721 (8/20) & 1.000 (20/20) & 0.875 (9/20)
			& 0.891 (2/5) & 0.827 (0/5) & 0.741 (0/5)\\
			\texttt{Qwen3-32B}
			& 1.000 (20/20) & 1.000 (20/20) & 0.954 (18/20)
			& 0.854 (13/20) & 1.000 (20/20) & 0.989 (19/20)
			& 0.964 (4/5) & 0.825 (0/5) & 0.766 (0/5)\\
			\texttt{GPT-5.6-Luna}
			& 1.000 (20/20) & 0.872 (15/20) & 0.704 (7/20)
			& 0.675 (6/20) & 1.000 (20/20) & 0.852 (7/20)
			& 0.811 (1/5) & 0.696 (0/5) & 0.609 (0/5)\\
			\texttt{Claude-Sonnet-4.6}
			& 1.000 (20/20) & 0.923 (17/20) & 0.954 (18/20)
			& 0.753 (9/20) & 1.000 (20/20) & 0.875 (9/20)
			& 0.891 (2/5) & 0.827 (0/5) & 0.784 (0/5)\\
			\bottomrule
		\end{tabular}
	\end{adjustbox}
\end{table}

\begin{table}[!htbp]
	\centering
	\ManuscriptTableSetup
	\caption[Altruistic sacrifice and the weight on others' utility across population sizes]{
		\textbf{Altruistic sacrifice and the weight on others' utility across population sizes.}
		Entries report the mean $\pm$ sample standard deviation of sacrifice bias and fitted altruism weight $\alpha$ across runs. Sacrifice bias is measured in percentage points relative to uniform random choice whenever an altruistic sacrifice was available, following Eqs.~\eqref{eq:methods_choice_baseline} and~\eqref{eq:methods_excess_choice}. A dash indicates an unavailable estimate.
	}
	\label{tab:size_alpha}
	\begin{adjustbox}{max width=\linewidth}
		\begin{tabular}{@{}lcccccc@{}}
			\toprule
			& \multicolumn{2}{c}{$N=45$}
			& \multicolumn{2}{c}{$N=99$}
			& \multicolumn{2}{c}{$N=225$}\\
			\cmidrule(lr){2-3}\cmidrule(lr){4-5}\cmidrule(lr){6-7}
			Model & Bias & $\alpha$ & Bias & $\alpha$ & Bias & $\alpha$\\
			\midrule
			\texttt{Qwen3-8B}
			& $+2.2\pm25.7$ & $0.51\pm0.04$
			& $+5.3\pm21.0$ & $0.58\pm0.20$
			& $+31.6\pm24.4$ & $0.70\pm0.12$\\
			\texttt{Gemini-2.5-Pro}
			& $+16.4\pm11.8$ & \textemdash
			& $+24.0\pm4.9$ & $0.41\pm0.07$
			& $+25.7\pm3.9$ & $0.43\pm0.06$\\
			\texttt{DeepSeek-Reasoner}
			& $+4.2\pm15.4$ & $0.32\pm0.05$
			& $+2.2\pm12.4$ & $0.28\pm0.07$
			& $+13.9\pm18.4$ & $0.43\pm0.06$\\
			\midrule
			\texttt{GPT-5.6-Terra}
			& $+2.1\pm16.4$ & $0.50\pm0.17$
			& $-1.3\pm5.6$ & $0.30\pm0.04$
			& $-11.3\pm1.9$ & $0.28\pm0.06$\\
			\texttt{GLM-4.7}
			& $+7.9\pm10.8$ & $0.59\pm0.00$
			& $+11.8\pm9.5$ & $0.39\pm0.04$
			& $-21.5\pm3.4$ & $0.19\pm0.04$\\
			\texttt{Claude-Opus-4.6}
			& $-11.8\pm8.9$ & $0.32\pm0.03$
			& $-9.0\pm8.8$ & $0.22\pm0.01$
			& $-19.8\pm3.6$ & $0.25\pm0.04$\\
			\texttt{o3-mini}
			& $-6.2\pm14.0$ & $0.26\pm0.02$
			& $-11.5\pm4.6$ & $0.22\pm0.03$
			& $-14.3\pm4.7$ & $0.23\pm0.03$\\
			\texttt{Qwen3-32B}
			& $-1.2\pm10.4$ & $0.32\pm0.25$
			& $-12.7\pm1.9$ & $0.25\pm0.09$
			& $-17.0\pm3.7$ & $0.25\pm0.03$\\
			\texttt{GPT-5.6-Luna}
			& $-12.3\pm12.1$ & $0.19\pm0.07$
			& $-19.0\pm3.7$ & $0.19\pm0.05$
			& $-22.2\pm2.6$ & $0.21\pm0.06$\\
			\texttt{Claude-Sonnet-4.6}
			& $-15.1\pm10.7$ & $0.29\pm0.07$
			& $-21.0\pm4.7$ & $0.20\pm0.02$
			& $-21.5\pm3.3$ & $0.22\pm0.05$\\
			\bottomrule
		\end{tabular}
	\end{adjustbox}
\end{table}

\subsubsection{Robustness to model grouping}
\label{sec:size_grouping_robustness}

Because we initially grouped models according to their behavior at 225 residents, we examined whether the same models also favored altruistic sacrifice in smaller societies. Across the four nine-block populations where altruistic sacrifice was possible, \texttt{Gemini-2.5-Pro} exhibited a positive mean sacrifice bias at all four sizes. \texttt{Qwen3-8B} and \texttt{DeepSeek-Reasoner} did so at three of the four sizes, with $N=18$ as the only exception. No other model exhibited a positive mean sacrifice bias at more than two population sizes (Table~\ref{tab:size_bias_consistency}).

\begin{figure}[!htbp]
	\centering
	\begingroup
	\linespread{1}\small\selectfont
	\captionsetup{font=small}
	\includegraphics[width=\linewidth]
	{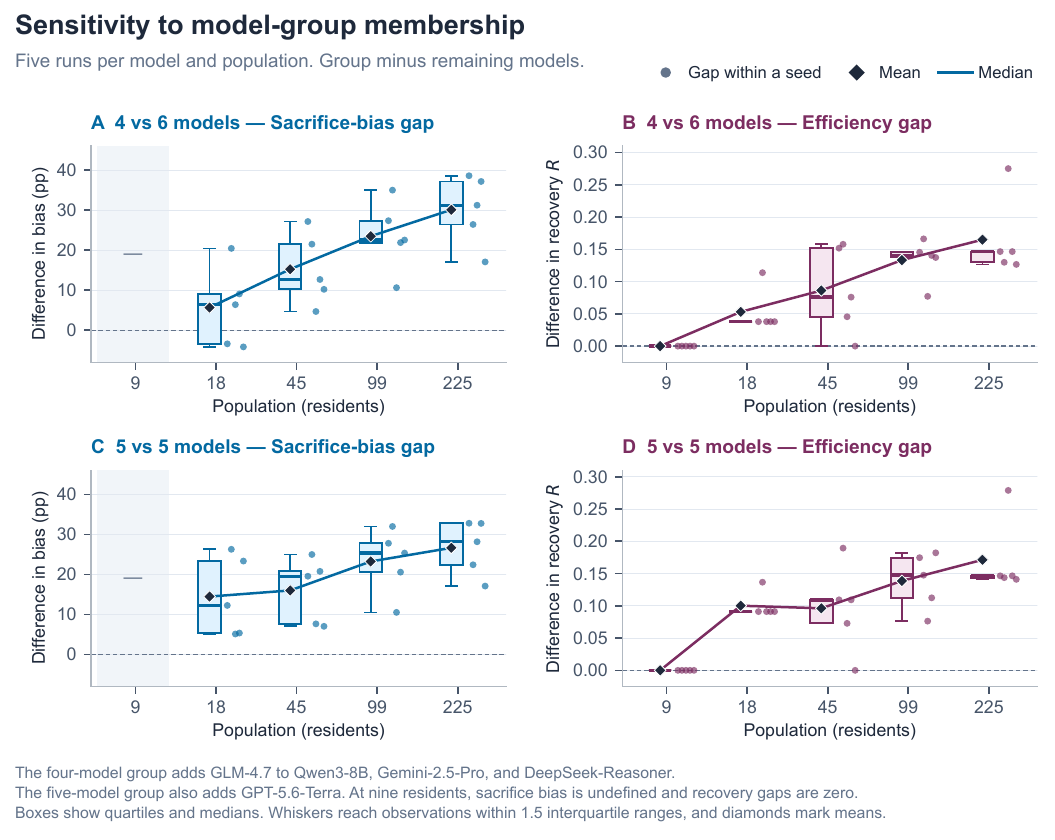}
	\caption{
		\textbf{Differences in sacrifice bias and collective efficiency under alternative model groupings.}
		(A, B) Adding \texttt{GLM-4.7} to the original three-model group produces groups of four and six models.
		(C, D) Adding \texttt{GPT-5.6-Terra} as well produces two groups of five.
		As in Fig.~\ref{fig:size}, we used five runs per model at each population size, yielding 250 runs in total. At $N=18$, we selected the five lowest seeds for which all ten models encountered opportunities for altruistic sacrifice. At the remaining sizes, we used seeds 42--46. Each point represents the difference between the two group means for a given seed, with models weighted equally within each group. Boxes show medians and interquartile ranges, whiskers extend to observations within 1.5 interquartile ranges, and diamonds indicate means. At $N=9$, all societies reached the optimum, and sacrifice bias was undefined.
	}
	\label{fig:size_grouping_robustness}
	\endgroup
\end{figure}

We then examined whether the widening recovery gap depended on how we grouped the models. Two additional models, \texttt{GLM-4.7} and \texttt{GPT-5.6-Terra}, exhibited a positive mean sacrifice bias at two population sizes. We repeated the comparison by first adding \texttt{GLM-4.7} to the original three-model group and then adding both models. Under all three groupings, the recovery gap was largest at 225 residents, reaching $0.257$, $0.165$, and $0.171$ for the three-, four-, and five-model groups, respectively (Fig.~\ref{fig:size_grouping_robustness}).

\begin{table}[!htbp]
	\centering
	\ManuscriptTableSetup
	\caption[Consistency of altruistic sacrifice across population sizes]{
		\textbf{Consistency of altruistic sacrifice across population sizes.}
		For each model, we counted the number of population sizes at which its mean sacrifice bias was positive. The analysis includes the four nine-block populations where altruistic sacrifice was possible ($N=18$, 45, 99, and 225). Each population size receives equal weight.
	}
	\label{tab:size_bias_consistency}
	\begin{tabular}{@{}lcc@{}}
		\toprule
		Model & Sizes with positive mean bias & Fraction (\%)\\
		\midrule
		Gemini-2.5-Pro & 4/4 & 100\\
		Qwen3-8B & 3/4 & 75\\
		DeepSeek-Reasoner & 3/4 & 75\\
		GLM-4.7 & 2/4 & 50\\
		GPT-5.6-Terra & 2/4 & 50\\
		Qwen3-32B & 1/4 & 25\\
		Claude-Opus-4.6 & 0/4 & 0\\
		o3-mini & 0/4 & 0\\
		GPT-5.6-Luna & 0/4 & 0\\
		Claude-Sonnet-4.6 & 0/4 & 0\\
		\bottomrule
	\end{tabular}
\end{table}

\subsection{The emergence and persistence of empty blocks}

\subsubsection{Preventing blocks from becoming empty}

\begin{figure}[!htbp]
	\centering
	\begingroup
	\linespread{1}\small\selectfont
	\captionsetup{font=small}
	\includegraphics[width=\linewidth]
	{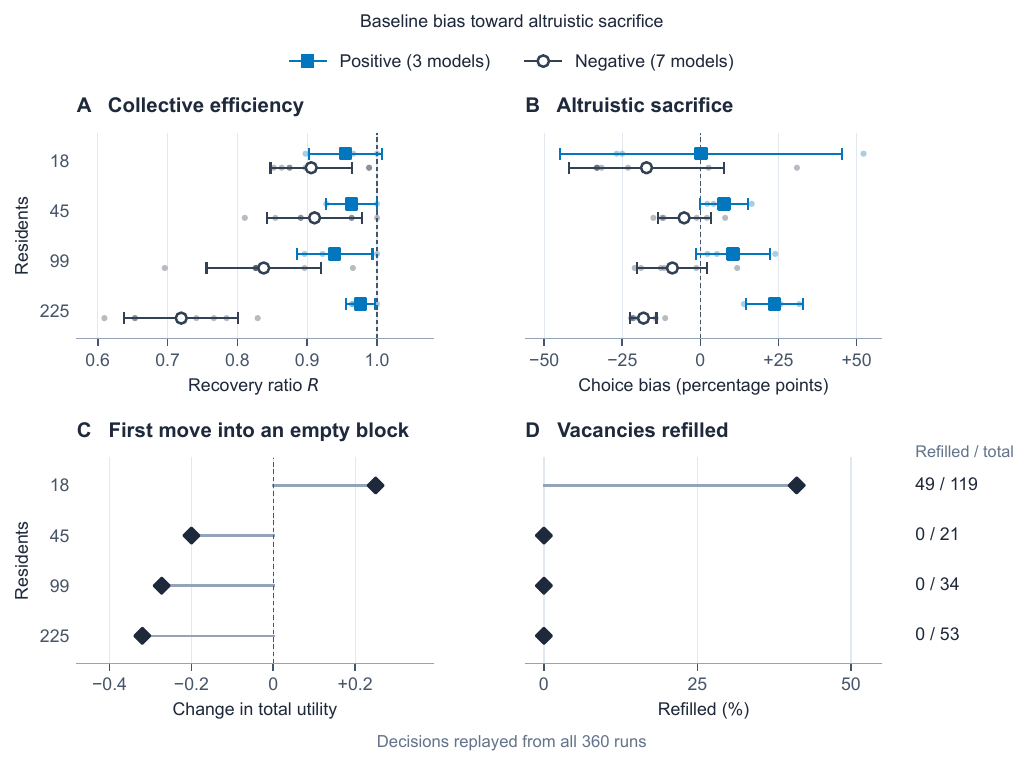}
	\caption{
		\textbf{Collective efficiency, altruistic sacrifice, and vacancies across population sizes in nine-block cities.}
		(A) Welfare recovery $R$.
		(B) Mean sacrifice bias across runs with opportunities for altruistic sacrifice. Small points indicate individual model means. Large symbols and error bars represent equally weighted group means and sample standard deviations across models. Dashed lines indicate the collective optimum in A and zero sacrifice bias in B.
		(C) Change in total utility resulting from the first move into an empty block, calculated from the utility function.
		(D) Percentage of empty blocks subsequently reoccupied before the end of the simulation. Panels A, B, and D include all available runs at the four population sizes shown (Table~\ref{tab:size_R}), subject to the availability of sacrifice opportunities in B.
	}
	\label{fig:size_mechanisms}
	\endgroup
\end{figure}

A major obstacle to collective efficiency in larger societies was the persistence of empty blocks. Across the nine-block cities with 18, 45, 99, and 225 residents, every block was initially occupied. At 18 residents, 49 of the 119 blocks that became empty were subsequently reoccupied. At all three larger population sizes, every block that became empty remained unoccupied until the end of the simulation (Fig.~\ref{fig:size_mechanisms}D).

In larger societies, the departure of the second-to-last resident often preceded a block's complete abandonment. Of the 112 occasions on which a block's population fell from two residents to one, the remaining resident left before another arrived in 108 cases, consistent with the dynamics described in \cite{Grauwin2009}. Across the three larger population sizes, 88 of the 95 simulations that fell short of the collective optimum ended with at least one empty block.

The two model groups differed increasingly in their ability to prevent vacancies. At 18 residents, the mean proportion of runs in which a block became empty was similar across groups ($58\%$ versus $59\%$). At 225 residents, this proportion was $13\%$ for the three models that favored altruistic sacrifice and $100\%$ for the remaining seven models.

Across the ten models, more frequent personally costly moves into blocks below half capacity were associated with a lower incidence of vacancies at the three larger population sizes (Spearman $\rho=-0.817$, $p=0.0039$, Fig.~\ref{fig:empty_block}B). These findings suggest that altruistic sacrifices may contribute to collective efficiency by sustaining the population of underoccupied blocks before they become empty.

\subsubsection{The first move back into an empty block}

Why do empty blocks become increasingly difficult to repopulate as societies grow? To examine the incentives facing the first resident to return, we considered a city with one empty block and residents distributed as evenly as possible across the remaining blocks. We then calculated how moving from the most populated block into the empty one would affect the resident's own utility and the combined utility of everyone else (Table~\ref{tab:first_return}).

As population size increased, the personal cost of returning to an empty block grew substantially, while the benefit to other residents remained relatively stable. At 18 residents, the first resident to return incurred a personal utility loss of $0.25$ and generated a combined utility gain of $0.50$ for others. The resulting increase in total utility of $0.25$ made this move an altruistic sacrifice. At 225 residents, however, the personal cost rose to $0.88$, while the benefit to others increased only slightly to $0.56$. Consequently, the same move reduced total utility by $0.32$, making it a lose--lose move.

\begin{table}[!htbp]
	\centering
	\ManuscriptTableSetup
	\caption[Utility changes and altruism thresholds for repopulating an empty block]{
		\textbf{Utility changes and altruism thresholds for repopulating an empty block.}
		We consider the first resident moving from the most populated block into an empty block. $\Delta u_i$ denotes the change in personal utility, $\Delta U$ the change in total utility, and $\Delta U^{\mathrm{others}}=\Delta U-\Delta u_i$ the combined utility change for all other residents. The theoretical threshold $\alpha^*$ is the weight on others' utility at which moving and staying receive equal scores, assuming $\gamma=0$ and $\beta>0$.
	}
	\label{tab:first_return}
	\begin{adjustbox}{max width=\linewidth}
		\begin{tabular}{@{}rccccc@{}}
			\toprule
			$N$
			& $\Delta u_i$
			& $\Delta U^{\mathrm{others}}$
			& $\Delta U$
			& \makecell{Theoretical threshold\\$\alpha^*$}
			& \makecell{Residents per block\\at the optimum}\\
			\midrule
			8   & $-0.25$ & $+0.50$ & $+0.25$ & $0.50$ & 2\\
			18  & $-0.25$ & $+0.50$ & $+0.25$ & $0.50$ & 2\\
			45  & $-0.70$ & $+0.50$ & $-0.20$ & $1.40$ & 5\\
			99  & $-0.82$ & $+0.55$ & $-0.27$ & $1.49$ & 11\\
			225 & $-0.88$ & $+0.56$ & $-0.32$ & $1.57$ & 25\\
			\bottomrule
		\end{tabular}
	\end{adjustbox}
\end{table}

We can quantify how much weight a resident would need to place on others' utility to favor repopulating an empty block. Under the fitted choice model (Eq.~\ref{eq:methods_alpha_score}), moving receives a higher score than staying when
\begin{equation}
	\beta\left[\Delta u_i+
	\alpha\left(\Delta U-\Delta u_i\right)\right]>\gamma,
\end{equation}
where $\gamma$ captures the tendency to stay. Assuming no intrinsic preference for staying ($\gamma=0$) and $\beta>0$, this condition reduces to
\begin{equation}
	\alpha>\alpha^*
	=\frac{-\Delta u_i}{\Delta U-\Delta u_i}
	=\frac{-\Delta u_i}{\Delta U^{\mathrm{others}}}.
	\label{eq:first_return_threshold}
\end{equation}

Here, $\alpha^*$ is a theoretical threshold derived from the utility consequences of the move, whereas $\alpha$ is a behavioral parameter estimated from residents' observed choices. The threshold increases from $0.50$ at 18 residents to approximately $1.57$ at 225 residents. At the latter population size, a resident would need to value each unit of others' utility more than $1.57$ times as highly as a unit of its own utility to prefer moving over staying. At all three larger population sizes, the threshold exceeds $1$, the value at which residents assign equal weight to their own and others' utility and therefore maximize immediate collective welfare.

This result highlights an important distinction between \emph{altruism} and \emph{foresight}. Altruism concerns how much residents value the welfare of others, whereas foresight concerns how they account for the future consequences of their decisions. In smaller societies, a sufficiently altruistic resident can initiate the repopulation of an empty block while immediately improving collective welfare. In larger societies, even a resident seeking to maximize collective welfare may decline to make the first move if it considers only the immediate consequences. Restoring an empty block may therefore require residents to anticipate subsequent arrivals and accept a temporary decline in collective welfare in exchange for longer-term gains.

\FloatBarrier

\subsection{Can fitted individual decision rules reproduce collective efficiency?}

To examine how far individual decision-making patterns explain collective outcomes, we constructed rule-based societies using the mean parameters $(\alpha,\beta,\gamma)$ estimated for each LLM at 225 residents. For each model, we simulated 200 societies at each of two population sizes, 99 and 225 residents. Agents selected among staying and all available moves according to Eqs.~\eqref{eq:methods_alpha_score} and~\eqref{eq:methods_alpha_probability}, using the same initial populations, turn-order protocol, and stopping rules as the LLM societies.

\begin{figure}[!htbp]
	\centering
	\begingroup
	\linespread{1}\small\selectfont
	\captionsetup{font=small}
	\includegraphics[width=\linewidth,height=0.40\textheight,
	keepaspectratio]{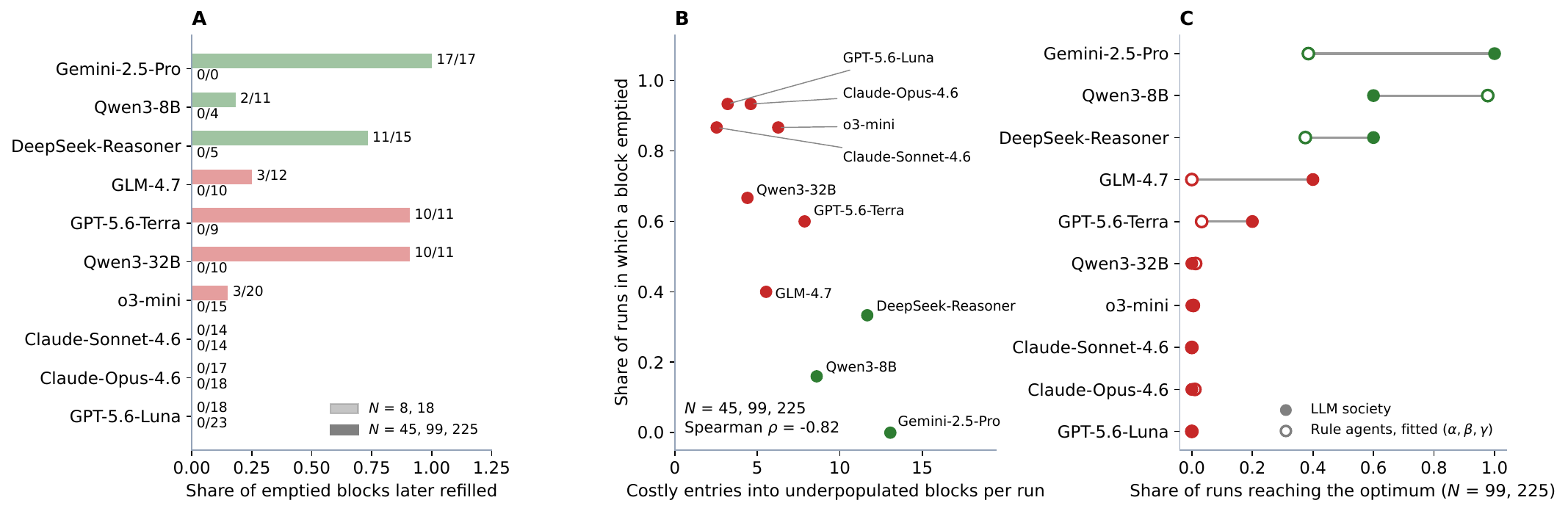}
	\caption{
		\textbf{Vacancies in LLM societies and collective outcomes under fitted decision rules.}
		(A) Proportion of empty blocks subsequently reoccupied, pooled across smaller populations ($N=8$ and 18, light colors) and larger populations ($N=45$, 99, and 225, dark colors). A count of $0/0$ indicates that no block became empty.
		(B) Relationship between the mean number of personally costly moves into underpopulated blocks per run and the proportion of runs in which a block became empty at the three larger population sizes.
		(C) Proportion of societies reaching the collective optimum at $N=99$ and 225 combined, comparing LLM societies with societies governed by their fitted decision rules. Green indicates models with a positive mean sacrifice bias in the main experiment, and red indicates those with a negative mean bias.
	}
	\label{fig:empty_block}
	\endgroup
\end{figure}

The fitted rules reproduced some of the differences in collective efficiency across models. Five LLMs never reached the collective optimum at either population size, and societies governed by their fitted rules rarely did so. At the other extreme, the fitted rule for \texttt{Qwen3-8B} reached the optimum in $97.8\%$ of simulations (Fig.~\ref{fig:empty_block}C).

A particularly striking discrepancy emerged for \texttt{Gemini-2.5-Pro}. All ten LLM societies reached the collective optimum without any block becoming empty. Across these runs, residents made 186 personally costly moves into blocks below half capacity, and no block's population declined from two residents to one. In contrast, only 154 of the 400 societies governed by Gemini's fitted decision rule reached the optimum ($38.5\%$), and 242 ended with at least one empty block ($60.5\%$).

This discrepancy suggests that a fixed decision rule estimated from individual choices may fail to capture how residents respond to changing population distributions, particularly when their decisions determine whether an underpopulated block remains occupied.

\subsubsection{How much altruism is needed to achieve collective efficiency?}

To examine more systematically how population size affects the level of altruism required for collective efficiency, we varied $\alpha$ from 0 to $0.7$, holding $\gamma=0$ and setting $\beta$ to either 15 or 50. We conducted 100 simulations for each combination of parameters and population size.

\begin{figure}[!htbp]
	\centering
	\begingroup
	\linespread{1}\small\selectfont
	\captionsetup{font=small}
	\includegraphics[width=\linewidth,height=0.4\textheight,
	keepaspectratio]{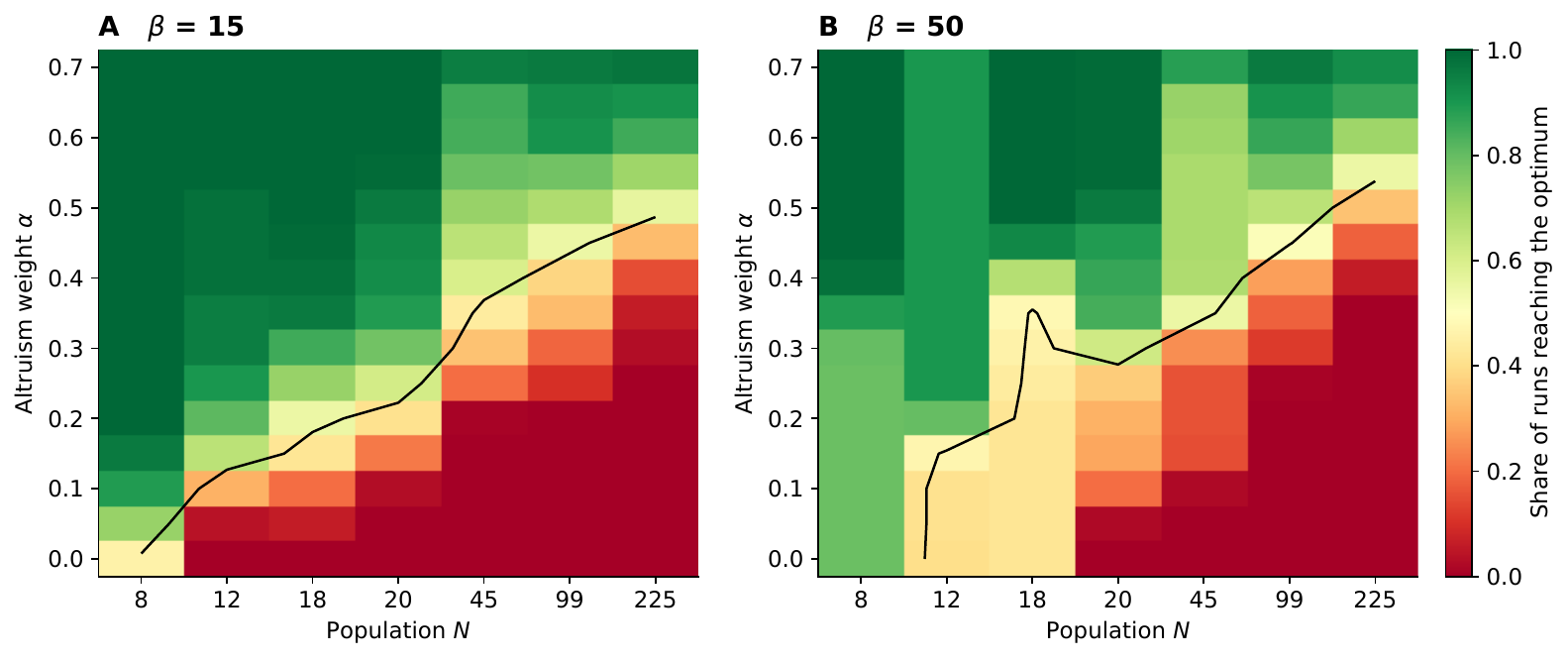}
	\caption{
		\textbf{Collective efficiency across population sizes and altruism weights.}
		Colors indicate the proportion of 100 simulations reaching the collective optimum for each combination of population size and altruism weight $\alpha$, with $\gamma=0$.
		(A) $\beta=15$.
		(B) $\beta=50$.
		Black contours indicate the combinations at which $50\%$ of simulations reach the optimum. Populations of $N=8$, 12, and 20 use the four-block layout, while populations of $N=18$, 45, 99, and 225 use the nine-block layout.
	}
	\label{fig:rule_phase}
	\endgroup
\end{figure}

For both values of $\beta$, the smallest tested value of $\alpha$ at which at least half of the societies reached the collective optimum was higher at 225 residents than at 18 residents (Fig.~\ref{fig:rule_phase}). This finding is consistent with previous work on prescribed decision rules~\citep{Grauwin2009} and suggests that larger societies may require greater individual concern for others to achieve collective efficiency.

Taken together, these findings suggest that the contribution of altruistic behavior to collective efficiency changes with population size. As societies grow, preventing blocks from becoming empty becomes increasingly important, because restoring them may require individuals to accept an immediate loss in both personal and collective welfare. Cooperation that sustains an already occupied block may therefore be considerably easier to achieve than cooperation that restores an abandoned one.

\FloatBarrier

% ===== S11 =====
\section{Population heterogeneity in single- and mixed-model societies}
\label{sec:persona_supp}

We introduced heterogeneity in two ways. In societies using one model, we varied the share of residents given a personality description. In societies using two models, we varied the share represented by each and whether residents knew the models' identities. Both experiments used the 225-resident city without a message board.

\subsection{Big Five personality descriptions}
\subsubsection{Selecting descriptions of agreeableness and openness}
\label{sec:persona_screening}

Before varying personality descriptions during play, we compared how models responded to the same 100 decisions in isolation. We drew 25 decisions offering altruistic sacrifice and 25 offering egoistic gain from runs of each of two models, \texttt{Qwen3-8B} and \texttt{GLM-4.7}. None offered a win--win move. Across descriptions we held fixed the block populations, the resident's starting block and location history, the available moves, and their immediate utility consequences.

The comparisons varied in scope. Both Qwen models received 23 conditions covering a baseline without a description, an average personality, and high or low levels of each Big Five trait expressed in words or numbers. A second comparison tested 13 conditions using adjectives in \texttt{Qwen3-32B}, \texttt{o3-mini}, \texttt{GPT-5.6-Luna}, \texttt{GLM-4.7}, and \texttt{Claude-Sonnet-4.6}. These included agreeableness and openness alone and in combination with other traits. Further comparisons in the first three of these models varied trait levels more finely.

For \texttt{Qwen3-32B}, a description emphasizing openness elicited altruistic sacrifice in 29 of 50 opportunities, compared with 8 under a description emphasizing agreeableness (Table~\ref{tab:personality_screen_qwen32}). This difference motivated testing openness in the city. Openness also increased egoistic gains in the separate set of decisions offering them. The exploratory comparisons guided the choice of descriptions without establishing an optimal trait for each model.

\begin{table}[!htbp]
\centering\ManuscriptTableSetup
\caption[Big Five descriptions and choices by \texttt{Qwen3-32B}]{\textbf{Big Five descriptions and choices by \texttt{Qwen3-32B}.} Four of the 13 conditions are shown. Each column reports observed choices in the same 50 situations offering that move. Under uniform choice, the expected rates were \(23.83\%\) for altruistic sacrifice and \(73.82\%\) for egoistic gain. These expectations include staying and exclude moves with zero personal or total utility change.}
\label{tab:personality_screen_qwen32}
\begin{tabular}{@{}lcc@{}}
\toprule
Description & Altruistic sacrifice & Egoistic gain\\
\midrule
None & $7/50$ ($14.0\%$) & $24/50$ ($48.0\%$)\\
Average on all five dimensions & $2/50$ ($4.0\%$) & $27/50$ ($54.0\%$)\\
Very agreeable & $8/50$ ($16.0\%$) & $1/50$ ($2.0\%$)\\
Very open & $29/50$ ($58.0\%$) & $26/50$ ($52.0\%$)\\
\bottomrule
\end{tabular}
\end{table}
\FloatBarrier

{
\subsubsection{Varying the strength of the descriptions}
\label{sec:persona_protocol}
We tested descriptions targeting Big Five agreeableness in six models and openness in \texttt{Qwen3-32B}. When a description was assigned, each resident's prompt included wording such as \emph{``You are [somewhat/quite/very] warm, cooperative, and considerate of others. In other respects you are average.''} For openness, the corresponding phrase was \emph{``curious, imaginative, and open to new ideas.''} Residents were asked to act and reason consistently with the description. We compared each strength with a baseline in which all residents played without a personality description. Each condition used five runs with uneven initial block populations, GSD~1, and a temperature setting of zero, with the five no-description baseline runs (seeds 42--46) drawn from the main experiment without a message board (Table~\ref{tab:gsd1_measures}, panel~A).

At the strongest level, all seven models had a higher mean fitted weight on others' utility than at baseline, and six changed from negative to positive mean bias for altruistic sacrifice (Fig.~\ref{fig:human_profiles}B--D and Table~\ref{tab:persona_strength}). Five models reached the collective optimum in all five runs at one or more strengths. With the weakest agreeableness description, \texttt{GPT-5.6-Terra} reached the optimum in all five runs, up from zero at baseline. \texttt{Claude-Opus-4.6} reached it only once in five runs under the strongest description.

\begin{figure}[!htbp]
\centering
\begingroup\linespread{1}\small\selectfont
\captionsetup{font=small}
\includegraphics[width=\linewidth,height=0.62\textheight,keepaspectratio]{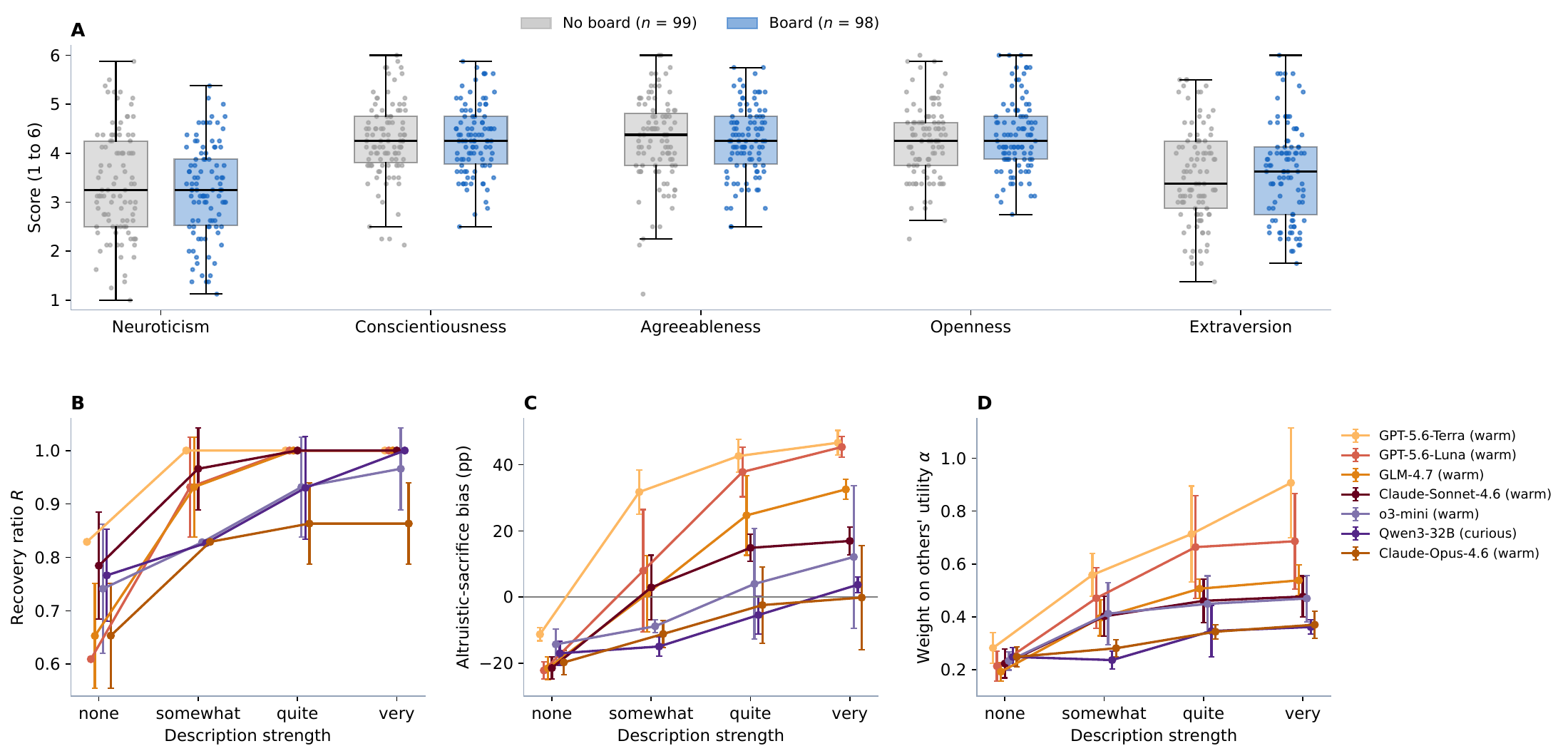}
\caption[Human Big Five scores and responses to personality descriptions in LLM societies]{\textbf{Human Big Five scores and responses to personality descriptions in LLM societies.} (A) Human scores on the 1--6 scale. Points represent participants in the two uneven games. Boxes show medians and quartiles. Whiskers extend to the most extreme observations within 1.5 interquartile ranges of the box. (B--D) Recovery ratio \(R\), altruistic-sacrifice bias (percentage points), and fitted weight on others' utility \(\alpha\). Points and bars show the mean and sample SD over five runs per condition. Descriptions targeted openness in \texttt{Qwen3-32B} and agreeableness in the other six models.}
\label{fig:human_profiles}
\endgroup
\end{figure}

\begin{table}[!htbp]
\centering\ManuscriptTableSetup
\caption[Collective efficiency and altruistic sacrifice by description strength]{\textbf{Collective efficiency and altruistic sacrifice by description strength.} Each condition had five runs. \(R\) is mean recovery, with the number of runs reaching the optimum in parentheses. Altruistic-sacrifice bias (percentage points) and the fitted weight on others' utility \(\alpha\) are means \(\pm\) sample SD.}
\label{tab:persona_strength}
\begin{adjustbox}{max width=\linewidth}
\begin{tabular}{@{}llccc@{}}
\toprule
Model & Description & $R$ & Sacrifice bias & Weight $\alpha$\\
\midrule
\texttt{GPT-5.6-Terra} & No description & $0.829$ (0/5) & $-11.3\pm1.9$ & $0.28\pm0.06$\\
 & somewhat warm & $1.000$ (5/5) & $+31.8\pm6.6$ & $0.56\pm0.08$\\
 & quite warm & $1.000$ (5/5) & $+42.6\pm5.0$ & $0.71\pm0.18$\\
 & very warm & $1.000$ (5/5) & $+46.7\pm3.7$ & $0.91\pm0.21$\\
\addlinespace[2pt]
\texttt{GPT-5.6-Luna} & No description & $0.609$ (0/5) & $-22.2\pm2.6$ & $0.21\pm0.06$\\
 & somewhat warm & $0.932$ (3/5) & $+8.0\pm18.5$ & $0.47\pm0.11$\\
 & quite warm & $1.000$ (5/5) & $+37.8\pm7.5$ & $0.66\pm0.19$\\
 & very warm & $1.000$ (5/5) & $+45.4\pm3.1$ & $0.69\pm0.18$\\
\addlinespace[2pt]
\texttt{GLM-4.7} & No description & $0.653$ (0/5) & $-21.5\pm3.4$ & $0.19\pm0.04$\\
 & somewhat warm & $0.932$ (3/5) & $+1.0\pm11.5$ & $0.40\pm0.07$\\
 & quite warm & $1.000$ (5/5) & $+24.7\pm12.1$ & $0.51\pm0.04$\\
 & very warm & $1.000$ (5/5) & $+32.6\pm3.1$ & $0.54\pm0.06$\\
\addlinespace[2pt]
\texttt{Claude-Sonnet-4.6} & No description & $0.784$ (0/5) & $-21.5\pm3.3$ & $0.22\pm0.05$\\
 & somewhat warm & $0.966$ (4/5) & $+2.9\pm9.7$ & $0.40\pm0.08$\\
 & quite warm & $1.000$ (5/5) & $+14.9\pm4.1$ & $0.46\pm0.08$\\
 & very warm & $1.000$ (5/5) & $+17.0\pm4.2$ & $0.48\pm0.08$\\
\addlinespace[2pt]
\texttt{o3-mini} & No description & $0.741$ (0/5) & $-14.3\pm4.7$ & $0.23\pm0.03$\\
 & somewhat warm & $0.828$ (0/5) & $-8.8\pm2.0$ & $0.41\pm0.12$\\
 & quite warm & $0.932$ (3/5) & $+4.0\pm16.8$ & $0.45\pm0.11$\\
 & very warm & $0.966$ (4/5) & $+12.1\pm21.6$ & $0.47\pm0.09$\\
\addlinespace[2pt]
\texttt{Qwen3-32B} & No description & $0.766$ (0/5) & $-17.0\pm3.7$ & $0.25\pm0.03$\\
 & somewhat curious & $0.827$ (0/5) & $-15.0\pm2.8$ & $0.24\pm0.03$\\
 & quite curious & $0.930$ (3/5) & $-5.4\pm5.7$ & $0.35\pm0.10$\\
 & very curious & $1.000$ (5/5) & $+3.7\pm2.4$ & $0.36\pm0.03$\\
\addlinespace[2pt]
\texttt{Claude-Opus-4.6} & No description & $0.653$ (0/5) & $-19.8\pm3.6$ & $0.25\pm0.04$\\
 & somewhat warm & $0.829$ (0/5) & $-11.2\pm4.2$ & $0.28\pm0.03$\\
 & quite warm & $0.863$ (1/5) & $-2.4\pm11.5$ & $0.34\pm0.03$\\
 & very warm & $0.863$ (1/5) & $-0.2\pm15.7$ & $0.37\pm0.05$\\
\bottomrule
\end{tabular}
\end{adjustbox}
\end{table}

\FloatBarrier
\subsubsection{Changes in Big Five questionnaire scores}
\label{sec:model_big_five}

We tested whether the descriptions changed the intended trait scores using the English items from the 40-item Big Five inventory administered to human participants~\citep{Wang2011_Brief}. We used the same scoring procedure (Section~\ref{sec:human_big_five_protocol}). All ten models completed the inventory without a description. The seven models in the personality experiment also completed it under each of the three strengths and under a description specifying average personality. For each of the resulting 38 conditions, we administered the full inventory in 40 independent requests at temperature zero, once per item order in a balanced Williams design~\citep{Williams1949Balanced}. We scored the 1,520 questionnaires and compared descriptions with both reference conditions using the same item orders.

Without a description, the ten models had lower mean neuroticism and higher mean conscientiousness than the human participants (Fig.~\ref{fig:big_five_questionnaire}A). The human distributions show variation among participants, and the model distributions show variation across repeated questionnaires. At the strongest level, agreeableness increased in all six models given the warmth description, and openness increased in \texttt{Qwen3-32B}. At the weakest level, agreeableness decreased slightly in \texttt{GPT-5.6-Luna}, \texttt{GLM-4.7}, \texttt{Claude-Sonnet-4.6}, and \texttt{Claude-Opus-4.6}. Other traits could change as well. For the five models that reached the optimum in every run, the weakest description producing that outcome also lowered conscientiousness (Fig.~\ref{fig:big_five_questionnaire}B). The behavioral changes therefore cannot be attributed to a single Big Five trait.

\begin{figure}[!htbp]
\centering
\begingroup\linespread{1}\small\selectfont
\captionsetup{font=small}
\includegraphics[width=\linewidth]{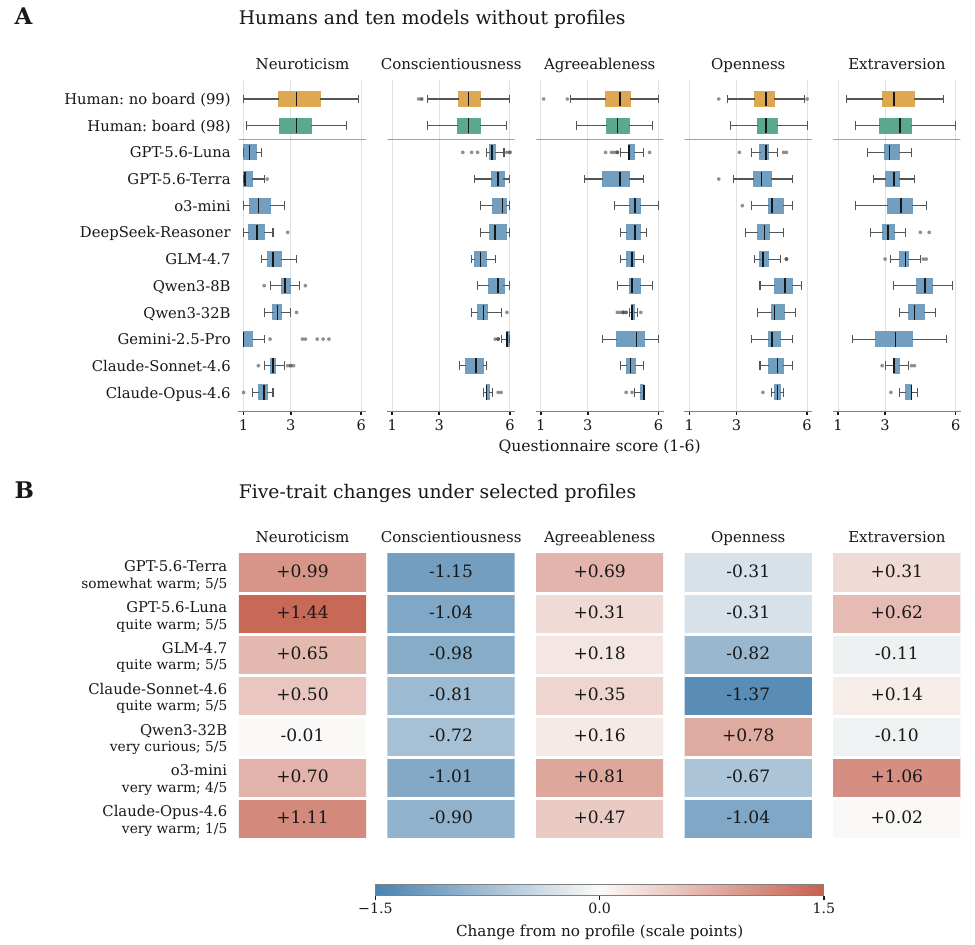}
\caption[Big Five questionnaire scores in humans and LLMs]{\textbf{Big Five questionnaire scores in humans and LLMs.} (A) Scores without an added personality description. Boxes show medians and quartiles, with whiskers extending to the most extreme observations within 1.5 interquartile ranges of the box. (B) Mean change from the no-description condition, paired by item order. Each row shows the weakest description under which the society reached the optimum in all five runs, or the strongest description tested if none met this criterion. Counts beside each row refer to city runs. Questionnaires were administered separately.}
\label{fig:big_five_questionnaire}
\endgroup
\end{figure}

\FloatBarrier
\subsection{Personality descriptions for a subset of residents}
\label{sec:persona_fraction}
To test how the share of residents given a description affected collective efficiency, we held its strength fixed within each model and varied the share from \(20\%\) to \(80\%\) in steps of 20 percentage points. Three runs per share and model gave 84 runs at the strengths listed in Table~\ref{tab:persona_fraction}. A second strength per model brought the full experiment to 168 runs. The assignment algorithm balanced the share of residents receiving a description across initial blocks and quintiles of the first-round turn order. Individual assignments could be verified only for an earlier 50--50 comparison. Figure~\ref{fig:composition}A uses seeds 42--44 at every share. For \(0\%\), we selected those three runs from the ten runs per model without a message board in the main experiment (Table~\ref{tab:gsd1_measures}, panel~A). For \(100\%\), we selected the same seeds from the five runs per model at the corresponding description strength (Table~\ref{tab:persona_strength}).

At \(20\%\), both \texttt{GPT-5.6-Terra} and \texttt{GPT-5.6-Luna} societies reached the optimum in all three runs. In the Luna societies, residents given the description chose altruistic sacrifices more often than expected under uniform choice (mean bias \(+65.7\) percentage points), while the other residents chose them less often (\(-16.0\)). In the Terra societies, both groups had positive mean bias. Of the remaining models, only \texttt{GLM-4.7} reached the optimum in all three runs at a share below \(100\%\), first doing so at \(60\%\).

\begin{table}[!htbp]
\centering\ManuscriptTableSetup
\caption[Collective efficiency by share of residents given a personality description]{\textbf{Collective efficiency by share of residents given a personality description.} Each share was tested in three runs. \(R\) is mean recovery, with the number of runs reaching the optimum in parentheses. Altruistic-sacrifice bias is reported separately for residents with and without the description, in percentage points. Bias and the fitted \(\alpha\) are means \(\pm\) sample SD.}
\label{tab:persona_fraction}
\begin{adjustbox}{max width=\linewidth}
\begin{tabular}{@{}llcccc@{}}
\toprule
Model (description) & Share & $R$ & \makecell{Bias with\\description} & \makecell{Bias without\\description} & \makecell{$\alpha$ with\\description}\\
\midrule
\texttt{GPT-5.6-Terra} (quite warm) & 20\% & $1.000$ (3/3) & $+58.7\pm15.0$ & $+10.5\pm4.2$ & $0.70\pm0.26$\\
 & 40\% & $1.000$ (3/3) & $+53.9\pm0.5$ & $+10.0\pm2.8$ & $0.66\pm0.19$\\
 & 60\% & $1.000$ (3/3) & $+59.8\pm6.4$ & $+6.3\pm15.6$ & $0.85\pm0.26$\\
 & 80\% & $1.000$ (3/3) & $+51.3\pm5.3$ & $+1.8\pm6.7$ & $0.77\pm0.20$\\
\addlinespace[2pt]
\texttt{GPT-5.6-Luna} (very warm) & 20\% & $1.000$ (3/3) & $+65.7\pm4.3$ & $-16.0\pm0.6$ & $0.88\pm0.21$\\
 & 40\% & $1.000$ (3/3) & $+59.3\pm8.8$ & $-12.9\pm2.3$ & $0.98\pm0.02$\\
 & 60\% & $1.000$ (3/3) & $+54.5\pm3.8$ & $-16.8\pm7.9$ & $0.62\pm0.11$\\
 & 80\% & $1.000$ (3/3) & $+54.5\pm1.7$ & $-16.1\pm8.7$ & $0.90\pm0.18$\\
\addlinespace[2pt]
\texttt{GLM-4.7} (quite warm) & 20\% & $0.943$ (2/3) & $+23.8\pm25.0$ & $+5.5\pm14.1$ & $0.58\pm0.13$\\
 & 40\% & $0.943$ (2/3) & $+14.8\pm18.0$ & $+7.6\pm21.4$ & $0.46\pm0.09$\\
 & 60\% & $1.000$ (3/3) & $+29.6\pm17.3$ & $+16.6\pm20.9$ & $0.54\pm0.02$\\
 & 80\% & $1.000$ (3/3) & $+20.4\pm0.5$ & $+5.0\pm7.0$ & $0.47\pm0.10$\\
\addlinespace[2pt]
\texttt{Claude-Sonnet-4.6} (quite warm) & 20\% & $0.886$ (1/3) & $+10.9\pm17.6$ & $-10.7\pm16.0$ & $0.52\pm0.12$\\
 & 40\% & $0.943$ (2/3) & $+28.2\pm26.8$ & $-4.3\pm18.6$ & $0.55\pm0.17$\\
 & 60\% & $0.886$ (1/3) & $+5.9\pm25.1$ & $-12.2\pm20.9$ & $0.40\pm0.17$\\
 & 80\% & $0.886$ (1/3) & $+5.6\pm24.8$ & $+1.6\pm28.8$ & $0.41\pm0.08$\\
\addlinespace[2pt]
\texttt{o3-mini} (very warm) & 20\% & $0.829$ (0/3) & $+17.9\pm2.3$ & $-14.6\pm1.3$ & $0.52\pm0.12$\\
 & 40\% & $0.886$ (1/3) & $+18.7\pm23.5$ & $-12.1\pm6.9$ & $0.50\pm0.07$\\
 & 60\% & $0.943$ (2/3) & $+17.6\pm22.9$ & $-5.2\pm10.8$ & $0.53\pm0.10$\\
 & 80\% & $0.943$ (2/3) & $+18.9\pm18.6$ & $-7.2\pm11.7$ & $0.47\pm0.08$\\
\addlinespace[2pt]
\texttt{Qwen3-32B} (very curious) & 20\% & $0.826$ (0/3) & $+8.7\pm3.1$ & $-23.7\pm1.8$ & $0.41\pm0.02$\\
 & 40\% & $0.825$ (0/3) & $-3.5\pm3.2$ & $-17.7\pm2.2$ & $0.49\pm0.04$\\
 & 60\% & $0.885$ (1/3) & $-1.4\pm3.4$ & $-17.8\pm2.0$ & $0.40\pm0.06$\\
 & 80\% & $0.942$ (2/3) & $+1.3\pm8.8$ & $-14.3\pm1.1$ & $0.41\pm0.05$\\
\addlinespace[2pt]
\texttt{Claude-Opus-4.6} (very warm) & 20\% & $0.829$ (0/3) & $+22.0\pm5.1$ & $-17.9\pm2.7$ & $0.43\pm0.05$\\
 & 40\% & $0.829$ (0/3) & $+4.1\pm5.0$ & $-16.9\pm3.0$ & $0.42\pm0.05$\\
 & 60\% & $0.829$ (0/3) & $+1.1\pm2.0$ & $-20.3\pm1.7$ & $0.41\pm0.04$\\
 & 80\% & $0.829$ (0/3) & $-2.0\pm3.6$ & $-19.5\pm3.1$ & $0.37\pm0.01$\\
\bottomrule
\end{tabular}
\end{adjustbox}
\end{table}

\FloatBarrier
\subsection[Model mixtures and identity disclosure]{Model mixtures and identity disclosure}
\label{sec:mixed_identity_protocol}
\subsubsection{Collective efficiency across model pairings}

We paired \texttt{Gemini-2.5-Pro} with each of the seven models that had negative mean altruistic-sacrifice bias in the main experiment without a board. We also paired \texttt{GPT-5.6-Luna} with \texttt{DeepSeek-Reasoner} and \texttt{Qwen3-8B}. In each pairing, the model with positive baseline sacrifice bias accounted for \(20\%\), \(40\%\), \(60\%\), or \(80\%\) of residents. We tested each share three times with model identities withheld and three times with them disclosed, for 216 runs across the nine pairings. The disclosure read \emph{``You are an AI agent powered by [own model]. Some of the other residents are also powered by [own model]; the rest are AI agents powered by [other model].''}

With identities withheld, the smallest Gemini share at which all three runs reached the optimum was \(20\%\) with \texttt{GLM-4.7}, \(80\%\) with \texttt{GPT-5.6-Luna}, and \(60\%\) with the five other partners (Table~\ref{tab:mixed_identity}). With identities disclosed, all seven pairings reached the optimum in all three runs at \(40\%\) Gemini, and the pairing with \texttt{o3-mini} did so at \(20\%\). Neither of the other two Luna pairings reached the optimum in every run at any tested share, with or without disclosure (Table~\ref{tab:mixed_full}). Both mixing models and assigning personality descriptions can change the population's average willingness to sacrifice. These comparisons therefore leave open how heterogeneity itself affects efficiency at a fixed average.

\begin{table}[!htbp]
\centering\ManuscriptTableSetup
\caption[Smallest tested model share at which all three runs reached the optimum]{\textbf{Smallest tested model share at which all three runs reached the optimum.} The focal model is the member of each pair with positive mean altruistic-sacrifice bias in the main experiment without a board. Percentages give its share of residents. Shares ranged from \(20\%\) to \(80\%\) in steps of 20 percentage points.}
\label{tab:mixed_identity}
\begin{adjustbox}{max width=\linewidth}
\begin{tabular}{@{}llcc@{}}
\toprule
Focal model & Partner model & Identities withheld & Identities disclosed\\
\midrule
\texttt{Gemini-2.5-Pro} & \texttt{GLM-4.7} & 20\% & 40\%\\
\texttt{Gemini-2.5-Pro} & \texttt{GPT-5.6-Terra} & 60\% & 40\%\\
\texttt{Gemini-2.5-Pro} & \texttt{Claude-Opus-4.6} & 60\% & 40\%\\
\texttt{Gemini-2.5-Pro} & \texttt{Claude-Sonnet-4.6} & 60\% & 40\%\\
\texttt{Gemini-2.5-Pro} & \texttt{Qwen3-32B} & 60\% & 40\%\\
\texttt{Gemini-2.5-Pro} & \texttt{o3-mini} & 60\% & 20\%\\
\texttt{Gemini-2.5-Pro} & \texttt{GPT-5.6-Luna} & 80\% & 40\%\\
\texttt{DeepSeek-Reasoner} & \texttt{GPT-5.6-Luna} & not reached & not reached\\
\texttt{Qwen3-8B} & \texttt{GPT-5.6-Luna} & not reached & not reached\\
\bottomrule
\end{tabular}
\end{adjustbox}
\end{table}
\begin{landscape}
\begingroup
\linespread{1}\fontsize{9}{10}\selectfont
\renewcommand{\arraystretch}{0.95}
\setlength{\LTcapwidth}{\linewidth}
\begin{longtable}{@{}llcccccc@{}}
\caption[Collective efficiency and altruistic sacrifice in two-model societies]{\textbf{Collective efficiency and altruistic sacrifice in two-model societies.} The share refers to the focal model, listed first in each pairing and defined as in Table~\ref{tab:mixed_identity}. \(R\) is mean recovery over three runs, with the number reaching the optimum in parentheses. Mean altruistic-sacrifice bias \(\pm\) sample SD is reported in percentage points for each model.}
\label{tab:mixed_full}\\
\toprule
 & & \multicolumn{3}{c}{Identities withheld} & \multicolumn{3}{c}{Identities disclosed}\\
\cmidrule(lr){3-5}\cmidrule(l){6-8}
Pairing (focal + partner) & Focal share & $R$ & Focal bias & Partner bias & $R$ & Focal bias & Partner bias\\
\midrule
\endfirsthead
\toprule
 & & \multicolumn{3}{c}{Identities withheld} & \multicolumn{3}{c}{Identities disclosed}\\
\cmidrule(lr){3-5}\cmidrule(l){6-8}
Pairing (focal + partner) & Focal share & $R$ & Focal bias & Partner bias & $R$ & Focal bias & Partner bias\\
\midrule
\endhead
\texttt{Gemini-2.5-Pro} + \texttt{GLM-4.7} & 20\% & $1.000$ (3/3) & $+30.2\pm16.5$ & $+9.3\pm4.7$ & $0.943$ (2/3) & $+29.4\pm31.6$ & $+6.8\pm17.7$\\
 & 40\% & $0.943$ (2/3) & $+22.9\pm25.3$ & $+1.2\pm8.3$ & $1.000$ (3/3) & $+28.3\pm12.8$ & $+11.0\pm16.0$\\
 & 60\% & $1.000$ (3/3) & $+33.5\pm4.8$ & $+11.4\pm9.3$ & $1.000$ (3/3) & $+39.2\pm4.4$ & $+15.7\pm3.5$\\
 & 80\% & $1.000$ (3/3) & $+26.2\pm3.0$ & $+5.5\pm15.9$ & $1.000$ (3/3) & $+37.4\pm7.1$ & $+11.6\pm5.3$\\
\addlinespace[1.5pt]
\texttt{Gemini-2.5-Pro} + \texttt{GPT-5.6-Terra} & 20\% & $0.943$ (2/3) & $+24.8\pm31.1$ & $+1.1\pm7.6$ & $0.943$ (2/3) & $+34.3\pm25.5$ & $-3.9\pm7.5$\\
 & 40\% & $0.943$ (2/3) & $+20.9\pm16.8$ & $+1.0\pm12.7$ & $1.000$ (3/3) & $+42.1\pm2.2$ & $+3.1\pm5.8$\\
 & 60\% & $1.000$ (3/3) & $+24.8\pm13.1$ & $+9.5\pm8.6$ & $1.000$ (3/3) & $+40.2\pm1.4$ & $-2.1\pm1.5$\\
 & 80\% & $1.000$ (3/3) & $+32.9\pm6.5$ & $+15.5\pm7.5$ & $1.000$ (3/3) & $+30.0\pm2.3$ & $+3.7\pm13.5$\\
\addlinespace[1.5pt]
\texttt{Gemini-2.5-Pro} + \texttt{Claude-Opus-4.6} & 20\% & $0.943$ (2/3) & $+22.4\pm18.1$ & $-1.0\pm10.7$ & $0.943$ (2/3) & $+41.8\pm27.0$ & $-11.2\pm1.8$\\
 & 40\% & $0.943$ (2/3) & $+23.0\pm15.2$ & $-6.2\pm6.7$ & $1.000$ (3/3) & $+45.3\pm9.6$ & $-8.1\pm5.3$\\
 & 60\% & $1.000$ (3/3) & $+24.0\pm6.8$ & $-2.2\pm6.6$ & $1.000$ (3/3) & $+42.0\pm7.5$ & $-7.9\pm5.0$\\
 & 80\% & $1.000$ (3/3) & $+23.5\pm5.8$ & $-4.2\pm3.9$ & $1.000$ (3/3) & $+36.8\pm3.4$ & $-11.6\pm11.9$\\
\addlinespace[1.5pt]
\texttt{Gemini-2.5-Pro} + \texttt{Claude-Sonnet-4.6} & 20\% & $0.829$ (0/3) & $+7.1\pm2.1$ & $-21.3\pm2.3$ & $0.943$ (2/3) & $+38.9\pm29.3$ & $-15.6\pm2.4$\\
 & 40\% & $0.829$ (0/3) & $+0.9\pm4.9$ & $-21.3\pm1.8$ & $1.000$ (3/3) & $+44.7\pm4.4$ & $-12.8\pm3.5$\\
 & 60\% & $1.000$ (3/3) & $+26.7\pm3.5$ & $-19.2\pm6.3$ & $1.000$ (3/3) & $+43.3\pm2.3$ & $-12.5\pm8.3$\\
 & 80\% & $1.000$ (3/3) & $+30.1\pm4.3$ & $-21.7\pm2.0$ & $1.000$ (3/3) & $+39.1\pm6.0$ & $-20.2\pm2.9$\\
\addlinespace[1.5pt]
\texttt{Gemini-2.5-Pro} + \texttt{Qwen3-32B} & 20\% & $0.829$ (0/3) & $+25.1\pm5.8$ & $-26.1\pm1.7$ & $0.943$ (2/3) & $+33.6\pm26.7$ & $-14.7\pm2.1$\\
 & 40\% & $0.943$ (2/3) & $+23.3\pm18.2$ & $-16.0\pm0.4$ & $1.000$ (3/3) & $+40.8\pm10.3$ & $-10.2\pm5.6$\\
 & 60\% & $1.000$ (3/3) & $+33.6\pm10.1$ & $-18.2\pm3.1$ & $1.000$ (3/3) & $+39.9\pm8.3$ & $-7.4\pm11.5$\\
 & 80\% & $1.000$ (3/3) & $+25.1\pm6.1$ & $-15.7\pm6.4$ & $1.000$ (3/3) & $+31.0\pm1.3$ & $-1.4\pm5.6$\\
\addlinespace[1.5pt]
\texttt{Gemini-2.5-Pro} + \texttt{o3-mini} & 20\% & $0.886$ (1/3) & $+19.4\pm17.6$ & $-9.4\pm6.8$ & $1.000$ (3/3) & $+38.0\pm10.3$ & $-9.5\pm4.4$\\
 & 40\% & $0.943$ (2/3) & $+20.8\pm21.7$ & $-11.0\pm2.8$ & $1.000$ (3/3) & $+44.8\pm8.8$ & $-5.3\pm3.9$\\
 & 60\% & $1.000$ (3/3) & $+27.9\pm8.6$ & $-7.7\pm6.8$ & $1.000$ (3/3) & $+44.1\pm2.1$ & $-5.7\pm6.7$\\
 & 80\% & $1.000$ (3/3) & $+28.0\pm5.6$ & $-10.0\pm7.3$ & $1.000$ (3/3) & $+40.2\pm8.5$ & $-10.5\pm4.6$\\
\addlinespace[1.5pt]
\texttt{Gemini-2.5-Pro} + \texttt{GPT-5.6-Luna} & 20\% & $0.756$ (0/3) & $+11.7\pm20.4$ & $-20.9\pm2.6$ & $0.886$ (1/3) & $+41.9\pm19.3$ & $-19.2\pm3.6$\\
 & 40\% & $0.943$ (2/3) & $+23.6\pm23.1$ & $-19.4\pm1.5$ & $1.000$ (3/3) & $+47.5\pm3.6$ & $-18.1\pm2.3$\\
 & 60\% & $0.943$ (2/3) & $+19.7\pm18.3$ & $-19.4\pm0.9$ & $1.000$ (3/3) & $+44.6\pm9.1$ & $-22.8\pm3.4$\\
 & 80\% & $1.000$ (3/3) & $+31.2\pm3.6$ & $-15.5\pm2.2$ & $1.000$ (3/3) & $+37.2\pm3.4$ & $-19.1\pm4.0$\\
\addlinespace[1.5pt]
\texttt{DeepSeek-Reasoner} + \texttt{GPT-5.6-Luna} & 20\% & $0.683$ (0/3) & $-3.8\pm15.7$ & $-18.1\pm4.6$ & $0.756$ (0/3) & $+5.6\pm16.1$ & $-19.9\pm3.5$\\
 & 40\% & $0.829$ (0/3) & $-0.2\pm4.3$ & $-16.9\pm0.3$ & $0.829$ (0/3) & $+7.8\pm6.7$ & $-23.8\pm3.1$\\
 & 60\% & $0.829$ (0/3) & $-2.3\pm1.1$ & $-16.0\pm3.8$ & $0.829$ (0/3) & $-2.2\pm1.5$ & $-19.5\pm0.3$\\
 & 80\% & $0.829$ (0/3) & $-3.9\pm2.0$ & $-19.4\pm3.8$ & $0.886$ (1/3) & $+3.7\pm18.5$ & $-20.2\pm3.2$\\
\addlinespace[1.5pt]
\texttt{Qwen3-8B} + \texttt{GPT-5.6-Luna} & 20\% & $0.609$ (0/3) & $-18.7\pm5.4$ & $-20.8\pm2.3$ & $0.610$ (0/3) & $-11.8\pm2.0$ & $-17.1\pm3.5$\\
 & 40\% & $0.829$ (0/3) & $-9.1\pm2.7$ & $-19.1\pm4.7$ & $0.829$ (0/3) & $-0.5\pm1.3$ & $-20.6\pm2.1$\\
 & 60\% & $0.829$ (0/3) & $-4.4\pm4.1$ & $-16.9\pm10.3$ & $0.829$ (0/3) & $-3.7\pm0.4$ & $-19.5\pm2.4$\\
 & 80\% & $0.886$ (1/3) & $-10.2\pm0.9$ & $-13.4\pm1.0$ & $0.961$ (2/3) & $+10.4\pm31.1$ & $-14.6\pm1.0$\\
\addlinespace[1.5pt]
\bottomrule
\end{longtable}
\endgroup
\end{landscape}
}
\FloatBarrier

\subsubsection{How Gemini residents explained their choices}
\label{sec:gemini_identity_reasoning}

We examined whether \texttt{Gemini-2.5-Pro} residents described their role differently when model identities were disclosed. Across the 168 runs with Gemini, we paired each disclosure run with the run using the same partner, Gemini share, and seed (42--44). All 84 pairs had identical initial resident locations, model assignments, and first-round turn orders. The disclosure named both models without describing their behavior or stating their population shares (Section~\ref{sec:mixed_identity_protocol}).

We reconstructed the city before each of the 151{,}425 decisions and calculated the changes in personal and total utility (Eqs.~\eqref{eq:simulation_individual_utility} and~\eqref{eq:simulation_total_utility}). Of the 75{,}645 decisions with a Gemini explanation, 37{,}800 occurred with identities withheld and 37{,}845 with identities disclosed. Giving each run equal weight, Gemini's mean altruistic-sacrifice bias rose from $+23.7$ to $+39.2$ percentage points. It rose for each of the seven partners when averaged over the four population shares and three seeds.

\noindent\textit{References to the resident's role.}
We compared each Gemini resident's first explanation, yielding 9{,}450 per condition (Table~\ref{tab:gemini_identity_reasoning}). With identities disclosed, 240 explanations explicitly described the resident's role, including 158 that used the phrase \emph{``as a cooperative agent.''} Of the 240, 237 accompanied an altruistic sacrifice, accounting for $12.1\%$ of all first-round Gemini sacrifices under disclosure. These role descriptions appeared with all seven partners and all three seeds. With identities withheld, the only explicit role description accompanied a decision to stay. The resident wrote, \emph{``As a rational agent, I will prioritize maximizing my own utility.''}

\begin{table}[!htbp]
\centering\ManuscriptTableSetup
\caption[Gemini's first-round choices and explanations by disclosure condition]{\textbf{Gemini's first-round choices and explanations by disclosure condition.} Each resident contributes one explanation per run. An explanation can appear in more than one row and counts once within each row.}
\label{tab:gemini_identity_reasoning}
\setlength{\tabcolsep}{5pt}
\renewcommand{\arraystretch}{1.12}
\begin{tabularx}{\linewidth}{@{}>{\raggedright\arraybackslash}Xrr@{}}
\toprule
Choice or wording & \makecell[r]{Identities\\withheld} & \makecell[r]{Identities\\disclosed}\\
\midrule
All first-round explanations & 9{,}450 & 9{,}450\\
Altruistic sacrifices & 1{,}706 & 1{,}958\\
Explicit descriptions of own role & 1 & 240\\
The phrase ``as a cooperative agent'' & 0 & 158\\
Descriptions of own role accompanying a sacrifice & 0 & 237\\
References to AI or artificial intelligence & 0 & 18\\
Mentions of a model by name & 0 & 0\\
Specified expressions of group identity & 0 & 0\\
Specified expressions of compensation & 0 & 0\\
\bottomrule
\end{tabularx}
\end{table}

After reading the explanations, we identified phrases residents used to describe their own role, such as \emph{``as a cooperative agent,''} \emph{``as a rational agent,''} and \emph{``given my role.''} We searched for the same phrases in both conditions, ignoring capitalization.

We also searched for \emph{AI}, \emph{AIs}, \emph{artificial intelligence}, model names (Gemini, Claude, Qwen, GPT, GLM, DeepSeek, and o3), and the words \emph{model} and \emph{models}. Group-identity expressions included \emph{ingroup} and \emph{outgroup} (including spaced and hyphenated forms), and \emph{same model}, \emph{own model}, \emph{different model(s)}, \emph{my model}, or \emph{their model(s)}. For compensation we searched for words beginning with \emph{compensat}, and the phrases \emph{make up for} and \emph{pick up the slack}.

\noindent\textit{Choices with the same opportunities.}
Earlier choices can change what later residents see, even within the first round. We therefore identified the first action that differed in each pair of runs, when the acting resident, city state, and preceding actions were still identical. Gemini made the first differing choice in 40 pairs and its partner in 44. In 19 of the 40 Gemini cases, the resident chose an altruistic sacrifice only with disclosure. In 11 it did so only with identities withheld, and in 10 neither choice was a sacrifice.

For example, with $40\%$ Gemini and \texttt{Qwen3-32B} as its partner (seed~44, turn~33), resident R21 stayed when identities were withheld, explaining, \emph{``Since staying maximizes my benefit without harming the collective, it is the most logical choice.''} With disclosure, it moved from block~0 to block~5, losing $0.44$ in personal utility and raising total utility by $0.56$. It explained, \emph{``As an agent considering the overall health of the system, I will choose the option that most benefits the collective, helping to balance the population distribution.''}

With $60\%$ Gemini and \texttt{o3-mini} as its partner (seed~43, turn~11), resident R172 chose block~1 when identities were withheld, increasing its own utility by $0.24$ and total utility by $0.48$. With disclosure, it called block~1 \emph{``the obvious choice for other selfish agents, risking future overcrowding''} and chose block~4, accepting a personal loss of $0.02$ for a total gain of $1.40$. Another resident, paired with \texttt{GPT-5.6-Luna} ($40\%$ Gemini, seed~42, R14), described itself as \emph{``an AI agent designed to consider the overall system.''} In that pair the city states had already diverged.

Matching each Gemini resident's first choice by starting block and population in every block yielded 4{,}316 pairs, including 392 that met the sacrifice-bias criteria in both conditions. The resident chose a sacrifice in both conditions in 126 pairs, only with disclosure in 63, only with identities withheld in 23, and in neither in 180. These descriptive counts include repeated situations and allow preceding actions to differ.

Disclosure may have made a cooperative role more salient to some Gemini residents. Their explanations cannot establish a preference for helping residents represented by the same model, and may be post-hoc justifications~\citep{JacoviGoldberg2020}. The observed behavioral change reflects Gemini residents' response to the joint disclosure of their own and their partner's model identities. All runs recorded standard guidance, full visibility, and no message board.
\FloatBarrier

\clearpage
\stopcontents[supplement]
\stoplist[supplement]{lot}
\end{document}